\documentclass[aps,prd,reprint,twocolumn,nofootinbib,floatfix]{revtex4-2}

\usepackage{iftex}
\ifPDFTeX
  \usepackage[T1]{fontenc}
  \usepackage[utf8]{inputenc}
\fi

\usepackage{amsmath,amssymb,amsthm,mathtools,bm}
\usepackage{graphicx}
\newcommand{\tblleft}{\raggedright\let\\\tabularnewline}
\newcommand{\tblcenter}{\centering\let\\\tabularnewline}
\newcommand{\tblright}{\raggedleft\let\\\tabularnewline}
\usepackage{xcolor}
\usepackage{hyperref}

\definecolor{prdlink}{RGB}{14,72,138}
\hypersetup{
    colorlinks=true,
    linkcolor=prdlink,
    citecolor=prdlink,
    urlcolor=prdlink,
    pdftitle={Relativistic radiative imaging of Kerr black holes: Subring asymptotics, singular interfaces, and interferometry},
    pdfauthor={Tongfei Chu and Guohao Zhang}
}

\newtheoremstyle{prdstyle}{4pt}{4pt}{\normalfont}{}{\itshape}{.}{0.5em}{}
\theoremstyle{prdstyle}
\newtheorem{theorem}{Theorem}
\newtheorem{proposition}{Proposition}
\theoremstyle{prdstyle}
\newtheorem{remark}{Remark}

\newcommand{\dd}{\mathrm{d}}
\newcommand{\ee}{\mathrm{e}}
\newcommand{\ii}{\mathrm{i}}
\newcommand{\ISCO}{\mathrm{ISCO}}
\newcommand{\CKS}{\mathrm{CKS}}
\newcommand{\WP}{\mathrm{WP}}

\begin{document}

\title{Relativistic radiative imaging of Kerr black holes:\texorpdfstring{\\}{ }Subring asymptotics, singular interfaces, and interferometry}

\author{Tongfei Chu}
\thanks{These authors contributed equally to this work. Email addresses: \href{mailto:tongfeichu@hust.edu.cn}{tongfeichu@hust.edu.cn}; \href{mailto:guohaozhang@hust.edu.cn}{guohaozhang@hust.edu.cn}}
\affiliation{Huazhong University of Science and Technology, Wuhan 430074, China}

\author{Guohao Zhang}
\thanks{These authors contributed equally to this work. Email addresses: \href{mailto:tongfeichu@hust.edu.cn}{tongfeichu@hust.edu.cn}; \href{mailto:guohaozhang@hust.edu.cn}{guohaozhang@hust.edu.cn}}
\affiliation{Huazhong University of Science and Technology, Wuhan 430074, China}

\begin{abstract}
Horizon-scale black-hole imaging codes traditionally split between semi-analytic Boyer--Lindquist null-geodesic solvers and direct numerical ray tracers with heuristic inner-disk cutoffs. Even when photon trajectories satisfy exact Kerr geodesic equations, coordinate poles, observer-boost gauge mixing, and catastrophic floating-point cancellation arise along the polar spin axis, the spherical photon shell, the trans-ISCO sonic saddle, and the outer event horizon. We present \textsc{KerrLux}, an interface-certified relativistic radiative framework linking Kerr subring asymptotics, floating-point-stable strong-field transport, and observable-level numerical verification. Analytically, we establish two four-image cross-ratio obstructions on spinning shadows and construct two $\mathrm{PSL}(2,\mathbb{C})$ boost-invariant multi-image estimators: a fixed-orbit-label five-image estimator that cancels leading $O\bigl(\exp(-m\gamma_{\mathrm{eff}})\bigr)$ strong-deflection bias while preserving four-image curvature cancellation to $O\bigl(m^2\exp(-2m\gamma_{\mathrm{eff}})\bigr)$, and an equatorial pole-on six- and eight-echo estimator ($\theta_{\mathrm{em}}=\pi/2$) that recovers Lense--Thirring holonomy $\delta_0(a)$ while eliminating secular $(A_\chi+B_\chi m)q^m$ drift to restore $O\bigl(m^3\exp(-m\gamma_0)\bigr)$ convergence in $\gamma_0(a)$. Numerically, subtraction-free Carlson elliptic offsets resolve full polar subring order $n=20$ at $|\delta z_{20}|=1.28\times 10^{-44}$ in standard \texttt{binary64}, Teo-locked three-dimensional \textsc{Encke-CKS} deviation transport in Cartesian Kerr--Schild (CKS) coordinates reaches $6.87\times 10^{-12}$ minimum ($9.68\times 10^{-11}$ terminal) relative Lyapunov error, interval-certified double-zero blow-up $P(r_s+d,1+dz)\equiv d^2 G(d,z)$ regularizes $11{,}286$ trans-sonic states, mass-shell $\Delta$-rationalization stabilizes near-horizon Doppler contraction to $8.33\times 10^{-14}$, and dual Killing-moment returning radiation conserves orbital torque work to $1.67\times 10^{-16}$. Across $96$ strong-field rays and $241$ disk crossings, outgoing-CKS transport and Walker--Penrose polarization recovered without auxiliary ordinary differential equations match an independent $60$-digit Boyer--Lindquist/Carter and Penrose--Walker reference on all $96$ ray fates with $6.21\times 10^{-13}\,\mathrm{rad}$ median first-crossing electric-vector position-angle (EVPA) error and $16.03\times$ half-step fourth-order convergence. Native $2048\times 1152$ renders achieve a root-mean-square (RMS) normalized visibility-amplitude difference of $3.81\times 10^{-7}$ between certified mixed precision and full \texttt{FP64} over $0.5$--$35\,\mathrm{G}\lambda$, compared with $5.19\times 10^{-3}$ for a composite uncertified \texttt{FP32} cutoff control. A $1{,}024$-ray ring-annulus adjoint self-test stores $64\,\mathrm{KiB}$ of endpoint states, reducing persistent-state storage by a factor of $1{,}135$ relative to the same-step trajectory tape, and recovers $a_{\mathrm{true}}=0.94M$ from $a_0=0.80M$ to $3.33\times 10^{-16}M$ in eight same-solver iterations. Under a discrete-Fourier-transform (DFT)-verified closure protocol on public Event Horizon Telescope data, stationary 2K syntheses yield diagonal-thermal closure-phase residuals $\chi^2_{\nu,\mathrm{CP}}$ of $2.99$ versus $1.20$ for the frozen EHT reference on M87* ($0.984$ image correlation) and $10.84$ versus $2.87$ on Sagittarius~A* ($0.842$ direct correlation; $0.983$ across paired noiseless regularized maximum-likelihood reconstructions).
\end{abstract}

\maketitle
\raggedbottom

\section{Introduction}
\label{sec:intro}

Direct millimeter very-long-baseline interferometry (VLBI) of Messier~87* and Sagittarius~A* by the Event Horizon Telescope (EHT) \cite{Falcke2000,EHTM87I,EHTM87VII,EHTSgrAI}, together with proposed space-ground interferometers such as the Black Hole Explorer (BHEX) designed to isolate $n\ge 1$ photon subrings \cite{Johnson2020,GrallaLupsasca2020a,Hadar2021,BHEX2024}, has elevated relativistic ray tracing in Kerr spacetime \cite{Kerr1963,Carter1968,Bardeen1972,Chandrasekhar1983} from qualitative visualization into a precision theoretical problem. Over the past five decades, two distinct computational lineages have developed. Semi-analytic Boyer--Lindquist integrators \cite{Cunningham1975,Luminet1979,RauchBlandford1994,BeckwithDone2005,DexterAgol2009,YangWang2013,CardenasAvendano2023} and covariant radiative transfer codes coupled to general-relativistic magnetohydrodynamic (GRMHD) simulations \cite{Gammie2003,Vincent2011,Chan2013,Dexter2016,Moscibrodzka2018,Bronzwaer2018,White2022,Prather2021} prioritize critical-curve asymptotics, polarized synchrotron visibilities, or grid-based plasma post-processing. Conversely, wide-field optical renderers pioneered by \emph{Interstellar}'s DNGR pipeline \cite{James2015,Bacchini2018,Luminet2019} resolve strong-field lensing of starfields, nebulae, and thin accretion disks at multi-megapixel resolution, yet commonly rely on heuristic inner-disk terminations, uncorrelated procedural noise, empirical RGB color ramps, and unguarded single-precision arithmetic.

Unifying rigorous strong-field theory with native $7680\times 4320$ (8K) spectral synthesis exposes a foundational principle: \emph{exact vacuum geodesic equations do not automatically render an imaging pipeline mathematically or physically consistent across its internal interfaces}. Even when every photon trajectory satisfies Hamilton's equations in an exact Kerr chart, four severe analytical or numerical breakdowns arise precisely along the singular submanifolds that shape horizon-scale observables:

\begin{enumerate}
\item \emph{Celestial conformal gauge mixing and IEEE-754 subring cancellation ($r\to r_0$):} On the observer's celestial sphere $S^2\simeq\widehat{\mathbb{C}}$, special-relativistic observer boosts act as fractional linear $\mathrm{PSL}(2,\mathbb{C})$ M\"obius transformations \cite{PenroseRindler1984,Terrell1959,LebedevLake2013}. Naive pinhole-plane cross-ratios violate Lorentz invariance, whereas static Schwarzschild subring formulas \cite{Darwin1959,Bozza2002,BisnovatyiKogan2008} break down on spinning shadows due to circular-cut phase collapse and Lense--Thirring holonomy shifts. Numerically, storing successive subring intersections $z_n = z_* + \delta z_n$ ($\delta z_n\propto\ee^{-n\Gamma}$) in global sky coordinates exhausts all $53$ significand bits of IEEE-754 \texttt{binary64} by full polar order $n=8$ ($|\delta z_8|\approx 2.1\times 10^{-18} < \varepsilon_{64}|z_*|$), rounding $z_n - z_*$ to exact zero by significand absorption long before high-order universality is reached.

\item \emph{Polar-axis coordinate poles and horizon-capture ambiguity ($\theta\to 0,\pi$ and $r\to r_+$):} Standard Boyer--Lindquist expressions for Carter's fourth invariant \cite{Carter1968} contain $\csc^2\theta$ poles that stall rays crossing the spin axis, ad hoc radial cutoffs $r < r_+ + \epsilon$ prematurely absorb grazing high-order photon-ring orbits, and parallel-transporting a four-vector polarization tetrad along every geodesic \cite{Connors1980,Himwich2020} inflates register pressure on massively parallel GPUs.

\item \emph{Trans-sonic saddle degeneracy and near-horizon mass-shell cancellation ($r_+<r\le r_{\ISCO}$):} The annulus $r_+ < r < r_{\ISCO}$ is an \emph{exterior plunging zone} outside the event horizon rather than the black-hole interior \cite{PageThorne1974,Cunningham1975,Abramowicz2013,MummeryBalbus2023,MummeryStone2024}. Modulating density and temperature independently violates mass and enthalpy conservation, yet solving the exact polytropic relativistic Bernoulli--Euler octic \cite{Abramowicz1978} encounters an algebraic double zero at the sonic saddle $r_s$ where direct root subtraction loses half its precision and diverges as $|r-r_s|^{-1}\sqrt{\varepsilon_{\mathrm{mach}}}$. Closer still to $r_+$, direct outgoing Kerr--Schild evaluation of the comoving photon energy $-p_\mu u^\mu$ suffers $(r-r_+)^{-1}$ normalization cancellation, producing $>10^3\%$ errors and nonpositive energies in \texttt{binary32}.

\item \emph{Rotational torque work in returning radiation and discrete-vs-continuum adjoint gaps:} Cunningham returning radiation \cite{Cunningham1976,Dauser2022} cannot be modeled by a single scalar photon-number transfer matrix because differential frame-dragging shear converts axial angular-momentum flux into mechanical orbital work $\Omega\Delta L_z$. Meanwhile, reverse-mode automatic differentiation (AD) of explicit Runge--Kutta integrators across an 8K image requires $66.9\,\mathrm{GB}$ of trajectory tape even at $1\,\mathrm{spp}$, and exact discrete AD of binned radiative operators can agree with finite differences to $10^{-10}$ while the underlying continuum angular integral remains unconverged across caustics \cite{Li2018}.
\end{enumerate}

\begin{figure*}[!tbp]
\centering
\includegraphics[width=\textwidth]{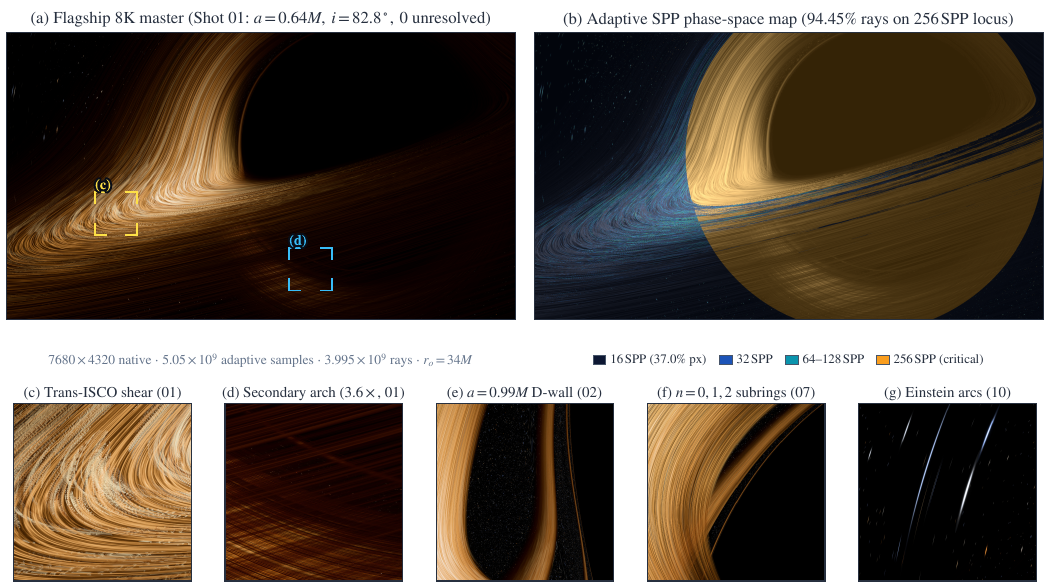}
\caption{Native 8K relativistic radiative synthesis and hardware phase-space sampling in \textsc{KerrLux}. (a)~Flagship close-up render \texttt{Shot\,01} ($7680\times 4320$, spin $a=0.64M$, inclination $i=82.8^\circ$, $r_o=34M$, $5.05\times 10^9$ adaptive samples, $3.995\times 10^9$ traced geodesics, zero unresolved rays, out-of-gamut sky purple-pixel fraction $2.41\times 10^{-7}$), marking crop regions (c) and (d). (b)~Equal-scale 2K hardware adaptive sample-per-pixel (SPP) telemetry overlaid semi-transparently onto disk luminance: two-tier $4\times 4$ Laplacian-gated tile anchors prune $37.0\%$ of smooth sky and outer-disk pixels at $16\,\mathrm{SPP}$ while concentrating $94.45\%$ of ray evaluations onto the contoured $256\,\mathrm{SPP}$ critical strong-deflection locus. (c)--(g)~Uninterpolated $640\times 640$ native 8K sub-regions isolating (c)~trans-ISCO streamline shear ridges and (d)~secondary lensed lower arches ($3.6\times$ linear display lift, \texttt{Shot\,01}), (e)~the vertically flattened prograde D-shadow wall at $a=0.99M$ (\texttt{Shot\,02}), (f)~translucent $n=0,1,2$ photon subrings (\texttt{Shot\,07}), and (g)~tangentially stretched Einstein-ring stellar arcs (\texttt{Shot\,10}).}
\label{fig:overview}
\end{figure*}

\begin{table*}[!tbp]
\caption{Three-tier hierarchy of theoretical, numerical-interface, and computational/observational components in \textsc{KerrLux}, contrasting standard ray-tracing failure modes against our formulations and quantitative verification bounds.}
\label{tab:interface_overview}
\begin{ruledtabular}
\scriptsize
\setlength{\tabcolsep}{3pt}
\begin{tabular}{@{}p{0.16\textwidth}p{\dimexpr0.25\textwidth-2\tabcolsep\relax}p{\dimexpr0.28\textwidth-2\tabcolsep\relax}p{\dimexpr0.31\textwidth-2\tabcolsep\relax}@{}}
\tblleft Interface & \tblleft Standard Failure Mode & \tblleft \textsc{KerrLux} Formulation & \tblleft Quantitative Bound / Certificate \\
\hline
\multicolumn{4}{@{}p{\textwidth}@{}}{\emph{Tier I: Observer-Invariant Subring Asymptotics and Subtraction-Free Critical-Shell Solvers}} \\
\tblleft Subring Theory & \tblleft Boost bias; $\operatorname{Im}\chi=0$; pole shift & \tblleft 5-img Schwarzian; 6/8-echo pole-on & \tblleft $3.4\times 10^4$--$8.4\times 10^5\times$ vs.\ 4-img; $O(m^3\exp(-m\gamma_0))$ \\
\tblleft Deep Subrings & \tblleft \texttt{f64} $z_n-z_*$ rounds to $0$ at $n\ge 8$ & \tblleft Subtraction-free \textsc{Carlson-RF20} + \textsc{Encke} & \tblleft $n=20$ ($|\delta z_{20}|=1.28\times 10^{-44}$); $\gamma_L$: $6.9\times 10^{-12}$ \\
\hline
\multicolumn{4}{@{}p{\textwidth}@{}}{\emph{Tier II: Safeguarded and Interval-Certified Singular-Interface Hydrodynamics, Horizon Regularization, and Hidden-Symmetry Algebra}} \\
\tblleft Sonic Plunge & \tblleft Octic double root $\propto |d|^{-1}\sqrt{\varepsilon}$ & \tblleft Blow-up $P\equiv d^2 G(d,z)$ + interval bracket & \tblleft $11{,}286/11{,}286$ cert.; $e_z\le 2.8\times 10^{-13}$ \\
\tblleft Horizon $-p_\mu u^\mu$ & \tblleft $(r-r_+)^{-1}$ cancellation ($1{,}117\%$ \texttt{f32}) & \tblleft Mass-shell $\Delta$-rationalization + \texttt{f64} launch & \tblleft $5.38\times 10^{-5}$ mixed; $8.33\times 10^{-14}$ \texttt{f64} \\
\tblleft Returning Flux & \tblleft Photon-count matrix omits $\Omega\Delta L_z$ work & \tblleft Dual Killing moments $(K^E_{ij},K^L_{ij})$ on $\mathbf{F}_{\mathrm{PT}}$ & \tblleft $q_w\le 0.0535<1$; work err $1.67\times 10^{-16}$ \\
\tblleft Launch Invariants & \tblleft $\csc^2\theta$ Carter blow-up on spin axis & \tblleft Polynomial CKS CKY $(E_0,L_{z0},\mathcal{K}_0)$ & \tblleft Smooth at $\mu=\pm 1$; BL match $\le 5.6\times 10^{-14}$ \\
\tblleft Horizon Capture & \tblleft Ad hoc $r<r_++\epsilon$ clips subrings & \tblleft Fast sufficient Bernstein hull on $[r_+,r_1]$ & \tblleft $\min_k b_k > 0 \Rightarrow R>0$ ($0$ false hits) \\
\tblleft Polarization \& Hit & \tblleft 4-ODE regs; unverified BL transfer & \tblleft Zero-ODE CKY EVPA vs.\ 60-digit BL/PW & \tblleft $96/96$ fate; $m=1$ EVPA $6.2\times 10^{-13}\,\mathrm{rad}$; $h/2$: $16.03\times$ \\
\tblleft Exterior Far Field & \tblleft Costly RK4 steps across $r\gg M$ & \tblleft Cauchy-gated cubic Mino ($N\in\{18,20\}$) & \tblleft $208/208 < \sqrt{3}B_{\mathrm{ang}}$; $|\Delta\mathbf{x}|\le 3.9\times 10^{-12}M$ \\
\tblleft Metric \& RHS & \tblleft BL $\theta=0,\pi$ \& $r_+$ poles; $O(N_\Gamma)$ ops & \tblleft 110-FLOP scalar-collapsed CKS + $\Delta t_{\CKS}$ & \tblleft Exact $-\det(g)=1$; $+7\,\mathrm{FLOPs}$ time \\
\hline
\multicolumn{4}{@{}p{\textwidth}@{}}{\emph{Tier III: Symplectic Adjoint Spin Inversion, Space-VLBI Visibility Payoff, and Empirical EHT Diagnostics}} \\
\tblleft Symplectic Adjoint & \tblleft $70.9\,\mathrm{MiB}$ 2K ring tape ($66.9\,\mathrm{GB}$ 8K) & \tblleft $64\,\mathrm{B/ray}$ midpoint \textsc{Adjoint-CKS} solver & \tblleft $6.57\times 10^{-11}$ grad; self-test $3.33\times 10^{-16}M$ \\
\tblleft GPU \& Long-Baseline & \tblleft Register spill; \texttt{f32} cutoff visibility error & \tblleft $254/255$ regs ($0\,\mathrm{B}$ spill); certified mixed & \tblleft $0.5$--$35\,\mathrm{G}\lambda$ RMS $3.81\times 10^{-7}$ vs.\ $5.19\times 10^{-3}$ \\
\tblleft Millimeter VLBI & \tblleft Sign/protocol mismatch vs.\ EHT RML & \tblleft DFT-verified 230/86 GHz + frozen ref. & \tblleft M87* $\chi^2_{\nu,\mathrm{CP}}=2.99$ (ref.\ $1.20$); Sgr A* $10.84$ ($2.87$) \\
\end{tabular}
\end{ruledtabular}
\end{table*}

\begin{figure*}[!tbp]
\centering
\includegraphics[width=\textwidth]{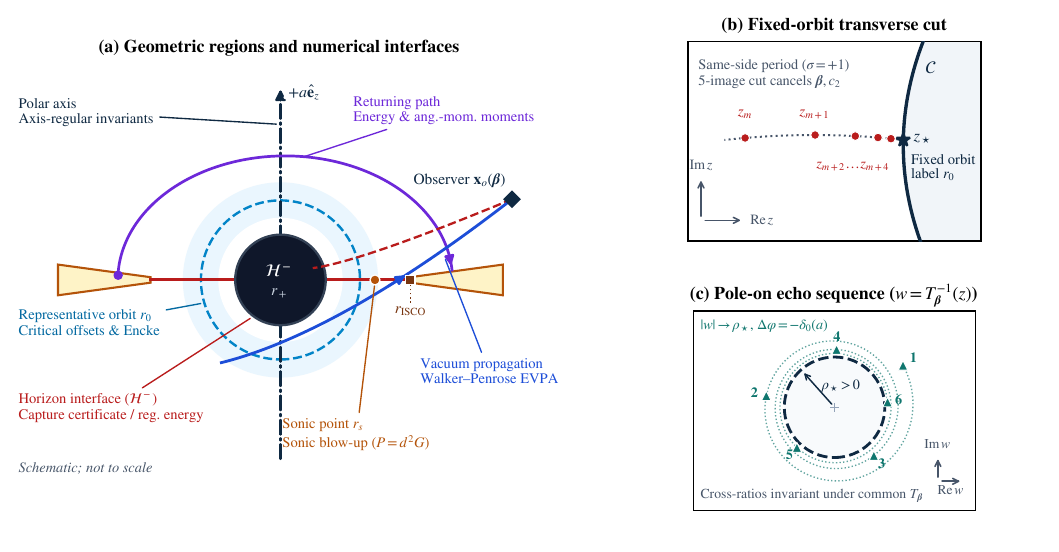}
\caption{Geometric regions, certified numerical interfaces, and distinct celestial subring constructions in \textsc{KerrLux}. (a)~Schematic meridional cross-section (not to scale; $\mathcal{H}^-$ denotes the past outer horizon crossed by backward-traced arriving rays in outgoing-CKS coordinates) mapping each physical region to its mathematical interface: the polar axis $\theta=0,\pi$ [axis-regular polynomial CKY invariants $(E_0,L_{z0},\mathcal{K}_0)$], the spherical photon-shell band with representative orbit $r_0$ (\textsc{Carlson-RF20} critical offsets and 3D \textsc{Encke-CKS} deviation), vacuum polarization propagation (zero-ODE Walker--Penrose $\kappa_{\WP}$), the exterior plunging sheet separating $r_{\ISCO}$ from the sonic saddle $r_s$ [double-zero blow-up $P(r_s+d,1+dz)\equiv d^2 G(d,z)=0$], the horizon interface $r_+$ (degree-4 Bernstein capture certificate and $\Delta$-regularized $-p_\mu u^\mu$), and disk-to-disk returning paths [dual Killing moments $(K^E_{ij},K^L_{ij})$]. (b)~Local celestial stereographic construction for Theorem~\ref{thm:schwarzian}: five same-side ($\sigma=+1$) subring intersections $\{z_{m+j}\}_{j=0}^4$ along a smooth cut anchored to a fixed spherical-orbit label $r_0$ approach $z_\star\in\mathcal{C}$ and cancel observer boost $\bm{\beta}$ and quadratic curvature $c_2$. (c)~Separate equatorial pole-on hotspot configuration ($\theta_o=0^\circ, \theta_{\mathrm{em}}=\pi/2$, Theorem~\ref{thm:poleon}) in de-boosted coordinate $w=T_{\bm{\beta}}^{-1}(z)$: six discrete echoes converge radially onto the nonzero-radius critical circle $|w|=\rho_\star>0$ [Eq.~\eqref{eq:poleon_spiral}] with azimuthal step $-\delta_0(a)$, keeping cross-ratios invariant under any common $T_{\bm{\beta}}$.}
\label{fig:spacetime_schematic}
\end{figure*}

\textsc{KerrLux} connects analytic multi-image constructions, floating-point-stable strong-field transport, and observable-level numerical verification across three coordinated levels (Figs.~\ref{fig:overview}--\ref{fig:spacetime_schematic} and Table~\ref{tab:interface_overview}):
\begin{enumerate}
\item \emph{Analytical constructions:} Fixed-orbit-label five-image strong-deflection bias cancellation, boosted equatorial pole-on six- and eight-echo secular-mode elimination, and explicit asymptotic remainder bounds across both configurations.
\item \emph{Stable numerical interfaces:} Subtraction-free \textsc{Carlson-RF20} critical offsets ($n=20$), Teo-locked 3D \textsc{Encke-CKS} deviation transport, interval-certified trans-sonic blow-up, near-horizon mass-shell $\Delta$-rationalization, dual Killing-moment returning radiation, and independent $60$-digit Boyer--Lindquist/Penrose--Walker transfer verification.
\item \emph{Observable and inverse computations:} Native 2K long-baseline visibility controls ($0.5$--$35\,\mathrm{G}\lambda$), low-memory $64\,\mathrm{KiB}$ ring-annulus spin recovery, and DFT-verified same-protocol Event Horizon Telescope closure comparisons, backed by a zero-spill $1{,}649$-line C++17/CUDA/Python optical engine.
\end{enumerate}

The remainder of this paper is organized as follows. Section~\ref{sec:geometry} derives the scalar-collapsed outgoing-CKS super-Hamiltonian, polynomial Conformal Killing--Yano invariants, Bernstein horizon-capture certificate, Cauchy-gated Mino exterior jump, and zero-ODE Walker--Penrose polarization recovery. Section~\ref{sec:subrings} proves two four-image cross-ratio counterexamples alongside our boost-invariant five-image Schwarzian and six-echo pole-on Aitken theorems, verified numerically via \textsc{Carlson-RF20} and 3D \textsc{Encke-CKS}. Section~\ref{sec:matter} establishes the double-zero blow-up of the octic relativistic sonic saddle, near-horizon mass-shell $\Delta$-desingularization, and the dual Killing-moment returning-radiation operator. Section~\ref{sec:spectra} treats covariant CIE 1931 blackbody colorimetry and Fraunhofer pupil diffraction. Section~\ref{sec:gpu} presents the reversible symplectic \textsc{Adjoint-CKS} integrator and zero-spill multi-GPU engine, Sec.~\ref{sec:atlas} documents orthogonal parameter sweeps and the $16$-scene 8K atlas, Sec.~\ref{sec:vlbi} benchmarks a modular 230/86\,GHz polarized synchrotron extension against public Event Horizon Telescope observations of M87*, Sagittarius~A*, and Centaurus~A, and Sec.~\ref{sec:discussion} summarizes model scope boundaries. \hyperref[app:identities]{Appendix} collects explicit asymptotic and algebraic proofs. Throughout, we adopt geometric units $G=c=M=1$ with metric signature $(-,+,+,+)$, restore physical constants $(G,c,h_{\mathrm{P}},k_B,M_\odot)$ explicitly in Planckian radiative schedules, and evolve future-directed null four-momenta $p^\mu$ backward from the camera ($\Delta\lambda < 0$).

\section{Covariant outgoing-CKS geometry, hidden Killing--Yano symmetry, and certified terminations}
\label{sec:geometry}

\subsection{Scalar-collapsed outgoing-CKS super-Hamiltonian and boosted ZAMO camera}
\label{sec:cks_hamiltonian}

Because backward ray tracing evolves future-directed arriving photons into the causal past ($\Delta\lambda < 0$), captured trajectories cross the past outer event horizon $\mathcal{H}^-$ at $r_+ = 1 + \sqrt{1-a^2}$. To eliminate coordinate singularities across both $r=r_+$ and the polar spin axis $x=y=0$, we formulate phase-space transport in outgoing Cartesian Kerr--Schild (CKS) coordinates $x^\mu = (t,x,y,z)$ \cite{Kerr1963,Visser2007,James2015}. The oblate spheroidal radius $r(\mathbf{x})>0$ is defined implicitly by the depressed quartic
\begin{align}
r^4 - \bigl(|\mathbf{x}|^2 - a^2\bigr)r^2 - a^2 z^2 &= 0, \quad
q \equiv x^2 + y^2 + z^2 - a^2, \nonumber\\
\Sigma \equiv \sqrt{q^2 + 4a^2 z^2} &= r^2 + \frac{a^2 z^2}{r^2},
\label{eq:cks_quartic}
\end{align}
with unique positive root $r = \sqrt{(q+\Sigma)/2}$. Introducing the Kerr scalar function $f(\mathbf{x})$ and the outgoing principal null covector $\ell_\mu(\mathbf{x})$ (satisfying $\eta^{\mu\nu}\ell_\mu\ell_\nu = g^{\mu\nu}\ell_\mu\ell_\nu = 0$ and encoding prograde spin $+a$ around $+\hat{\mathbf{e}}_z$),
\begin{align}
f(\mathbf{x}) &= \frac{2r^3}{r^4 + a^2 z^2} = \frac{2r}{\Sigma}, \qquad
\rho^2 \equiv r^2 + a^2, \nonumber\\
\ell_\mu &= \bigl(-1,\, \bm{\ell}\bigr) = \left(-1,\, \frac{rx-ay}{\rho^2},\, \frac{ry+ax}{\rho^2},\, \frac{z}{r}\right),
\label{eq:cks_null_vector}
\end{align}
the covariant and contravariant metrics take exact rank-one perturbations of Minkowski spacetime $\eta_{\mu\nu}=\operatorname{diag}(-1,1,1,1)$:
\begin{align}
g_{\mu\nu} &= \eta_{\mu\nu} + f\,\ell_\mu\ell_\nu, \qquad
g^{\mu\nu} = \eta^{\mu\nu} - f\,\ell^\mu\ell^\nu, \nonumber\\
\ell^\mu &\equiv \eta^{\mu\nu}\ell_\nu = (1,\bm{\ell}), \qquad
-\det\bigl(g_{\mu\nu}\bigr) \equiv 1.
\label{eq:cks_metric}
\end{align}
Stationarity ($\partial_t g^{\mu\nu}=0$) and axisymmetry preserve Killing energy $E \equiv -p_t > 0$ and axial angular momentum $L_z \equiv x p_y - y p_x$. Evaluating the null super-Hamiltonian $\mathcal{H}(x,p)=\frac{1}{2}g^{\mu\nu}p_\mu p_\nu = 0$ in terms of the null contraction $\Lambda \equiv \ell^\mu p_\mu = p_t + \bm{\ell}\cdot\mathbf{p}$ yields
\begin{equation}
\mathcal{H}(\mathbf{x},p_\mu) = \frac{1}{2}\Bigl(|\mathbf{p}|^2 - p_t^2 - f\,\Lambda^2\Bigr) = 0.
\label{eq:super_hamiltonian}
\end{equation}

Rather than evaluating $40$ independent metric derivatives or $64$ Christoffel symbols, we collapse $\partial_i\mathcal{H}$ analytically into scalar contractions that reuse $\Sigma^{-1}$, $\rho^{-2}$, and $\Lambda$ already formed during metric evaluation. Differentiating Eq.~\eqref{eq:cks_quartic} implicitly gives $\partial_i r$, while defining $\bm{\mathcal{C}}(\mathbf{p}) \equiv \bigl(\frac{r p_x + a p_y}{\rho^2},\, \frac{r p_y - a p_x}{\rho^2},\, \frac{p_z}{r}\bigr) = (\partial\Lambda/\partial\mathbf{x})|_r$ yields the exact contraction identity $(\partial\Lambda/\partial r)|_{\mathbf{x}} = -\bm{\ell}\cdot\bm{\mathcal{C}}(\mathbf{p})$ alongside
\begin{align}
\partial_i r &= \frac{r^2 x_i + a^2 z\,\delta_{iz}}{r\,\Sigma}, \nonumber\\
\frac{1}{2}\partial_i f &= f\,\frac{\Sigma - 2q}{2r\Sigma}\,\partial_i r - \frac{a^2 \ell_z f}{r\Sigma}\,\delta_{iz}, \label{eq:grad_r_f}\\
\partial_i \Lambda &= \mathcal{C}_i(\mathbf{p}) - \bigl(\bm{\ell}\cdot\bm{\mathcal{C}}(\mathbf{p})\bigr)\,\partial_i r.
\label{eq:grad_lambda}
\end{align}
Substituting Eqs.~\eqref{eq:grad_r_f}--\eqref{eq:grad_lambda} into Hamilton's canonical equations $\dot{x}^\mu = \partial\mathcal{H}/\partial p_\mu$ and $\dot{p}_i = -\partial\mathcal{H}/\partial x^i$ yields the complete phase-space evolution system (totalling $110$ floating-point operations per stage including two-step FMA reciprocal refinements, plus $+7\,\mathrm{FLOPs}$ for retarded CKS coordinate time $t_{\CKS}$):
\begin{align}
\dot{\mathbf{x}} &= \mathbf{p} - f\Lambda\,\bm{\ell}, \qquad
\dot{t}_{\CKS} = -p_t - f\Lambda, \label{eq:cks_xdot}\\
\dot{p}_i &= f\Lambda\,\mathcal{C}_i(\mathbf{p}) + f\Lambda\!\left[\Lambda\,\frac{\Sigma - 2q}{2r\Sigma} - \bm{\ell}\cdot\bm{\mathcal{C}}(\mathbf{p})\right]\partial_i r \nonumber\\
&\quad - \frac{a^2 \ell_z f\Lambda^2}{r\Sigma}\,\delta_{iz}.
\label{eq:cks_pdot}
\end{align}

\begin{figure*}[!tbp]
\centering
\includegraphics[width=\textwidth]{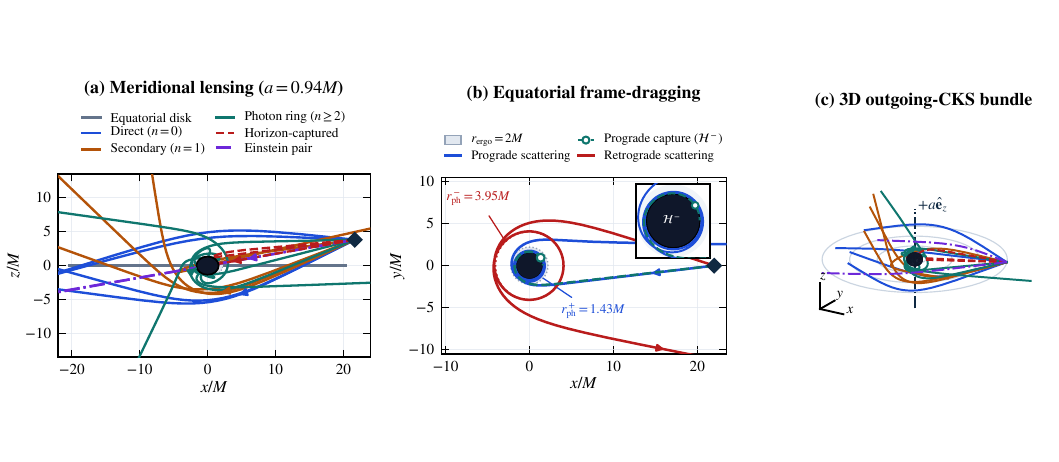}
\caption{Equal-aspect outgoing-CKS null-geodesic topology and Lense--Thirring frame-dragging asymmetry at spin $a=0.94M$ ($r_+=1.341M$, camera at $r_o=22M$; arrows indicate backward ray-tracing direction $\Delta\lambda<0$ from $\mathbf{x}_o$). (a)~Meridional $(x,z)$ projection ($i=80^\circ$) decomposing direct disk intersections ($n=0$), secondary arches ($n=1$), multi-half-orbit photon-ring trajectories ($n\ge 2$), horizon-captured rays crossing $\mathcal{H}^-$ smoothly without coordinate hang-up, and an Einstein-ring background pair. (b)~Equatorial $(x,y)$ plane ($z=0$, where constant-$r$ loci are exact circles of Euclidean radius $R_{\mathrm{eq}}(r)=\sqrt{r^2+a^2}$), contrasting near-critical prograde scattering ($r_{\min}=1.441M > r_{\mathrm{ph}}^+=1.425M$, returning to the exterior) against an exact prograde horizon-capture geodesic ($s_x=-0.1115$, $L_z/E=2.558M$, crossing $\mathcal{H}^-$ monotonically at $r_+=1.3412M$ with $\max|\mathcal{H}|\le 6.01\times 10^{-12}$; inset zooms into $\mathcal{H}^-$ and $r_{\mathrm{ph}}^+$) and retrograde scattering outside $r_{\mathrm{ph}}^-=3.946M$ ($r_{\min}=3.953M$). (c)~Corresponding 3D trajectories $(x/M,y/M,z/M)$ of the sixteen meridional rays in panel~(a) with true box aspect.}
\label{fig:cks_bundle}
\end{figure*}

To initialize rays for an arbitrary relativistic observer at $\mathbf{x}_o$ moving with 3-velocity $\bm{\beta}=(\beta_{(1)},\beta_{(2)},\beta_{(3)})$ ($|\bm{\beta}|<1$, Lorentz factor $\gamma_b=(1-|\bm{\beta}|^2)^{-1/2}$) relative to the local Zero-Angular-Momentum Observer (ZAMO) \cite{Bardeen1972}, we construct an exact $g_{\mu\nu}$-orthonormal ZAMO tetrad $\{e_{(0)}^\mu, e_{(1)}^\mu, e_{(2)}^\mu, e_{(3)}^\mu\}$ directly in outgoing-CKS coordinates via Gram--Schmidt orthonormalization of $\partial_t + \omega_{\mathrm{ZAMO}}\partial_\phi$ and the spatial basis $(\hat{\mathbf{e}}_\phi,-\hat{\mathbf{e}}_\theta,+\hat{\mathbf{e}}_r)$ (with $+\hat{\mathbf{e}}_r$ pointing radially outward so arriving photons integrated with $\Delta\lambda < 0$ propagate inward from the camera, and $(e_{(1)}^\mu,e_{(2)}^\mu)$ rotated by sensor roll $\psi_{\mathrm{roll}}$). For pinhole screen coordinates $(s_x,s_y)=(\tan\alpha_x,\tan\alpha_y)$, the arriving unit camera-frame photon direction $\mathbf{n}_{\mathrm{cam}} = (-s_x, -s_y, 1)/\sqrt{1+s_x^2+s_y^2}$ undergoes the exact special-relativistic aberration transformation into the ZAMO frame before mapping to covariant CKS momentum:
\begin{align}
E_{\mathrm{ZAMO}} &= \gamma_b\bigl(1 + \bm{\beta}\cdot\mathbf{n}_{\mathrm{cam}}\bigr), \nonumber\\
\mathbf{n}_{\mathrm{ZAMO}} &= \frac{1}{E_{\mathrm{ZAMO}}}\!\left[\mathbf{n}_{\mathrm{cam}} + \gamma_b\bm{\beta} + \frac{\gamma_b^2}{\gamma_b+1}(\bm{\beta}\cdot\mathbf{n}_{\mathrm{cam}})\bm{\beta}\right], \nonumber\\
p_\mu^{(0)} &= E_{\mathrm{ZAMO}}\,g_{\mu\nu}\Bigl(e_{(0)}^\nu + \sum_{a=1}^3 n_{\mathrm{ZAMO}}^{(a)} e_{(a)}^\nu\Bigr),
\label{eq:camera_launch}
\end{align}
satisfying $\mathcal{H}(\mathbf{x}_o,p_\mu^{(0)})=0$ identically to machine precision for all $|\bm{\beta}|<1$ and inclinations $\theta_o\in[0,\pi]$. Figure~\ref{fig:cks_bundle} illustrates the resulting three-dimensional outgoing-CKS ray bundles across meridional lensing orders and equatorial frame-dragging asymmetry ($r_{\mathrm{ph}}^+=1.43M$ vs.\ $r_{\mathrm{ph}}^-=3.95M$ at $a=0.94M$).

\subsection{Axis-regular CKY hidden symmetry, Bernstein capture certificate, and zero-ODE polarization}
\label{sec:cky_bernstein_evpa}

In Boyer--Lindquist coordinates, Carter's constant $\mathcal{Q} = p_\theta^2 + \cos^2\theta\bigl(\csc^2\theta\,L_z^2 - a^2 E^2\bigr)$ diverges algebraically on the polar axis $\sin\theta=0$ unless $L_z=0$ is cancelled analytically. Geometrically, Kerr's hidden integrability stems from the closed rank-2 principal Conformal Killing--Yano (CKY) 2-form $h_{\mu\nu}=-h_{\nu\mu}$ satisfying $\nabla_\alpha h_{\mu\nu} = g_{\alpha\mu}\xi_\nu - g_{\alpha\nu}\xi_\mu$ and its Hodge dual Killing--Yano tensor $f_{\mu\nu} = (\star h)_{\mu\nu}$ satisfying $\nabla_{(\alpha}f_{\mu)\nu}=0$ \cite{WalkerPenrose1970,Kubiznak2009,Frolov2017}. Expanding the Killing--Yano vector $v^\mu \equiv f^{\mu\nu}p_\nu$ directly in outgoing-CKS canonical variables eliminates every trigonometric factor, metric fraction, and $\csc^2\theta$ denominator:
\begin{equation}
v^t = -a p_z, \qquad
\mathbf{v} = \mathbf{x}\times\mathbf{p} + a p_t\,\hat{\mathbf{e}}_z.
\label{eq:cky_vector_v}
\end{equation}
Together with $\mathbf{u} \equiv \mathbf{p} + p_t\bm{\ell}$ and $\Lambda = p_t + \bm{\ell}\cdot\mathbf{p}$, the dual companion covector $b_\mu \equiv h_{\mu\nu}p^\nu$ likewise evaluates in pure division-free polynomials in $(x,y,z,r,\bm{\ell},p_\mu)$:
\begin{align}
b_t &= r\Lambda(1-f) - a(\ell_x p_y - \ell_y p_x), \nonumber\\
\mathbf{b} &= r\mathbf{u} - a\,\hat{\mathbf{e}}_z\times\mathbf{u} + r f\Lambda\,\bm{\ell}, \qquad
\bar{w}^\mu \equiv g^{\mu\nu}b_\nu, \nonumber\\
\mathcal{K} &\equiv g_{\mu\nu}v^\mu v^\nu = g_{\mu\nu}\bar{w}^\mu\bar{w}^\nu = \mathcal{Q} + (L_z - aE)^2 \ge 0,
\label{eq:cky_dual_pair}
\end{align}
with exact mutual orthogonality $g_{\mu\nu}v^\mu\bar{w}^\nu = g_{\mu\nu}p^\mu v^\nu = g_{\mu\nu}p^\mu\bar{w}^\nu = 0$ everywhere outside the ring singularity $(r=0,z=0)$, including directly on the polar axis $\mu \equiv z/r = \pm 1$. Evaluating $(E_0, L_{z0}, \mathcal{K}_0)$ once at camera launch eliminates per-step invariant recomputation and prevents axis dropouts.

\subsubsection{Degree-4 Taylor--Bernstein convex-hull horizon-capture certificate}
With $\mathcal{K}_0\ge 0$ fixed at launch, radial motion obeys $\Sigma^2\dot{r}^2 = R(r)$, where Carter's radial potential is the exact degree-4 polynomial
\begin{equation}
R(r) = \bigl[E_0(r^2+a^2) - a L_{z0}\bigr]^2 - \Delta(r)\,\mathcal{K}_0,
\label{eq:radial_quartic}
\end{equation}
with $\Delta(r) \equiv r^2 - 2r + a^2 = (r-r_+)(r-r_-)$. Along backward tracing ($\Delta\lambda < 0$), a ray moving radially inward ($-\dot{r}_{\mathrm{back}} < 0$, corresponding to an outgoing past-horizon trajectory with $\dot{r} = \dd r/\dd\lambda > 0$ in forward affine conventions) at radius $r_1 > r_+$ is guaranteed to cross $r_+$ monotonically without encountering a radial turning point on $[r_+, r_1]$ if and only if $R(r) > 0$ for all $r\in[r_+, r_1]$. Expanding $R(r_+ + s\,\delta r) = \sum_{j=0}^4 \tilde{c}_j s^j$ for $s = (r-r_+)/\delta r \in [0,1]$ and $\delta r = r_1 - r_+ > 0$, the scaled Taylor coefficients at $r_+$ are
\begin{align}
\tilde{c}_0 &= \bigl[E_0(2r_+) - aL_{z0}\bigr]^2 \ge 0, \nonumber\\
\tilde{c}_1 &= \Bigl(4r_+ E_0\bigl[2r_+ E_0 - aL_{z0}\bigr] - 2(r_+-1)\mathcal{K}_0\Bigr)\delta r, \nonumber\\
\tilde{c}_2 &= \Bigl(2E_0\bigl[2r_+ E_0 - aL_{z0}\bigr] + 4r_+^2 E_0^2 - \mathcal{K}_0\Bigr)(\delta r)^2, \nonumber\\
\tilde{c}_3 &= 4r_+ E_0^2\,(\delta r)^3, \qquad
\tilde{c}_4 = E_0^2\,(\delta r)^4.
\label{eq:taylor_rplus}
\end{align}

\begin{proposition}[Bernstein Convex-Hull Horizon-Capture Certificate]
\label{prop:bernstein}
Let $\mathbf{b}=(b_0,b_1,b_2,b_3,b_4)$ be the degree-4 Bernstein control points of $R(r)$ on $[r_+, r_1]$:
\begin{align}
b_0 &= \tilde{c}_0, \qquad
b_1 = \tilde{c}_0 + \tfrac{1}{4}\tilde{c}_1, \qquad
b_2 = \tilde{c}_0 + \tfrac{1}{2}\tilde{c}_1 + \tfrac{1}{6}\tilde{c}_2, \nonumber\\
b_3 &= \tilde{c}_0 + \tfrac{3}{4}\tilde{c}_1 + \tfrac{1}{2}\tilde{c}_2 + \tfrac{1}{4}\tilde{c}_3, \qquad
b_4 = \sum_{j=0}^4 \tilde{c}_j = R(r_1).
\label{eq:bernstein_ctrl}
\end{align}
If the backward trajectory moves radially inward ($\dd r/\dd(-\lambda) < 0$), satisfies $2r_+ E_0 - aL_{z0} > 0$, and obeys $\min_{0\le k\le 4} b_k > 0$ inside the inner cavity $r_1 < r_{\mathrm{in}}$ (strictly certified via outward-rounded interval arithmetic in the CPU proof harness and enforced via an empirical floating-point safety margin $\min_k b_k > 10^{-5}E_0^2 r_1^4$ in \texttt{kerr.cu}; rays not yet satisfying the condition simply continue RK4 integration), then $R(r) \ge \min_k b_k > 0$ for every $r\in[r_+,r_1]$, providing a fast sufficient horizon-capture certificate in $\sim 25\,\mathrm{FLOPs}$ with zero false-positive terminations of grazing photon-ring rays.
\end{proposition}
\begin{proof}
In the Bernstein basis $B_k^4(s) = \binom{4}{k}s^k(1-s)^{4-k} \ge 0$ ($\sum_{k=0}^4 B_k^4(s)\equiv 1$ on $s\in[0,1]$), $R(r_+ + s\,\delta r) \equiv \sum_{k=0}^4 b_k B_k^4(s)$ lies strictly inside the convex hull of $\{b_k\}_{k=0}^4$. Positivity of all five lower-rounded control points implies $R(r)>0$ throughout $[r_+,r_1]$; by continuity of $|\dot{r}| = \Sigma^{-1}\sqrt{R(r)} > 0$, no turning point exists above $r_+$, and $2r_+ E_0 - aL_{z0} > 0$ ensures regular passage across $\mathcal{H}^-$ in outgoing-CKS coordinates.
\end{proof}

\subsubsection{Cauchy-gated cubic Mino jump and zero-ODE Walker--Penrose polarization}
\begin{figure*}[!tbp]
\centering
\includegraphics[width=\textwidth]{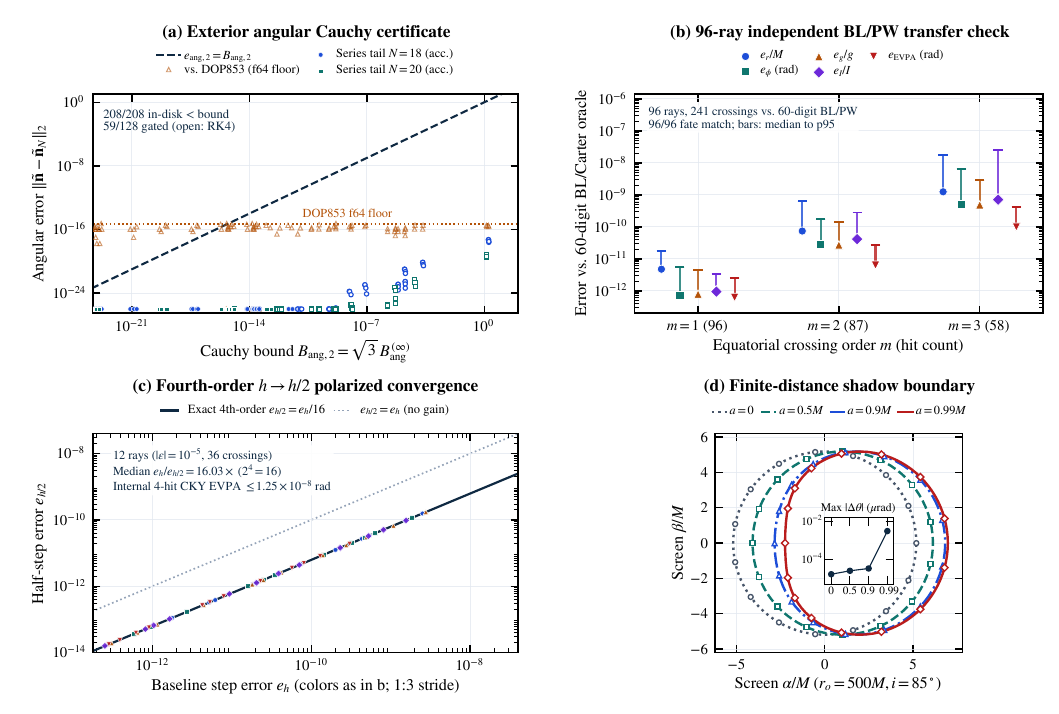}
\caption{Verification of exterior asymptotic jumps, independent 60-digit Boyer--Lindquist/Carter polarized transfer functions, fourth-order step convergence, and finite-distance critical shadows. (a)~Homogeneous angular truncation error $\|\tilde{\mathbf{n}}(\Delta\tilde{\tau})-\tilde{\mathbf{n}}_N(\Delta\tilde{\tau})\|_2$ vs.\ $\sqrt{3}$-Cauchy bound $B_{\mathrm{ang},2}$ across $128$ exterior launches for $N\in\{18,20\}$: all $208/208$ in-disk series remainders ($104$ states; filled markers: $59$ accepted, open markers: $45$ routed to RK4; clipped at $10^{-26}$ for display) lie strictly below $e_{\mathrm{ang},2}=B_{\mathrm{ang},2}$, while raw \texttt{DOP853} differences (triangles) plateau at the $\sim 5\times 10^{-16}$ \texttt{binary64} ODE floor. (b)~Independent $96$-ray ($241$-crossing) polarized transfer-function cross-check across Scene~A $(a/M,\theta_o,r_o/M)=(0.94,17^\circ,50)$ and Scene~B $(0.99,60^\circ,25)$ against a standalone $60$-digit Boyer--Lindquist/Carter elliptic-quadrature and Penrose--Walker screen solver ($96/96$ termination-fate and crossing-count match, zero unresolved rays; markers show medians and vertical bars span $95$th percentiles across $m=1,2,3$). (c)~Paired half-step ($h\to h/2$) convergence across $12$ near-critical rays ($|\epsilon|=10^{-5}$, $36$ crossings, marker colors/shapes as in panel~b, plotted at $1\!:\!3$ rank stride for visual clarity), lying directly on the exact fourth-order line $e_{h/2}=e_h/16$ (median reduction $16.03\times$ across all $36$ crossings; internal $4$-crossing Christoffel EVPA check $\le 1.25\times 10^{-8}\,\mathrm{rad}$). (d)~Traced CKS critical shadow contours (markers) vs.\ exact finite-distance ($r_o=500M$, $i=85^\circ$) ZAMO analytical projections (curves) for $a/M\in\{0,0.5,0.9,0.99\}$ ($360$ angles/spin); inset shows maximum angular discrepancy $|\Delta\theta|\le 3.31\times 10^{-5}\,\mu\mathrm{rad}$ ($a\le 0.9M$) and $3.04\times 10^{-3}\,\mu\mathrm{rad}$ ($a=0.99M$).}
\label{fig:cks_certs}
\end{figure*}

Conversely, once an escaping backward ray ($\dd r/\dd(-\lambda)>0$) passes outside the disk and photon shell ($r_1 > \max(r_{\mathrm{disk}}, 6M)$) with $R'(r_1)>0$, radial and polar motion decouple in Mino time $\dd\tau = \dd\lambda/\Sigma$ \cite{Mino2003}:
\begin{widetext}
\begin{equation}
\Delta\tau_{\infty}(r_1) = \int_{r_1}^{\infty}\frac{\dd r}{\sqrt{R(r)}} = \int_0^{1/r_1}\frac{\dd u}{\sqrt{E_0^2 + \bigl[2a^2 E_0^2 - 2a E_0 L_{z0} - \mathcal{K}_0\bigr]u^2 + 2\mathcal{K}_0 u^3 + \bigl[a^2(aE_0-L_{z0})^2 - a^2\mathcal{K}_0\bigr]u^4}},
\label{eq:mino_jump_integral}
\end{equation}
\end{widetext}
which we evaluate alongside the regularized retarded coordinate-time integral $\Delta t_{\CKS}$ and the radial frame-dragging phase $\alpha_{\mathrm{FD}}(r_1) = \int_{r_1}^\infty a\bigl[\frac{r^2+a^2-a\hat{L}_z}{\Delta(r)} - 1\bigr]\frac{E_0\,\dd r}{\sqrt{R(r)}}$ via 16-node Gauss--Legendre quadrature on $u = 1/r \in [0, 1/r_1]$. Defining the frame-dragging-stripped azimuth $\tilde{\varphi}(\tilde{\tau}) \equiv \varphi_{\mathrm{BL}}(\tilde{\tau}) - \alpha_{\mathrm{FD}}(\tilde{\tau})$ (so $\dd\tilde{\varphi}/\dd\tilde{\tau} = \hat{L}_z\csc^2\theta$ is purely polar) and the unit direction vector $\tilde{\mathbf{n}}(\tilde{\tau}) \equiv (\sin\theta\cos\tilde{\varphi},\,\sin\theta\sin\tilde{\varphi},\,\cos\theta)\in S^2$, all $\csc^2\theta$ poles cancel when differentiating twice with respect to $\tilde{\tau} \equiv E_0\tau$, yielding the pole-free autonomous cubic vector oscillator
\begin{equation}
\tilde{\mathbf{n}}''(\tilde{\tau}) = a^2 \tilde{n}_z(\tilde{\tau})\,\hat{\mathbf{e}}_z - \Bigl(\hat{\mathcal{Q}} + \hat{L}_z^2 + 2a^2 \tilde{n}_z(\tilde{\tau})^2\Bigr)\tilde{\mathbf{n}}(\tilde{\tau}),
\label{eq:cubic_mino_ode}
\end{equation}
where $(\hat{\mathcal{Q}},\hat{L}_z) \equiv (\mathcal{Q}/E_0^2,\, L_{z0}/E_0)$. Expanding $\tilde{\mathbf{n}}(\Delta\tilde{\tau}) = \sum_{m=0}^{N} \mathbf{a}_m (\Delta\tilde{\tau})^m$ ($N=18$ in the runtime CUDA header, $N=20$ in the asymptotic validation harness) generates $\mathbf{a}_{m+2}$ recursively via Cauchy convolution $s_m = \sum_{j=0}^m (\mathbf{a}_j)_z(\mathbf{a}_{m-j})_z$, followed by rigid azimuthal rotation around $\hat{\mathbf{e}}_z$ by $\alpha_{\mathrm{FD}}(r_1)$. On the Picard-certified complex disk $|\zeta|\le \rho_C \equiv \min\bigl(0.70/\|\tilde{\mathbf{n}}'(0)\|_\infty,\, \sqrt{0.28/(|\hat{\mathcal{Q}}+\hat{L}_z^2-a^2|+9a^2)}\bigr)$ [subject to $\frac{1}{2}\rho_C^2(|\hat{\mathcal{Q}}+\hat{L}_z^2-a^2|+25a^2)<1$, bounding $\|\tilde{\mathbf{n}}(\zeta)\|_\infty \le M_\rho = 2$], Cauchy's integral inequality bounds the degree-$N$ truncation remainder:
\begin{equation}
\bigl\|\tilde{\mathbf{n}}(\Delta\tilde{\tau}) - \tilde{\mathbf{n}}_{N}(\Delta\tilde{\tau})\bigr\|_2 \le \frac{\sqrt{3}\,M_\rho\,\bigl(|\Delta\tilde{\tau}|/\rho_C\bigr)^{N+1}}{1 - |\Delta\tilde{\tau}|/\rho_C}.
\label{eq:cauchy_tail}
\end{equation}
Evaluating all $128$ exterior launch states ($r_1\in\{29,80\}M$, $i\in\{0^\circ,17^\circ,60^\circ,90^\circ\}$) at both runtime degree $N=18$ and validation degree $N=20$ confirms that $104/128$ states lie strictly inside the analyticity disk $|\Delta\tilde{\tau}|<\rho_C$, and all $208/208$ in-disk polynomial evaluations satisfy Eq.~\eqref{eq:cauchy_tail} identically [$e_{\mathrm{ang},2}\le B_{\mathrm{ang},2}\equiv\sqrt{3}\,B_{\mathrm{ang}}^{(\infty)}$, Fig.~\ref{fig:cks_certs}(a); once the series tail drops below $\sim 5\times 10^{-16}$, raw numerical comparison against \texttt{DOP853} reflects the IEEE-754 \texttt{binary64} ODE roundoff floor]. Enforcing the runtime acceptance gate accepts $59/128$ trajectories directly to the $r=500M$ matching sphere with end-to-end differences $|\Delta\mathbf{x}|\le 3.90\times 10^{-12}M$ and $|\Delta t|\le 2.19\times 10^{-11}M$ against \texttt{DOP853}, while routing all $69/128$ higher-step cases back to RK4.

Finally, for linear synchrotron polarization ($p^\mu f_\mu = 0$, $f^\mu f_\mu = 1$, $p^\nu\nabla_\nu f^\mu = 0$), the complex Walker--Penrose constant \cite{WalkerPenrose1970,Connors1980,Himwich2020,FrenetWP2026} reduces in terms of our polynomial CKY pair $(v^\mu,\bar{w}^\mu)$ [Eqs.~\eqref{eq:cky_vector_v}--\eqref{eq:cky_dual_pair}] to two conserved real inner products:
\begin{align}
\kappa_1 &\equiv g_{\mu\nu}f^\mu \bar{w}^\nu, \qquad
\kappa_2 \equiv g_{\mu\nu}f^\mu v^\nu, \nonumber\\
\kappa_{\WP} &= \kappa_1 + \ii\kappa_2, \qquad
\kappa_1^2 + \kappa_2^2 = \mathcal{K}_0\,(g_{\mu\nu}f^\mu f^\nu) = \mathcal{K}_0.
\label{eq:wp_cky_projections}
\end{align}
For non-principal-null geodesics satisfying $\mathcal{K}_0 > 0$, $\{v^\mu/\sqrt{\mathcal{K}_0},\, \bar{w}^\mu/\sqrt{\mathcal{K}_0}\}$ spans the screen-transverse subspace orthogonal to $p^\mu$ modulo longitudinal multiples of $p^\mu$, so parallel transport requires zero auxiliary differential equations. Preconditioning $(v^\mu,\bar{w}^\mu)$ into the observer's spatial rest subspace orthogonal to $e_{(0)}^\mu$ ($\omega_{\mathrm{obs}} \equiv -g_{\mu\nu}e_{(0)}^\mu p^\nu > 0$) via $\tilde{v}^\mu = v^\mu + \omega_{\mathrm{obs}}^{-1}(g_{\alpha\beta}e_{(0)}^\alpha v^\beta)p^\mu$ and $\tilde{w}^\mu = \bar{w}^\mu + \omega_{\mathrm{obs}}^{-1}(g_{\alpha\beta}e_{(0)}^\alpha \bar{w}^\beta)p^\mu$ eliminates longitudinal cancellation when projecting onto the camera screen triad $\{e_{(1)}^\mu, e_{(2)}^\mu\}$:
\begin{align}
\tilde{f}^\mu &= \frac{\kappa_1 \tilde{w}^\mu + \kappa_2 \tilde{v}^\mu}{\mathcal{K}_0}, \nonumber\\
f_{\mathrm{cam}}^{(a)} &= g_{\mu\nu}e_{(a)}^\mu\tilde{f}^\nu \; (a=1,2), \nonumber\\
\psi_e &\equiv \psi_{\mathrm{EVPA}} = \operatorname{atan2}\!\bigl(f_{\mathrm{cam}}^{(2)},\, f_{\mathrm{cam}}^{(1)}\bigr), \nonumber\\
\begin{pmatrix} Q_{\nu,\mathrm{obs}} \\ U_{\nu,\mathrm{obs}} \end{pmatrix}
&= g_{\mathrm{rel}}^3
\begin{pmatrix} \cos 2\psi_e & -\sin 2\psi_e \\ \sin 2\psi_e & \cos 2\psi_e \end{pmatrix}
\begin{pmatrix} Q_{\nu_{\mathrm{em}},\mathrm{em}} \\ U_{\nu_{\mathrm{em}},\mathrm{em}} \end{pmatrix},
\label{eq:evpa_stokes}
\end{align}
evaluated at comoving frequency $\nu_{\mathrm{em}}=\nu_{\mathrm{obs}}/g_{\mathrm{rel}}$ (by invariance of $Q_\nu/\nu^3$ and $U_\nu/\nu^3$; bolometric Stokes fluxes scale by $g_{\mathrm{rel}}^4$). On the degenerate principal null locus $\mathcal{K}_0 = 0$ (such as radial Schwarzschild rays with $a=0$ and $\mathbf{x}\times\mathbf{p}=\mathbf{0}$), \texttt{kerrlux\_certified.hpp} guards $\mathcal{K}_0 \le 128\,\varepsilon_{64}(r^2+a^2)\|p\|_2^2$ (with $\|p\|_2^2 \equiv p_t^2+|\mathbf{p}|^2$) by returning an invalid polarization status (\texttt{valid=false}) rather than dividing by $\mathcal{K}_0$. Across internal strong-field test packets reaching $r_{\min}=2.55M$ with up to $4$ equatorial crossings, Eq.~\eqref{eq:evpa_stokes} matches 16-component Christoffel parallel transport to $3.98\times 10^{-12}$--$1.25\times 10^{-8}\,\mathrm{rad}$.

To verify coordinate-chart independence, lensing transfer accuracy, and polarimetric frame conventions against an external semi-analytic benchmark analogous to \textsc{AART} \cite{GrallaLupsasca2020a,Himwich2020,CardenasAvendano2023}, we cross-checked the compiled C++17 outgoing-CKS solver (\texttt{cks\_transfer\_probe.cpp}) against an independent $60$-digit Boyer--Lindquist ZAMO launch, separated radial/angular Carter--Mino elliptic quadrature, and coordinate-component Penrose--Walker screen solver across two finite-distance configurations: Scene~A $(a/M,\theta_o,r_o/M)=(0.94,17^\circ,50)$ and Scene~B $(0.99,60^\circ,25)$. Sampling $6$ equally spaced critical-curve position angles times $8$ signed normal screen offsets $\epsilon\in\{\pm 10^{-2},\pm 10^{-3},\pm 10^{-4},\pm 10^{-5}\}$ ($96$ shared \texttt{binary64} sky rays; $72$-digit oracle self-refinement $\le 1.18\times 10^{-54}M$), both solvers launch from matching conserved invariants ($|\Delta L_{z0}|\le 2.77\times 10^{-15}M$, $|\Delta\mathcal{K}_0|\le 5.64\times 10^{-14}M^2$) and agree identically on all $96/96$ ray termination fates and equatorial crossing multiplicities ($241$ matched hits across orders $m=1,2,3$, zero unresolved trajectories). Table~\ref{tab:exp1_transfer} and Fig.~\ref{fig:cks_certs}(b),(c) report the discrepancy across equatorial emission radius $r_{\mathrm{eq}}$, Boyer--Lindquist azimuth $\phi_{\mathrm{eq}}$, Keplerian redshift $g$, normalized observed intensity $I_{\mathrm{obs}}=g^4 r_{\mathrm{eq}}^{-2}$, and $\pi$-wrapped EVPA (for vertical comoving $\mathbf{B}_{\mathrm{em}}$): $m=1$ medians lie between $6.21\times 10^{-13}\,\mathrm{rad}$ (EVPA) and $4.76\times 10^{-12}M$ ($r_{\mathrm{eq}}$), while halving the integration step ($h\to h/2$) on $12$ near-critical rays at $|\epsilon|=10^{-5}$ ($36$ paired crossings) reduces every error metric by a median factor of $16.03\times$, confirming clean $2^4=16$ fourth-order convergence across caustics.

\begin{table*}[!tbp]
\caption{Independent $96$-ray ($241$-crossing) polarized transfer-function comparison of outgoing-CKS + zero-ODE Walker--Penrose against a standalone $60$-digit Boyer--Lindquist/Carter elliptic and Penrose--Walker oracle across Scene~A $(0.94,17^\circ,50M)$ and Scene~B $(0.99,60^\circ,25M)$, reporting median ($95$th-percentile) discrepancies by crossing order $m$, worst-case $m\le 3$ discrepancy, and the $36$-crossing ($|\epsilon|=10^{-5}$) half-step convergence ratio $e_h/e_{h/2}$.}
\label{tab:exp1_transfer}
\begin{ruledtabular}
\scriptsize
\setlength{\tabcolsep}{3pt}
\begin{tabular}{@{}p{0.20\textwidth}*{5}{p{\dimexpr0.16\textwidth-2\tabcolsep\relax}}@{}}
\tblleft Transfer observable & \tblcenter $m=1$ ($96$ hits) & \tblcenter $m=2$ ($87$ hits) & \tblcenter $m=3$ ($58$ hits) & \tblcenter Max ($241$ hits) & \tblcenter Median $e_h/e_{h/2}$ \\
\hline
\tblleft Equatorial radius $e_r / M$ & \tblcenter $4.76\times 10^{-12}$ ($1.82\times 10^{-11}$) & \tblcenter $7.42\times 10^{-11}$ ($6.35\times 10^{-10}$) & \tblcenter $1.25\times 10^{-9}$ ($1.78\times 10^{-8}$) & \tblcenter $7.47\times 10^{-7}$ & \tblcenter $16.03\times$ \\
\tblleft Azimuth $e_\phi$ (rad) & \tblcenter $7.35\times 10^{-13}$ ($5.39\times 10^{-12}$) & \tblcenter $2.79\times 10^{-11}$ ($1.71\times 10^{-10}$) & \tblcenter $5.03\times 10^{-10}$ ($6.46\times 10^{-9}$) & \tblcenter $2.28\times 10^{-8}$ & \tblcenter $16.03\times$ \\
\tblleft Redshift $e_g / g$ & \tblcenter $7.94\times 10^{-13}$ ($4.56\times 10^{-12}$) & \tblcenter $2.73\times 10^{-11}$ ($1.38\times 10^{-10}$) & \tblcenter $4.90\times 10^{-10}$ ($2.84\times 10^{-9}$) & \tblcenter $7.06\times 10^{-9}$ & \tblcenter $16.02\times$ \\
\tblleft Observed intensity $e_I / I$ & \tblcenter $9.50\times 10^{-13}$ ($3.40\times 10^{-12}$) & \tblcenter $4.14\times 10^{-11}$ ($2.81\times 10^{-10}$) & \tblcenter $7.13\times 10^{-10}$ ($2.55\times 10^{-8}$) & \tblcenter $7.79\times 10^{-8}$ & \tblcenter $16.03\times$ \\
\tblleft Polarization $e_{\mathrm{EVPA}}$ (rad) & \tblcenter $6.21\times 10^{-13}$ ($2.53\times 10^{-12}$) & \tblcenter $6.31\times 10^{-12}$ ($2.73\times 10^{-11}$) & \tblcenter $9.87\times 10^{-11}$ ($4.30\times 10^{-10}$) & \tblcenter $2.05\times 10^{-9}$ & \tblcenter $16.03\times$ \\
\end{tabular}
\end{ruledtabular}
\end{table*}

\section{Boost-invariant celestial subring asymptotics, \textsc{Carlson-RF20}, and 3D \textsc{Encke-CKS}}
\label{sec:subrings}

\subsection{Spherical photon orbits, \texorpdfstring{$\mathrm{PSL}(2,\mathbb{C})$}{PSL(2,C)} aberration, and four-image obstructions}
\label{sec:subring_obstructions}

Unstable spherical null geodesics ($R(r_0)=R'(r_0)=0$) populate the shell $r_0\in[r_{\mathrm{ph}}^+, r_{\mathrm{ph}}^-]$ parameterized by Teo's conserved impact invariants \cite{Bardeen1972,Teo2003,Johnson2020,GrallaLupsasca2020a}:
\begin{align}
\lambda_0(r_0) &= -\frac{r_0^3 - 3r_0^2 + a^2 r_0 + a^2}{a(r_0-1)}, \nonumber\\
\eta_0(r_0) &= -\frac{r_0^3\bigl(r_0^3 - 6r_0^2 + 9r_0 - 4a^2\bigr)}{a^2(r_0-1)^2}, \nonumber\\
u_\pm(r_0) &= \Delta_\theta \pm \sqrt{\Delta_\theta^2 + \frac{\eta_0}{a^2}},
\label{eq:teo_invariants}
\end{align}
where $\Delta_\theta \equiv \frac{1}{2}\bigl[1 - (\eta_0+\lambda_0^2)/a^2\bigr]$ and $\mu\equiv\cos\theta\in[-\sqrt{u_+},\sqrt{u_+}]$ oscillates between polar turning colatitudes $\theta_{\min}=\arccos\sqrt{u_+}$ and $\theta_{\max}=\pi-\theta_{\min}$ (latitudes $\pm\arcsin\sqrt{u_+}$). Over one polar half-orbit (Mino period $G_\theta/2$, with radial second derivative $R''(r_0)/2 = 4 r_0^2 E^2[1 - \Delta(r_0)/(r_0(r_0-1)^2)]$), the radial instability exponent $\gamma_L(r_0)$ and azimuthal holonomy $\Delta\phi_{1/2}(r_0)=\pi+\delta_{\mathrm{LT}}(r_0)$ are given in closed elliptic form by
\begin{align}
\frac{G_\theta(r_0)}{2} &= \frac{2}{\sqrt{-a^2 u_-}}\,K\!\left(\frac{u_+}{u_-}\right), \nonumber\\
\gamma_L(r_0) &= 4 r_0\sqrt{1 - \frac{\Delta(r_0)}{r_0(r_0-1)^2}}\,\frac{K(u_+/u_-)}{\sqrt{-a^2 u_-}}, \label{eq:lyapunov_exact}\\
\Delta\phi_{1/2}(r_0) &= \frac{2}{\sqrt{-a^2 u_-}}\!\left[\frac{a(2r_0 - a\lambda_0)}{\Delta(r_0)}\,K\!\left(\frac{u_+}{u_-}\right) \right. \nonumber\\
&\quad \left. + \lambda_0\,\Pi\!\left(u_+;\,\frac{u_+}{u_-}\right)\right],
\label{eq:holonomy_exact}
\end{align}
where in the polar-crossing limit $\lambda_0\to 0^+$ ($u_+\to 1$), the singular third-kind elliptic term contributes $\lim_{\lambda_0\to 0^+}\frac{2\lambda_0}{\sqrt{-a^2 u_-}}\Pi(u_+;u_+/u_-) = \pi$, adding the antipodal polar jump to the Lense--Thirring frame-dragging excess $\delta_{\mathrm{LT}}(r_0^{\mathrm{pole}})\in(0,\pi)$.

At a finite-radius observer ($r_o > r_+$) moving with velocity $\bm{\beta}=(\beta_{(1)},\beta_{(2)},\beta_{(3)})$ relative to the local ZAMO [Eq.~\eqref{eq:camera_launch}, $|\bm{\beta}|<1$, rapidity $\eta_b = \operatorname{artanh}|\bm{\beta}|$, unit direction $\hat{\bm{\beta}}$], flat pinhole tangent coordinates $(s_x,s_y)$ are projective rather than conformal. Stereographically projecting unit arrival directions $\mathbf{n}$ via $z(\mathbf{n}) = (n_{(1)}+\ii n_{(2)})/(1+n_{(3)})$ maps the ZAMO-rest coordinate $z_{\mathrm{rest}} = z(\mathbf{n}_{\mathrm{ZAMO}})$ to the boosted camera coordinate $z(s_x,s_y) = z(\mathbf{n}_{\mathrm{cam}})$ by an exact positive-definite Hermitian $\mathrm{SL}(2,\mathbb{C})$ M\"obius transformation $T_{\bm{\beta}}\in\mathrm{PSL}(2,\mathbb{C})$ \cite{PenroseRindler1984,Grenzebach2015}:
\begin{align}
z(s_x,s_y) &= \frac{-s_x - \ii s_y}{\sqrt{1 + s_x^2 + s_y^2} + 1} \nonumber\\
&= T_{\bm{\beta}}(z_{\mathrm{rest}}) = \frac{\alpha z_{\mathrm{rest}} + \beta_M}{\gamma_M z_{\mathrm{rest}} + \delta}, \nonumber\\
\alpha &= \cosh\frac{\eta_b}{2} + \hat{\beta}_{(3)}\sinh\frac{\eta_b}{2}, \nonumber\\
\delta &= \cosh\frac{\eta_b}{2} - \hat{\beta}_{(3)}\sinh\frac{\eta_b}{2}, \nonumber\\
\beta_M &= \bar{\gamma}_M = -\bigl(\hat{\beta}_{(1)} + \ii\hat{\beta}_{(2)}\bigr)\sinh\frac{\eta_b}{2},
\label{eq:mobius_boost}
\end{align}
with $\alpha\delta - \beta_M\gamma_M = 1$ [reducing to $\mathrm{SU}(1,1)$ when $\hat{\beta}_{(3)}=0$, scaling longitudinal boosts $\bm{\beta}=(0,0,\beta_{(3)})$ by $T_{\bm{\beta}}(z_{\mathrm{rest}})=\ee^{\eta_b}z_{\mathrm{rest}}$, and mapping $z_{\mathrm{rest}}=0$ to $\beta_M/\delta = -(\hat{\beta}_{(1)}+\ii\hat{\beta}_{(2)})\sinh(\eta_b/2)/\allowbreak[\cosh(\eta_b/2)-\hat{\beta}_{(3)}\sinh(\eta_b/2)]$, matching the inverse of Eq.~\eqref{eq:camera_launch} across all 3D directions].
Although the complex four-point cross-ratio
\begin{equation}
\chi(z_1,z_2,z_3,z_4) \equiv \frac{(z_1-z_2)(z_3-z_4)}{(z_1-z_3)(z_2-z_4)}
\label{eq:cross_ratio}
\end{equation}
is strictly invariant under all $T_{\bm{\beta}}\in\mathrm{PSL}(2,\mathbb{C})$, two geometric counterexamples defeat naive four-image inversions in Kerr spacetime:

\begin{proposition}[Circular-Arc Phase Collapse]
\label{prop:collinear}
Along any smooth screen cut whose stereographic image on $S^2\simeq\widehat{\mathbb{C}}$ lies locally on a circle or meridian (including any radial screen slice at fixed azimuthal impact angle), four consecutive subring intersections satisfy $\operatorname{Im}\chi(z_m,z_{m+1},z_{m+2},z_{m+3}) \equiv 0$ identically for all $m$ and all boosts $\bm{\beta}$, erasing Lense--Thirring phase information from 1D cuts.
\end{proposition}
\begin{proof}
M\"obius transformations map circles and lines on $\widehat{\mathbb{C}}$ to circles and lines, and four points on $\widehat{\mathbb{C}}$ are concyclic or collinear if and only if $\chi(z_1,z_2,z_3,z_4)\in\mathbb{R}$.
\end{proof}

\begin{proposition}[Pole-On Critical-Circle Limit Shift]
\label{prop:poleon_shift}
For an equatorial compact emitter ($\theta_{\mathrm{em}}=\pi/2$) viewed along the Kerr spin axis ($\theta_o=0$) by a boosted observer ($|\bm{\beta}|<1$), consecutive half-orbit echoes spiral onto the critical circle of nonzero stereographic radius $\rho_*(a)>0$ rather than converging to a single point:
\begin{align}
z_m &= T_{\bm{\beta}}\!\Bigl(\bigl[\rho_* + c_1\exp(-m\gamma_0)\nonumber\\
&\quad + O(m\exp(-2m\gamma_0))\bigr]\ee^{\ii\Phi_m}\Bigr), \nonumber\\
\Phi_m &= \varphi_0 - m\delta_0 + (c_\phi - C_\phi m)\exp(-m\gamma_0)\nonumber\\
&\quad + O(m^2\exp(-2m\gamma_0)),
\label{eq:poleon_spiral}
\end{align}
where $\delta_0(a) \equiv \Delta\phi_{1/2}(r_0^{\mathrm{pole}}) = \pi + \delta_{\mathrm{LT}}(r_0^{\mathrm{pole}}) \in (\pi,2\pi)$ for $a>0$, and $C_\phi$ captures the secular polar-period shift $\partial_\eta G_\theta(\eta_0)$ across $m$ half-turns at fixed emitter radius ($C_\phi=0$ on constant-step single-mode spirals). Consequently, $\chi_m = \chi(z_m,z_{m+1},z_{m+2},z_{m+3})$ converges not to the Schwarzschild radial value $[2+2\cosh\gamma_0]^{-1}\in(0,1/4)$, but to the purely azimuthal holonomy limit
\begin{equation}
\chi_\infty(a) = \frac{\ee^{-\ii\delta_0}}{\bigl(1 + \ee^{-\ii\delta_0}\bigr)^2} = \frac{1}{4\cos^2\bigl(\delta_0(a)/2\bigr)} > \frac{1}{4} \quad (a\ne 0),
\label{eq:chi_poleon}
\end{equation}
while $\exp(-m\gamma_0)$ enters only in the subleading mode $\chi_m - \chi_\infty = (A_\chi + B_\chi m)\exp(-m\gamma_0) + O(m^2\exp(-2m\gamma_0))$ ($B_\chi\propto C_\phi$). Static four-image inversions built around $\chi_\infty\le 1/4$ therefore fail at $O(1)$ for every $a\ne 0$. [For off-equatorial emitters $\theta_{\mathrm{em}}\ne\pi/2$, unequal north/south polar segments introduce $(-1)^m$ phase alternation \cite{GrallaLupsasca2020a}, requiring same-parity $(2\delta_0,2\gamma_0)$ subsequences.]
\end{proposition}
\begin{proof}
By $\mathrm{PSL}(2,\mathbb{C})$ invariance, strip $T_{\bm{\beta}}$ and factor out $\rho_*\ee^{\ii(\varphi_0-m\delta_0)}$. The leading circular tuple $(1,u,u^2,u^3)$ with $u=\ee^{-\ii\delta_0}$ gives $\chi(1,u,u^2,u^3)=u/(1+u)^2=[4\cos^2(\delta_0/2)]^{-1}$; linearizing in the radial and secular phase perturbations $\exp[-(m+j)\gamma_0]$ and $(m+j)\exp[-(m+j)\gamma_0]$ yields $\chi_m - \chi_\infty = (A_\chi + B_\chi m)\exp(-m\gamma_0) + O(m^2\exp(-2m\gamma_0))$.
\end{proof}

\subsection{Observer-invariant multi-image subring theorems}
\label{sec:subring_theorems}

Along a transverse cut anchored to a fixed spherical-orbit label $(r_0,\gamma_L)$, finite observer radius $r_o$, curved screen projection $w(\zeta)=\zeta + c_2\zeta^2 + c_3\zeta^3 + O(\zeta^4)$, and strong-deflection subleading terms bias four-image cross-ratios at $O(\exp(-m\gamma_L))$, whereas quadratic projection curvature $c_2$ cancels in four images up to the Schwarzian derivative $\{w,\zeta\}(0)=6(c_3-c_2^2)$ at $O(\exp(-2m\gamma_L))$. Pairing five consecutive images eliminates $\bm{\beta}$, $c_2$, and the leading $O(\exp(-m\gamma_L))$ strong-deflection bias:

\begin{theorem}[Transverse-Cut Five-Image Schwarzian Theorem]
\label{thm:schwarzian}
Let $\{z_{m+j}\}_{j=0}^4\subset\widehat{\mathbb{C}}$ be five consecutive subring intersections along a smooth transverse cut at fixed spherical photon orbit label $r_0$ (such as an axisymmetric emission ring of fixed radius $r_{\mathrm{em}}$), observed from $r_o>r_+$ with arbitrary boost $|\bm{\beta}|<1$. Let $\gamma_{\mathrm{eff}}$ denote the per-step instability exponent ($\gamma_{\mathrm{eff}}=\gamma_L$ for alternating half-orbits $\sigma=-1$; $\gamma_{\mathrm{eff}}=\Gamma=2\gamma_L$ for same-side full polar periods $\sigma=+1$). Suppose $z_k = T_{\bm{\beta}}(w(\zeta_k))$ with smooth local chart $w(\zeta)=\zeta+c_2\zeta^2+c_3\zeta^3+O(\zeta^4)$ around $z_*$ and strong-deflection offset
\begin{align}
\zeta_k &= \sigma^k \epsilon_k\bigl[1 + (b_1 k + b_2)\epsilon_k + O(k^2\epsilon_k^2)\bigr], \nonumber\\
\epsilon_k &\equiv c_1\exp(-k\gamma_{\mathrm{eff}}), \qquad q \equiv \exp(-\gamma_{\mathrm{eff}})\in(0,1).
\label{eq:transverse_ansatz}
\end{align}
From $\chi_s \equiv \chi(z_{m+s},z_{m+s+1},z_{m+s+2},z_{m+s+3})$ ($s=0,1$), define $\Lambda(\chi)\equiv\sigma(\chi^{-1}-2)$, $\hat{\gamma}_{\mathrm{eff},0}\equiv\operatorname{arccosh}(\Lambda(\chi_0)/2)$, and
\begin{align}
\tilde{\Lambda}_m &\equiv \frac{\Lambda(\chi_1) - \exp(-\hat{\gamma}_{\mathrm{eff},0})\Lambda(\chi_0)}{1 - \exp(-\hat{\gamma}_{\mathrm{eff},0})}, \nonumber\\
\tilde{\gamma}_{\mathrm{eff}} &\equiv \operatorname{arccosh}\!\left(\frac{\tilde{\Lambda}_m}{2}\right).
\label{eq:thm1_estimator}
\end{align}
Then $\tilde{\gamma}_{\mathrm{eff}}$ is strictly independent of $\bm{\beta}$, cancels quadratic screen curvature $c_2$ identically up to the Schwarzian combination $c_3-c_2^2 = \frac{1}{6}\{w,\zeta\}(0)$, and satisfies
\begin{align}
\Lambda(\chi_0) &= 2\cosh\gamma_{\mathrm{eff}} + \mathcal{A}_\sigma(m)\,\epsilon_m + O(m^2\epsilon_m^2), \nonumber\\
\bigl|\tilde{\gamma}_{\mathrm{eff}} - \gamma_{\mathrm{eff}}\bigr| &\le C_{\mathrm{SD}}(r_0,r_o,r_{\mathrm{em}})\,m^2\exp(-2m\gamma_{\mathrm{eff}}),
\label{eq:thm1_bound}
\end{align}
for all $m$ above the finite nondegeneracy threshold ($\Lambda(\chi_0)>2$) and every $(b_1,b_2)$ when $\sigma=+1$ [where $\mathcal{A}_{+1} = b_1(1-q)(1+q)^2$ is independent of $m$], and whenever $b_1=0$ for $\sigma=-1$ [where $\mathcal{A}_{-1} = 2b_2(1-q)^2(1+q^2)/(1+q)$ cancels identically; proof in \hyperref[app:identities]{Appendix}].
\end{theorem}

\begin{remark}[Domain Boundary: Fixed-Orbit Ring Cuts vs.\ Inclined Point Emitters]
Theorem~\ref{thm:schwarzian} holds rigorously whenever consecutive images sample a common critical orbit label $r_0$---specifically axisymmetric source rings intersected at fixed screen azimuth, or arbitrary sources in Schwarzschild spacetime ($a=0$). For an isolated \emph{point source} in inclined spinning Kerr ($a\ne 0$, $\theta_o\notin\{0,\pi/2\}$), azimuthal closure $\Delta\phi = \phi_o-\phi_s + 2\pi w$ shifts the sampled spherical radius $r_0^{(m)}$ by $O(1/m)$ across orders \cite{GrallaLupsasca2020a,PerlickTsupko2022}; we therefore state Theorem~\ref{thm:schwarzian} strictly as a fixed-orbit/ring-cut theorem rather than claiming an unprojected point-source law.
\end{remark}

\begin{figure*}[!tbp]
\centering
\includegraphics[width=\textwidth]{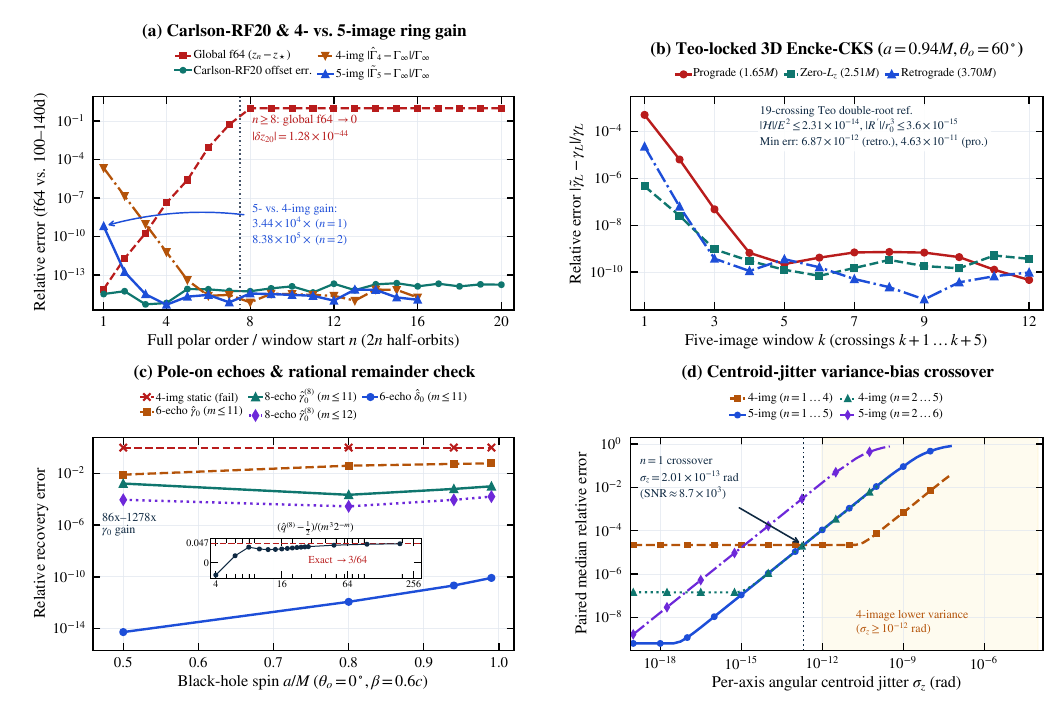}
\caption{Overcoming \texttt{binary64} significand cancellation, verifying multi-image subring theorems, and mapping the finite centroid-jitter crossover. (a)~Full polar subring orders $n=1\dots 20$ ($a=0.94M$, $\theta_o=17^\circ$, $r_o=10M$, $r_{\mathrm{em}}=100M$, $r_0=2.4M$, $|\bm{\beta}|=0.6$): global sky subtraction rounds $z_n-z_*$ to exact zero at $n\ge 8$, whereas subtraction-free \textsc{Carlson-RF20} holds $1.79\times 10^{-14}$ offset accuracy out to $n=20$ ($|\delta z_{20}|=1.28\times 10^{-44}$), and five-image Schwarzian recovery improves over four-image cross-ratios by $3.44\times 10^4\times$ ($n=1$) and $8.38\times 10^5\times$ ($n=2$). (b)~Upgraded 19-crossing Teo-locked 3D \textsc{Encke-CKS} deviation shooting ($a=0.94M$, $\theta_o=60^\circ$, $r_o=50M\to r_{\mathrm{em}}=10M$) across prograde ($r_0=1.65M$), zero-$L_z$ ($2.51M$), and retrograde ($3.70M$) wings ($|\mathcal{H}|/E^2\le 2.31\times 10^{-14}$, $|R'(r_{\mathrm{fin}})|/r_0^3\le 3.61\times 10^{-15}$), reaching minimum (terminal) relative $\gamma_L$ errors of $4.63\times 10^{-11}$ ($4.63\times 10^{-11}$), $6.96\times 10^{-11}$ ($3.69\times 10^{-10}$), and $6.87\times 10^{-12}$ ($9.68\times 10^{-11}$). (c)~Boosted equatorial pole-on ($\theta_o=0^\circ$, $\theta_{\mathrm{em}}=\pi/2$, $|\bm{\beta}|=0.6$, $r_o=50M$, $r_{\mathrm{em}}=10M$) spinning echoes: six-echo Aitken recovers $\delta_0(a)$ to $\le 8.30\times 10^{-11}$ while eight-echo repeated-root elimination reduces $\gamma_0$ error by $86\times$--$1{,}278\times$ at $a/M\in\{0.80,0.94\}$; inset verifies in exact rational arithmetic on $\chi_m=\chi_\infty+(1+m)2^{-m}+m^2 4^{-m}$ that $(\hat{q}^{(8)}-1/2)/(m^3 2^{-m})\to 3/64$. (d)~Paired median error ($16{,}384$ draws/level) vs.\ per-axis angular centroid jitter $\sigma_z$, marking the $n=1$ variance-bias crossover at $\sigma_z=2.01\times 10^{-13}\,\mathrm{rad}$ ($\mathrm{SNR}\approx 8.7\times 10^3$) and the lower-variance four-image regime ($\sigma_z\ge 10^{-12}\,\mathrm{rad}$).}
\label{fig:subrings}
\end{figure*}

On a fixed-label source ring ($a=0.94M$, $r_o=10M$, $\theta_o=17^\circ$, $r_{\mathrm{em}}=100M$, $r_0=2.4M$, $\Gamma_\infty=5.029518825292$, boosted at $|\bm{\beta}|=0.6$ with \texttt{binary64} boost cross-ratio invariance $5.21\times 10^{-18}$), comparing Theorem~\ref{thm:schwarzian} directly against four-image cross-ratio inversion [Fig.~\ref{fig:subrings}(a)] reduces relative error by $3.44\times 10^4\times$ on window $n=1$ ($2.21\times 10^{-5}\to 6.42\times 10^{-10}$) and $8.38\times 10^5\times$ on $n=2$ ($1.45\times 10^{-7}\to 1.73\times 10^{-13}$). At the same time, higher-order differencing amplifies astrometric centroid noise: injecting isotropic tangent-plane Gaussian perturbations of per-axis standard deviation $\sigma_z$ via the spherical exponential map across $16{,}384$ paired Monte Carlo draws per noise level [Fig.~\ref{fig:subrings}(d)] locates the exact variance-bias crossover at $\sigma_z\approx 2.01\times 10^{-13}\,\mathrm{rad}$ on $n=1\dots 5$ ($\mathrm{SNR}\approx 8.70\times 10^3$ on the $n=4,5$ pair; $\sigma_z\approx 8.67\times 10^{-18}\,\mathrm{rad}$ on $n=2\dots 6$). Across $\sigma_z\in[10^{-12},10^{-4}]\,\mathrm{rad}$, four-image cross-ratios retain lower median error whenever $\ge 99\%$ of draws preserve image ordering, establishing Theorem~\ref{thm:schwarzian} cleanly as an asymptotic and numerical ray-tracing benchmark rather than an unregularized noisy-centroid estimator.

Conversely, for an equatorial localized flaring hotspot ($\theta_{\mathrm{em}}=\pi/2$) viewed along the spin axis ($\theta_o=0$), sliding four-echo cross-ratios separate circular Lense--Thirring holonomy from radial Lyapunov damping:

\begin{theorem}[Boosted Pole-On Spin-Holonomy and Repeated-Root Elimination Theorem]
\label{thm:poleon}
Let $\{z_{m+j}\}$ be consecutive echoes of an equatorial compact emitter ($\theta_{\mathrm{em}}=\pi/2$) viewed along the Kerr spin axis ($\theta_o=0$) by an observer with arbitrary boost $|\bm{\beta}|<1$, with sliding cross-ratios $\chi_{m+s}\equiv\chi(z_{m+s},z_{m+s+1},z_{m+s+2},z_{m+s+3})$ obeying $\chi_{m+s} = \chi_\infty(a) + (A_\chi + B_\chi(m+s))q^{m+s} + O(m^2 q^{2m})$ ($q\equiv\ee^{-\gamma_0}$). From six echoes ($s=0,1,2$), the Aitken invariants
\begin{align}
\hat{\chi}_\infty &= \chi_{m+2} - \frac{(\chi_{m+2}-\chi_{m+1})^2}{\chi_{m+2} - 2\chi_{m+1} + \chi_m}, \nonumber\\
\hat{\delta}_0 &= 2\arccos\!\left(-\sqrt{\operatorname{Re}\frac{1}{4\hat{\chi}_\infty}}\right), \nonumber\\
\hat{\gamma}_0 &= -\ln\frac{|\chi_{m+2}-\hat{\chi}_\infty|}{|\chi_{m+1}-\hat{\chi}_\infty|}
\label{eq:thm2_estimator}
\end{align}
are strictly $\mathrm{PSL}(2,\mathbb{C})$-invariant. For $B_\chi=0$ and $A_\chi\ne 0$, the assumed $O(m^2 q^{2m})$ remainder gives, at fixed parameters with $0<q<1$ and a regular spin-holonomy inversion,
\begin{align}
\hat{\chi}_\infty - \chi_\infty &= O(m^2 q^{2m}), \qquad
\hat{\delta}_0 - \delta_0 = O(m^2 q^{2m}), \nonumber\\
\hat{\gamma}_0 - \gamma_0 &= O(m^2 q^m),
\label{eq:thm2_single_mode}
\end{align}
whereas on fixed-$r_{\mathrm{em}}$ spinning Kerr echoes ($B_\chi\ne 0$), $\operatorname{Re}[1/(4\hat{\chi}_\infty)]$ still recovers $\delta_0(a)$ rapidly while $\hat{\gamma}_0$ retains an $O(1/m)$ secular-drift bias. Given eight echoes ($d_s \equiv \chi_{m+s+1}-\chi_{m+s}$, $s=0,1,2,3$ with $B_\chi\ne 0$), the closed-form repeated-root eliminator
\begin{align}
\hat{q}^{(8)} &= \frac{d_0 d_3 - d_1 d_2}{2(d_0 d_2 - d_1^2)}, \qquad
\hat{\gamma}_0^{(8)} = -\ln\bigl|\hat{q}^{(8)}\bigr|, \nonumber\\
\hat{\chi}_\infty^{(8)} &= \frac{\chi_{m+4} - 2\hat{q}^{(8)}\chi_{m+3} + (\hat{q}^{(8)})^2\chi_{m+2}}{\bigl(1 - \hat{q}^{(8)}\bigr)^2}
\label{eq:thm2_8echo}
\end{align}
annihilates $(A_\chi + B_\chi m)q^m$ identically, eliminating the $O(1/m)$ secular stall and restoring exponential $O(m^3\exp(-m\gamma_0))$ convergence in $\hat{\gamma}_0^{(8)}$ under general $O(m^2 q^{2m})$ remainders (tightening to $O(m^2\exp(-m\gamma_0))$ when the $O(m^2 q^{2m})$ coefficient vanishes).
\end{theorem}

\subsection{Subtraction-free \textsc{Carlson-RF20} critical offsets and 3D manifold-locked \textsc{Encke-CKS}}
\label{sec:carlson_encke}

Why does standard \texttt{binary64} ray tracing lose the photon ring by $n=8$ even though IEEE-754 exponents extend down to $10^{-308}$? Whenever two sky coordinates $z_n = z_* + \delta z_n$ are stored as global screen positions, forming $z_n - z_*$ discards every bit below $\varepsilon_{64}|z_*|\approx 2.2\times 10^{-16}$. At $a=0.94M$ ($\Gamma = 2\gamma_L \approx 5.029518825292$), $|\delta z_8| = 2.08\times 10^{-18}$ rounds $z_8 - z_*$ to exact zero [Fig.~\ref{fig:subrings}(a)].

To break this barrier without software multi-precision, we formulate the radial Mino integral and boosted sky projection purely in \emph{analytically subtracted offset variables}. Parameterizing the exterior turning-point offset by $y = \ln(r_{\mathrm{turn}}-r_0)$ so $d \equiv \ee^y = r_{\mathrm{turn}}-r_0 > 0$ never underflows until $y\approx -708$, the shifted radial coordinate $u \equiv r - r_0 \ge d$ factors the radial quartic via $R_{\mathrm{crit}}(r_0)=R_{\mathrm{crit}}'(r_0)=0$ into subtraction-free positive coefficients:
\begin{align}
\frac{R(r_0+u)}{E^2} &= (u-d)\Bigl(u^3 + q_2(d)\,u^2 + q_1(d)\,u + q_0(d)\Bigr), \nonumber\\
I_r(y) &= \Biggl(\int_d^{r_o-r_0} + \int_d^{r_{\mathrm{em}}-r_0}\Biggr) \nonumber\\
&\quad\times \frac{\dd u}{\sqrt{(u-d)(u^3+q_2 u^2+q_1 u+q_0)}},
\label{eq:carlson_quartic}
\end{align}
where, at fixed $\lambda_0(r_0)$, enforcing $R(r_0+d)=0$ shifts $\mathcal{K}(d)/E^2 = \mathcal{K}_0(r_0)/E^2 + d^2 W(d)$ with $W(d) = (d^2+4r_0 d+A_0)/[\Delta(r_0)+2(r_0-1)d+d^2]$ and $A_0 = \frac{1}{2}R_{\mathrm{crit}}''(r_0)/E^2 = 4r_0[r_0-1+(1-a^2)/(r_0-1)^2]$. Exact polynomial division by $u-d$ gives $q_2(d)=4r_0+d$, $q_1(d)=W(d)[\Delta(r_0)+2(r_0-1)d]$, and $q_0(d)=d\,W(d)\,\Delta(r_0) > 0$ without forming $R(r_{\mathrm{turn}})-R(r_0)$; matching $I_r(y)$ to the $n$-orbit polar Mino target $2n\,T_{1/2}(\kappa)+G_o(\kappa)$ via secant updates determines $y$ and reduces each radial leg ($u_1<u_2<u_3<0<d$) via Carlson's four-root M\"obius map \cite{Carlson1995} to $20$ duplication steps ($4^{-20}<10^{-12}$):
\begin{align}
R_F(x,y,z) &= \frac{1}{2}\int_0^\infty\frac{\dd t}{\sqrt{(t+x)(t+y)(t+z)}} \nonumber\\
&= R_F\!\left(\frac{x+\lambda_c}{4},\,\frac{y+\lambda_c}{4},\,\frac{z+\lambda_c}{4}\right), \label{eq:carlson_rf}
\end{align}
with $\lambda_c = \sqrt{xy} + \sqrt{yz} + \sqrt{zx}$. Propagating the finite-$r_o$ ZAMO arrival increment via rationalized conjugation $\delta n_r = -c_\nu\kappa/(n_r + n_{r0})$ and applying the analytically differenced M\"obius boost $\delta z_n = T_{\bm{\beta}}(z_* + \delta z_{\mathrm{rest}}) - T_{\bm{\beta}}(z_*) = \allowbreak \delta z_{\mathrm{rest}}/\allowbreak[(\gamma_M z_*+\delta)(\gamma_M(z_*+\delta z_{\mathrm{rest}})+\delta)]$ [evaluated in \texttt{kerrlux\_certified.hpp} via the algebraically identical rationalized 3D vector aberration increment of Eq.~\eqref{eq:camera_launch}] directly inside the cross-ratio differences $z_j - z_k = \delta z_j - \delta z_k$ avoids global-coordinate significand absorption across tested deep subring orders. In native \texttt{binary64}, \textsc{Carlson-RF20} resolves full polar order $n=20$ ($40$ half-orbits, $|\delta z_{20}| = 1.275\times 10^{-44}$) with $1.79\times 10^{-14}$ relative offset error ($\approx 45.7$ effective bits) against 140-digit reference arithmetic and five-image Schwarzian error $|\tilde{\Gamma}_{64}-\Gamma_\infty| = 6.22\times 10^{-15}$ [Fig.~\ref{fig:subrings}(a)].

\begin{table*}[!tbp]
\caption{Phase-space invariant conservation, double-root radial stationarity $|R'(r_{\mathrm{fin}})|/r_0^3$, shooting accuracy, and five-image Lyapunov recovery across the three 19-crossing Teo-locked 3D \textsc{Encke-CKS} wings ($a=0.94M$, $\theta_o=60^\circ$, $r_o=50M\to r_{\mathrm{em}}=10M$).}
\label{tab:encke_3wings}
\begin{ruledtabular}
\scriptsize
\setlength{\tabcolsep}{3.5pt}
\begin{tabular}{@{}lrrrrrrrr@{}}
Wing & $r_0/M$ & $\lambda_0/M$ & $\mathcal{K}_0/M^2$ & $\max|\mathcal{H}|/E_0^2$ & $\max|\Delta L_z|/E_0$ & $\max|\Delta\mathcal{K}|/E_0^2$ & $|R'(r_{\mathrm{fin}})|/r_0^3$ & Min (Term.) $|\tilde{\gamma}_L-\gamma_L|/\gamma_L$ \\
\hline
Prograde & $1.650000$ & $+2.183036$ & $7.889773$ & $2.31\times 10^{-14}$ & $4.00\times 10^{-15}$ & $3.02\times 10^{-14}$ & $2.77\times 10^{-15}$ & $4.63\times 10^{-11}$ ($4.63\times 10^{-11}$) \\
Zero-$L_z$ & $2.506945$ & $0.000000$ & $23.850534$ & $5.33\times 10^{-15}$ & $2.66\times 10^{-15}$ & $7.11\times 10^{-14}$ & $3.61\times 10^{-15}$ & $6.96\times 10^{-11}$ ($3.69\times 10^{-10}$) \\
Retrograde & $3.700000$ & $-5.412104$ & $53.885643$ & $3.33\times 10^{-15}$ & $3.55\times 10^{-15}$ & $7.11\times 10^{-14}$ & $2.24\times 10^{-15}$ & $6.87\times 10^{-12}$ ($9.68\times 10^{-11}$) \\
\end{tabular}
\end{ruledtabular}
\end{table*}

For full 3D non-separated outgoing-CKS geodesics on inclined shadows ($a=0.94M$, $\theta_o=60^\circ$), our companion verification suite pairs \textsc{Carlson-RF20} with a manifold-locked 3D \textsc{Encke-CKS} deviation integrator. Because $(\mathcal{H}=0, r=r_0, \dot{r}=0)$ alone defines only a momentary radial turning point unless $R'(r_0)=0$ is simultaneously enforced, we lock the homoclinic reference trajectory $\mathbf{y}_0(\lambda)=(\mathbf{x}_0,\mathbf{p}_0)\in\mathcal{W}^s(\mathcal{M}_{\mathrm{sph}}(r_0))$ onto Teo's exact double-root invariants [Eq.~\eqref{eq:teo_invariants}], $\mathbf{c}_{\mathrm{crit}}(\mathbf{y}_0)\equiv (\mathcal{H}(\mathbf{y}_0),\, L_z(\mathbf{y}_0)/E_0 - \lambda_0(r_0),\, \mathcal{K}(\mathbf{y}_0)/E_0^2 - \mathcal{K}_0(r_0))^\top = \mathbf{0}$ with $\mathcal{K}_0(r_0)=\eta_0(r_0)+[a-\lambda_0(r_0)]^2$ [guaranteeing $R(r_0)=R'(r_0)=0$ identically]. Reconstructing $\mathbf{p}_0$ algebraically from $\mathbf{c}_{\mathrm{crit}}(\mathbf{y}_0)=\mathbf{0}$ at equatorial crossings (or applying Gauss--Newton projection $\Pi_{\mathrm{crit}}$ with Jacobian $\mathbf{G}=\partial\mathbf{c}_{\mathrm{crit}}/\partial\mathbf{y}$) yields a pre-stabilized reference $\{\mathbf{y}_0(\lambda_j)\}$ against which $\delta\mathbf{y}\equiv\mathbf{y}-\mathbf{y}_0$ evolves continuously under an analytically subtracted right-hand side (with $\delta\mathbf{y}\leftarrow\delta\mathbf{y}+(\mathbf{y}_0-\mathbf{y}_0^+)$ whenever $\mathbf{y}_0\mapsto\mathbf{y}_0^+=\Pi_{\mathrm{crit}}(\mathbf{y}_0)$ is applied online, preserving $\mathbf{y}=\mathbf{y}_0+\delta\mathbf{y}$ identically until full-state handoff at $\|\delta\mathbf{x}\|_2>0.06M$):
\begin{align}
\mathbf{y}_0^+ &= \Pi_{\mathrm{crit}}(\mathbf{y}_0), \qquad
\delta\mathbf{y}^+ = \delta\mathbf{y} + \bigl(\mathbf{y}_0 - \mathbf{y}_0^+\bigr), \nonumber\\
\frac{\dd(\delta\mathbf{y})}{\dd\lambda} &= \Delta\mathbf{F}(\mathbf{y}_0,\delta\mathbf{y}) \equiv \mathbf{F}(\mathbf{y}_0+\delta\mathbf{y}) - \mathbf{F}(\mathbf{y}_0) \nonumber\\
&= \sum_{|\alpha|=1}^2 \frac{1}{\alpha!}\partial^{\alpha}_{\mathbf{y}}\mathbf{F}(\mathbf{y}_0)\,\delta\mathbf{y}^{\alpha} + \mathcal{R}_{\ge 3}(\mathbf{y}_0,\delta\mathbf{y}),
\label{eq:encke_cks}
\end{align}
evaluated via exact rationalized increments $\delta q = 2\mathbf{x}_0\cdot\delta\mathbf{x}+|\delta\mathbf{x}|^2$, $\delta\Sigma = [\delta q(2q_0+\delta q)+4a^2\,\delta z(2z_0+\delta z)]/(\Sigma_0+\Sigma)$, and $\delta r = \frac{1}{2}(\delta q+\delta\Sigma)/(r_0+r)$ so $|\Delta\mathbf{F}|=2.36\times 10^{-33}$ remains smooth and nonzero even at $\delta\eta = 10^{-25} \ll \varepsilon_{64}$ (holding $r_{\mathrm{final}}=2.50694543M$ vs.\ exact $2.50694548M$ across $61$ half-turns). 
\begin{figure*}[!tbp]
\centering
\includegraphics[width=\textwidth]{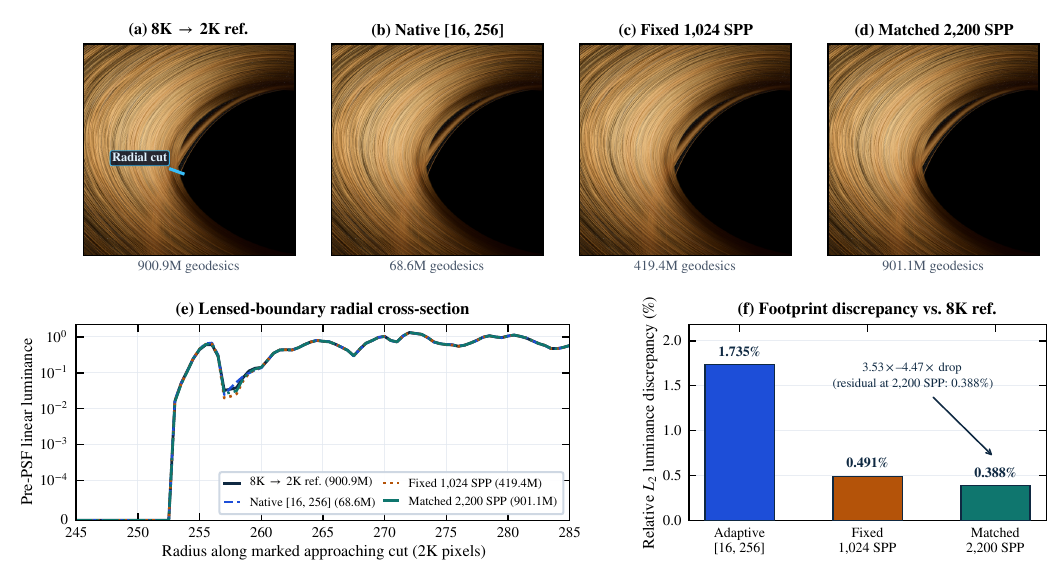}
\caption{Matched-geodesic subring sampling audit on a common $640\times 640$ crop of the native $2560\times 1440$ (QHD 2K) canvas of \texttt{Shot\,07} ($a=0.82M$, $i=59^\circ$, pre-PSF linear luminance, zero unresolved pixels). (a)~Exact $3\times 3$-binned $7680\times 4320\to 2560\times 1440$ 8K master crop ($900.95\times 10^6$ geodesics across $[32,384]\,\mathrm{SPP}$), marking the approaching radial cut. (b)~Native 2K adaptive $[16,256]\,\mathrm{SPP}$ ($68.61\times 10^6$ geodesics). (c)~Native 2K uniform $1{,}024\,\mathrm{SPP}$ with anchor interpolation disabled ($419.43\times 10^6$ geodesics). (d)~Native 2K matched-integration $2{,}200\,\mathrm{SPP}$ ($901.12\times 10^6$ geodesics, matching the 8K geodesic count to $0.019\%$). (e)~Linear luminance along the approaching cut ($245$--$285$ 2K pixels), showing recovery of the sharp $256$--$259\,\mathrm{px}$ subring trough under uniform and matched sampling. (f)~Whole-footprint relative $L_2$ luminance discrepancy from the binned 8K reference ($1.735\%\rightarrow 0.491\%\rightarrow 0.388\%$), quantifying the sampling improvement and the matched-budget residual.}
\label{fig:subring_sampling}
\end{figure*}

Advancing the reference trajectory in Mino time via the exact factorized critical radial ODE $\dd s/\dd\tau = s\sqrt{A+s(4r_0+s)}$ ($s\equiv r-r_0$, continuing smoothly across the spin axis on the zero-$L_z$ orbit) across $19$ reference equatorial crossings ($r_o=50M\to r_{\mathrm{em}}=10M$, crossing orders $2\dots 17$, shooting residual $\le 3.91\times 10^{-8}M$) holds $|\mathcal{H}|/E_0^2\le 2.31\times 10^{-14}$, $|\Delta L_z|/E_0\le 4.00\times 10^{-15}$, $|\Delta\mathcal{K}|/E_0^2\le 7.11\times 10^{-14}$, and $|R'(r_{\mathrm{fin}})|/r_0^3\le 3.61\times 10^{-15}$, achieving minimum (terminal) relative $\gamma_L$ errors of $4.63\times 10^{-11}$ ($4.63\times 10^{-11}$), $6.96\times 10^{-11}$ ($3.69\times 10^{-10}$), and $6.87\times 10^{-12}$ ($9.68\times 10^{-11}$) on the prograde, zero-$L_z$, and retrograde wings [Fig.~\ref{fig:subrings}(b) and Table~\ref{tab:encke_3wings}]. Figure~\ref{fig:subring_sampling} quantifies subring sampling accuracy on a common $640\times 640$ region of interest within the native $2560\times 1440$ (QHD 2K) canvas of \texttt{Shot\,07}. Using pre-PSF linear luminance ($0$ unresolved rays), the native adaptive $[16,256]\,\mathrm{SPP}$ configuration ($68.61\times 10^6$ geodesics) has a relative $L_2$ discrepancy of $1.735\%$ from the exact $3\times 3$ box-binned $7680\times 4320\to 2560\times 1440$ 8K reference ($900.95\times 10^6$ geodesics). Uniform $1{,}024\,\mathrm{SPP}$ ($419.43\times 10^6$ geodesics) and reference-budget-matched $2{,}200\,\mathrm{SPP}$ sampling ($901.12\times 10^6$ geodesics, $+0.019\%$ ray-count match) reduce this discrepancy to $0.491\%$ and $0.388\%$, respectively, corresponding to reductions of $3.53\times$ and $4.47\times$ relative to the adaptive result. The radial profiles show recovery of the narrow subring trough, while the matched-budget comparison gives a $0.388\%$ residual for the tested pixel-integration setup.

\section{Trans-sonic octic blow-up, near-horizon desingularization, and dual-moment returning radiation}
\label{sec:matter}

\subsection{Interval-certified double-zero blow-up of the octic relativistic sonic locus}
\label{sec:sonic_blowup}

Across the exterior plunging zone $r_+ < r < r_{\ISCO}$ \cite{PageThorne1974,Abramowicz1978,MummeryBalbus2023,MummeryStone2024}, replacing uncorrelated noise with a stationary axisymmetric polytropic sheet ($P = K\rho_0^\Gamma$, specific enthalpy $h = 1 + \frac{\Gamma}{\Gamma-1}K\rho_0^{\Gamma-1} = \frac{\Gamma-1}{\Gamma-1 - c_s^2}$, adiabatic sound speed $c_s^2 = \frac{\Gamma P}{\rho_0 h}$, conserved vertical half-thickness $H_0$) enforces relativistic baryon, energy, and angular-momentum conservation:
\begin{align}
\dot{M} &= -4\pi H_0\,r\,\rho_0(r)\,u^r(r) = \mathrm{const}, \nonumber\\
\mathcal{E}_f &= -h\,u_t = \mathrm{const}, \qquad
\ell_f = -\frac{u_\phi}{u_t} = \mathrm{const}.
\label{eq:hydro_conservation}
\end{align}
Eliminating $(\rho_0, u^r)$ via the equatorial mass-shell normalization $g^{\mu\nu}u_\mu u_\nu = -1$ ($g_{rr}=r^2/\Delta$), namely $r^2(u^r)^2 = \allowbreak \Delta(r)\bigl[\mathcal{E}_f^2 U_{\mathrm{eff}}(r,\ell_f)/h^2 - 1\bigr]$ with $\Delta(r)U_{\mathrm{eff}}(r,\ell_f) \equiv r^2 + a^2 - \ell_f^2 + 2(a-\ell_f)^2/r > 0$, casts trans-sonic flow with $\Gamma=4/3$ into a degree-8 polynomial equation $P(r,x)=0$ in the dimensionless enthalpy variable $x(r) \equiv h(r)/h(r_s)$ (or equivalently $\tilde{x}=(\rho_0/\rho_s)^{1/3}=(x-x_{\min})/(1-x_{\min})$, normalized to $1$ at the sonic radius $r_s$):
\begin{align}
P(r,x) &\equiv \Delta(r)\,\Bigl[\mathcal{E}_f^2 U_{\mathrm{eff}}(r,\ell_f) - h_s^2 x^2\Bigr](x - x_{\min})^6 - \mathcal{C}_s\,x^2 \nonumber\\
&= \sum_{m=0}^8 A_m(r)\,x^m = 0,
\label{eq:octic_bernoulli}
\end{align}
where $x_{\min} = 1/h_s$ corresponds to $c_s=0$ and $\mathcal{C}_s$ fixes the critical mass flux $r^2\rho_0^2(u^r)^2 = J_2$ through $r_s$. Because $r_s$ is a trans-sonic saddle point where a subsonic outer branch ($r>r_s$) crosses smoothly into a supersonic plunging branch ($r<r_s$), the polynomial and both first partial derivatives vanish simultaneously at $(r_s,1)$:
\begin{equation}
P(r_s, 1) = 0, \qquad
\frac{\partial P}{\partial x}(r_s, 1) = 0, \qquad
\frac{\partial P}{\partial r}(r_s, 1) = 0.
\label{eq:sonic_saddle}
\end{equation}

\begin{figure*}[!tbp]
\centering
\includegraphics[width=\textwidth]{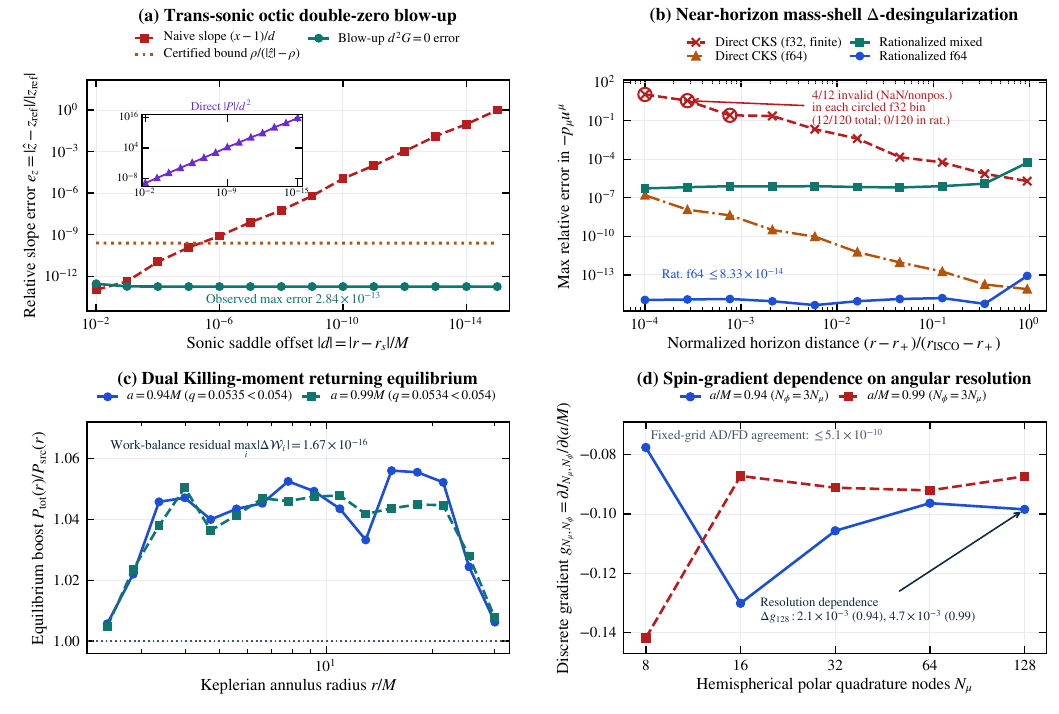}
\caption{Quantitative verification of trans-sonic, near-horizon, and returning-radiation interfaces. (a)~Maximum relative slope error $e_z=|\hat{z}-z_{\mathrm{ref}}|/|z_{\mathrm{ref}}|$ across $44$ sonic models (combining $\pm d$ at each $|d|\in[10^{-15},10^{-2}]$; at $d=0$, $e_z\le 1.79\times 10^{-13}$): naive $(x-1)/d$ reaches $100\%$ error at $|d|=10^{-15}$, whereas blow-up $d^2 G(d,z)=0$ achieves observed max error $2.84\times 10^{-13}$ ($|\Delta z|\le 8.17\times 10^{-13}$) below the outward-rounded interval bound $\rho/(|\hat{z}|-\rho)\le 2.47\times 10^{-10}$ ($\rho=2\times 10^{-11}$); inset shows direct octic $|P|/d^2$ blow-up to $7.1\times 10^{17}$. (b)~Maximum relative error in $-p_\mu u^\mu$ across $120$ trials ($12$ per distance bin): finite \texttt{binary32} direct CKS reaches $11.17$, $3.67$, and $0.265$ in the three innermost bins while incurring $4/12$ invalid (\texttt{NaN}/nonpositive) samples per circled bin ($12/120$ total), whereas $\Delta$-rationalized mixed and \texttt{binary64} evaluations yield $0/120$ invalid samples and worst-case errors $5.38\times 10^{-5}$ and $8.33\times 10^{-14}$. (c)~Equilibrium returning-flux boost $P_{\mathrm{tot}}(r)/P_{\mathrm{src}}(r)$ ($N_r=16, N_\mu=16, N_\phi=48, \alpha_{\mathrm{alb}}=0.5$; $q=0.0535, 0.0534 < 0.054$; max per-ring torque-work balance residual $1.67\times 10^{-16}$). (d)~Discrete spin-gradient $g_{N_\mu,N_\phi}=\partial J_{N_\mu,N_\phi}/\partial(a/M)$ dependence on angular resolution ($N_\phi=3N_\mu$), contrasting last-step resolution change $\Delta g_{128}=|g_{128}-g_{64}|$ ($2.09\times 10^{-3}$ at $a=0.94M$, $4.74\times 10^{-3}$ at $a=0.99M$) against fixed-grid AD/FD agreement ($1.71\times 10^{-12}$--$5.10\times 10^{-10}$ across all five grids).}
\label{fig:matter_interfaces}
\end{figure*}

Numerically solving $P(r,x)=0$ near $d \equiv r - r_s \to 0$ and forming the slope $z \equiv (x-1)/d$ loses half of all floating-point digits at the double root ($\propto |d|^{-1}\sqrt{\varepsilon_{64}}$), while direct octic evaluation $|P(r,x)|/d^2$ diverges as $|d|^{-2}\varepsilon_{64}$ to $7.1\times 10^{17}$ and rounded subtraction $(x-1)/d$ loses $100\%$ precision at $|d|\le 10^{-15}$ [Fig.~\ref{fig:matter_interfaces}(a)]. We remove this singularity algebraically via \emph{exact double-zero blow-up} $x = 1 + dz$: expanding $P(r_s+d, 1+dz)$ in exact Taylor polynomials around $(r_s,1)$ cancels all $O(1)$ and $O(d)$ terms identically by Eq.~\eqref{eq:sonic_saddle}, factoring out $d^2$ analytically:
\begin{widetext}
\begin{equation}
P(r_s + d,\, 1 + dz) \equiv d^2 G(d,z), \quad
G(d,z) = \frac{1}{2}P_{xx} z^2 + P_{rx} z + \frac{1}{2}P_{rr} + d\sum_{j=0}^3 \frac{1}{6}\binom{3}{j}\frac{\partial^3 P}{\partial r^{3-j}\partial x^j}\Big|_{(r_s,1)}\! z^j + \sum_{k=4}^{8} d^{k-2} G_k(d,z) = 0.
\label{eq:sonic_blowup}
\end{equation}
\end{widetext}
At $d=0$, $G(0,z_s)=0$ is a nondegenerate quadratic ($\Delta_s = P_{rx}^2 - P_{xx}P_{rr} > 0$) whose physical supersonic-plunge root $z_s$ has nonvanishing simple derivative $\partial_z G(0,z_s) \ne 0$.

\begin{proposition}[Interval Certification of the Trans-Sonic Branch]
\label{prop:krawczyk}
Let $\tilde{z}$ be the Newton--Horner iterate of $G(d,z)=0$ for $|d|>0$, and let $[z]=[\tilde{z}-\delta,\tilde{z}+\delta]$ be a candidate interval evaluated in IEEE-754 outward-rounded interval arithmetic \cite{Krawczyk1969,Moore1977}. Define the Krawczyk operator
\begin{equation}
\mathcal{K}_{\mathrm{int}}([z]) \equiv \tilde{z} - \frac{G(d,\tilde{z})}{\partial_z G(d,\tilde{z})} + \left(1 - \frac{\partial_z G(d,[z])}{\partial_z G(d,\tilde{z})}\right)\bigl([z] - \tilde{z}\bigr).
\label{eq:krawczyk}
\end{equation}
Whenever $0\notin \partial_z G(d,[z])$ and either $\mathcal{K}_{\mathrm{int}}([z])\Subset\operatorname{int}([z])$ or outward-rounded endpoint enclosures satisfy $G(d,[\tilde{z}-\delta])\cdot G(d,[\tilde{z}+\delta]) < 0$ (strict monotone Bolzano bracketing), existence and uniqueness of a smooth physical root $z^*(d)\in [z]$ are guaranteed, yielding $x^*(r_s+d)=1+d\,z^*(d)$ without subtractive cancellation.
\end{proposition}

Proposition~\ref{prop:krawczyk} certifies $11{,}286/11{,}286$ parameter points across $a\in[-0.95,0.998]M$ and $660/660$ near-sonic fixtures ($44$ models across $d=0$ and $|d|\in[10^{-15},10^{-2}]$) with observed worst-case relative slope error $e_z\le 2.84\times 10^{-13}$ (absolute $|\Delta z|\le 8.17\times 10^{-13}$) against 100-digit \texttt{mpmath}, strictly inside the outward-rounded relative interval bound $\rho/(|\hat{z}|-\rho)\le 2.47\times 10^{-10}$ [Fig.~\ref{fig:matter_interfaces}(a)]. Across $r_+<r<r_{\ISCO}$, non-axisymmetric kinematic spiral emissivity advects passively along the conservative trans-sonic background streamlines ($\mathbf{u}\cdot\nabla\phi_{\mathrm{spiral}}=0$) via characteristic phase and proper-time integrals
\begin{align}
\phi_{\mathrm{spiral}}(t,r,\phi) &= \phi - \Omega_{\mathrm{pat}} t - \chi_{\mathrm{flow}}(r), \nonumber\\
\chi_{\mathrm{flow}}(r) &= \int_{r}^{r_{\ISCO}}\frac{u^{\bar{\phi}}(r') - \Omega_{\mathrm{pat}}u^t(r')}{-u^r(r')}\,\dd r', \nonumber\\
\tau_{\mathrm{flow}}(r) &= \int_{r}^{r_{\ISCO}}\frac{\dd r'}{-u^r(r')}.
\label{eq:streamline_drift}
\end{align}

\subsection{Near-horizon mass-shell \texorpdfstring{$\Delta$}{delta}-desingularization and dual-moment returning radiation}
\label{sec:horizon_returning}

\begin{table*}[!tbp]
\caption{Quantitative verification summary distinguishing guarantee types: exact algebraic identities (\texttt{Alg}), outward-rounded interval enclosures (\texttt{Int}), conditional asymptotic estimators (\texttt{Asym}), and empirical oracle/control benchmarks (\texttt{Ref}).}
\label{tab:certified_gates}
\begin{ruledtabular}
\scriptsize
\setlength{\tabcolsep}{3pt}
\begin{tabular}{@{}p{0.14\textwidth}p{\dimexpr0.23\textwidth-2\tabcolsep\relax}p{\dimexpr0.22\textwidth-2\tabcolsep\relax}p{\dimexpr0.32\textwidth-2\tabcolsep\relax}p{\dimexpr0.09\textwidth-2\tabcolsep\relax}@{}}
\tblleft Gate & \tblleft Configuration & \tblleft Reference Harness & \tblleft Measured Bound / Residual & \tblright Type \\
\hline
\tblleft \textsc{Carlson-RF20} & \tblleft $a=0.94M, \theta_o=17^\circ, \beta=0.6c, n\le 20$ & \tblleft 140-digit \texttt{mpmath} ($n=1\dots 20$) & \tblleft Rel.\ err $1.79\times 10^{-14}$; 5- vs 4-img $3.4\times 10^4\times$ & \tblright \texttt{Asym/Ref} \\
\tblleft 3D \textsc{Encke-CKS} & \tblleft $a=0.94M, \theta_o=60^\circ$, 3 wings, $19$ hits & \tblleft Exact Teo double-root $\gamma_L(r_0)$ & \tblleft $|R'|/r_0^3\le 3.6\times 10^{-15}$; min $6.9\times 10^{-12}$, term.\ $\le 3.7\times 10^{-10}$ & \tblright \texttt{Alg/Ref} \\
\tblleft Pole-On Echoes & \tblleft $\theta_o=0^\circ, \theta_{\mathrm{em}}=\frac{\pi}{2}, \beta=0.6c$ & \tblleft 70-digit ZAMO + exact \texttt{Fraction} & \tblleft $\delta_0$: $\le 8.3\times 10^{-11}$; 8-echo $86\times$--$1{,}278\times$ gain & \tblright \texttt{Asym/Ref} \\
\tblleft BL/PW 96-Ray & \tblleft Scenes A \& B ($96$ rays, $241$ hits + $h/2$) & \tblleft 60-digit BL/Carter + Penrose--Walker & \tblleft $96/96$ fate; $m=1$ EVPA $6.2\times 10^{-13}\,\mathrm{rad}$; $h/2$: $16.03\times$ & \tblright \texttt{Ref} \\
\tblleft Sonic Blow-Up & \tblleft $11{,}286$ pts + $660$ tests ($|d|\le 10^{-2}$) & \tblleft 100-digit \texttt{mpmath} + Krawczyk & \tblleft $11{,}286/11{,}286$ enclosed; $e_z\le 2.84\times 10^{-13}$ & \tblright \texttt{Int/Ref} \\
\tblleft Cauchy Jump & \tblleft $128$ rays, $N\in\{18,20\}$ ($59$ gated) & \tblleft Picard disk + \texttt{DOP853} & \tblleft $208/208 < \sqrt{3}B_{\mathrm{ang}}$; $|\Delta\mathbf{x}|\le 3.90\times 10^{-12}M$ & \tblright \texttt{Alg/Ref} \\
\tblleft Zero-ODE EVPA & \tblleft $8$ multi-hit rays ($r_{\min}\ge 2.55M$) & \tblleft 16-Christoffel ODE & \tblleft $|\Delta\psi|\in[3.98\times 10^{-12}, 1.25\times 10^{-8}]\,\mathrm{rad}$ & \tblright \texttt{Alg/Ref} \\
\tblleft Horizon $-p_\mu u^\mu$ & \tblleft $120$ pts to $10^{-4}(r_{\ISCO}-r_+)$ & \tblleft 80-digit BL oracle & \tblleft $5.38\times 10^{-5}$ mixed; $8.33\times 10^{-14}$ \texttt{f64} & \tblright \texttt{Alg/Ref} \\
\tblleft Dual Returning & \tblleft $a\in\{0.94,0.99\}M$, fixed $\mathbf{F}_{\mathrm{PT}}$ & \tblleft Killing $(E,L_z)$ + Perron $\mathbf{w}$ & \tblleft $q_w\le 0.05352$ ($\|T^0\|_\infty=0.214$); work $1.67\times 10^{-16}$ & \tblright \texttt{Int/Alg} \\
\tblleft \textsc{Adjoint-CKS} & \tblleft $8$-ray V-curve + $1{,}024$-ray 2K self-test & \tblleft Central FD + same-solver target & \tblleft Grad $6.57\times 10^{-11}$; $a_8-0.94M = 3.33\times 10^{-16}M$ & \tblright \texttt{Alg/Ref} \\
\tblleft 2K Long-Baseline & \tblleft $2048\times 1152$ ($604\mathrm{M}$ rays), $0.5$--$35\,\mathrm{G}\lambda$ & \tblleft \texttt{FP64} \& composite \texttt{FP32} ctrl & \tblleft RMS diff.\ $3.81\times 10^{-7}$ vs.\ $5.19\times 10^{-3}$ ($1.36\times 10^4\times$) & \tblright \texttt{Ref} \\
\tblleft Shadow \& GPU & \tblleft $a\in[0,0.99]M$; 4K 2-GPU & \tblleft Bardeen; 1- vs 2-GPU & \tblleft Shadow $|\Delta r|\le 0.017M$; 4K RMSE $=0.0$ & \tblright \texttt{Ref} \\
\end{tabular}
\end{ruledtabular}
\end{table*}

Auditing radiative transfer as $r\to r_+$ uncovered a subtle numerical pathology: although outgoing-CKS coordinates are regular across $\mathcal{H}^-$, computing $-p_\mu u^\mu$ directly from CKS $u^\mu$-normalization pits $O(1)$ components against $\Delta(r) = r^2-2r+a^2 \to 0$. Across $120$ exact near-horizon fixtures down to $r-r_+ = 10^{-4}(r_{\ISCO}-r_+)$ [Fig.~\ref{fig:matter_interfaces}(b)], direct CKS evaluation incurs a $1{,}117\%$ ($11.17$) maximum relative error and $12/120$ nonpositive/NaN energies in \texttt{binary32}. Introducing the specific-enthalpy-normalized four-velocity Killing components $E_m \equiv -u_t = \mathcal{E}_f/h$ and $L_m \equiv u_\phi = \ell_f\mathcal{E}_f/h$ (so $g^{\mu\nu}u_\mu u_\nu = -1$ holds for arbitrary $h\ge 1$, reducing to $(E_m,L_m)=(\mathcal{E}_f,L_f)$ in the cold ISCO plunge limit $h=1$), let $P_g = E_0(r^2+a^2)-aL_{z0}$, $S_g = \sqrt{P_g^2 - \Delta\mathcal{K}_0}$, $P_m = E_m(r^2+a^2)-aL_m$, and $S_m = \sqrt{P_m^2 - \Delta D_m}$ with $D_m = r^2 + (L_m-aE_m)^2$. The co-infalling contraction ($\dot{r}<0, u^r<0$) contains $(P_g P_m - S_g S_m)/\Delta$ (whereas outward-escaping photons $\dot{r}>0$ use $(P_g P_m + S_g S_m)/\Delta > 0$ without cancellation). Factoring $P_g P_m - S_g S_m$ divides out $\Delta$ analytically on the equatorial plane ($\Sigma=r^2$):
\begin{widetext}
\begin{equation}
-p_\mu u^\mu = \frac{1}{r^2}\!\left[\frac{P_m\,\mathcal{K}_0}{P_g + S_g} + \frac{S_g\bigl[r^2 + (L_m - aE_m)^2\bigr]}{P_m + S_m} - (L_{z0} - aE_0)(L_m - aE_m)\right],
\label{eq:mass_shell_rationalized}
\end{equation}
\end{widetext}
where every denominator ($P_g+S_g \to 2P_g(r_+) > 0$ and $P_m+S_m \to 2P_m(r_+) > 0$) remains strictly bounded away from zero at $r_+$. Off the equatorial plane ($z\ne 0$, $\sin\theta\in(0,1]$ with $u^\theta = 0$), defining $B_m(\theta)\equiv L_m/\sin\theta - aE_m\sin\theta$ and $B_g(\theta)\equiv L_{z0}/\sin\theta - aE_0\sin\theta$, replacing the outer factor $r^{-2}\mapsto\Sigma^{-1}$ ($\Sigma = r^2 + a^2\cos^2\theta$), setting $D_m(\theta) = \Sigma + B_m(\theta)^2$ inside $S_m$, and replacing $(L_{z0}-aE_0)(L_m-aE_m)\mapsto B_g(\theta)B_m(\theta)$ preserves exact $g^{\mu\nu}u_\mu u_\nu = -1$ normalization and $\Delta$-cancellation throughout stationary-axisymmetric flows [whereas off-equatorial coronal-wind and millimeter-torus steps normalize four-velocities directly via local CKS metric inner products]. Evaluating Eq.~\eqref{eq:mass_shell_rationalized} with \texttt{double} camera launch invariants $(E_0,L_{z0},\mathcal{K}_0)$ reduces worst-case near-horizon error across all $120$ fixtures from $11.17$ to $5.38\times 10^{-5}$ in mixed precision and $8.33\times 10^{-14}$ in \texttt{binary64} ($0$ invalid samples; Table~\ref{tab:certified_gates}).

Above $r_{\ISCO}$, intrinsic viscous dissipation follows the relativistic Page--Thorne flux \cite{PageThorne1974}
\begin{align}
\mathcal{F}_{\mathrm{PT}}(r) &= \frac{3 G M \dot{M}}{8\pi r^3}\,f_{\mathrm{PT}}(x, a_*), \nonumber\\
f_{\mathrm{PT}}(x, a_*) &= \frac{x^2}{x^3 - 3x + 2a_*}\!\left[x - x_0 - \frac{3}{2}a_*\ln\frac{x}{x_0} \right. \nonumber\\
&\quad \left. - \sum_{\ell=1}^3 \frac{x_\ell(x_\ell^2 - 1)}{4}\ln\frac{x-x_\ell}{x_0-x_\ell}\right],
\label{eq:page_thorne}
\end{align}
where $x=\sqrt{r/M}$, $x_0=\sqrt{r_{\mathrm{edge}}/M}$, and $\{x_\ell\}_{\ell=1}^3$ are the cubic roots of $x^3-3x+2a_*=0$ [satisfying $f_{\mathrm{PT}}(x,a_*)\to 1$ as $x\to\infty$ and using the exact identity $\frac{1}{4}x_\ell(x_\ell^2-1)\equiv 3(x_\ell-a_*)^2/[x_\ell\prod_{\ell'\ne\ell}(x_\ell-x_{\ell'})]$ in \texttt{kerr.cu} to avoid $0/0$ root-coalescence cancellation as $|a_*|\to 1$, paired with \texttt{log1p} differences near $x\to x_0^+$]. When radiation emitted from annulus $j$ (angular velocity $\Omega_j = (r_j^{3/2}+a)^{-1}$, four-velocity $u^\mu_j = u^t_j(1,0,0,\Omega_j)$) bends over the black hole and strikes circular annulus $i$ ($u^\mu_i = u^t_i(1,0,0,\Omega_i)$), each captured photon carries conserved Killing energy $E = -p_t$ and axial angular momentum $L_z = p_\phi$. Because its absorbed comoving energy is $-p_\mu u^\mu_i = u^t_i(E - \Omega_i L_z)$ while its emitted comoving energy was $-p_\mu u^\mu_j$, differential rotation ($\Omega_i \ne \Omega_j$) couples radiative heating inextricably to axial torque. While Cunningham~\cite{Cunningham1976} formulated coupled energy- and stress-transfer functions and Dauser \emph{et al.}~\cite{Dauser2022} detailed proper-area/time reflection measures, lightweight photon-number matrices omit rotational work $\Omega\Delta L_z$. Here we hold the background viscous dissipation $\mathbf{F}_{\mathrm{PT}}$ fixed (without back-reacting radiation torque onto internal viscous disk stress) and track energy-momentum bookkeeping across logarithmic rings of coordinate area weight $A_i = \frac{1}{2}r_i^2(\ee^{\Delta\ln r_+} - \ee^{-\Delta\ln r_-})$ and ring-integrated variable $H_i \equiv A_i F_i$ [solving the linear system in $H_i$ before recovering surface flux $F_i = H_i/A_i$, with coordinate-to-proper time factors $(u^t_j)^{-1}$ and $u^t_i$ carried explicitly in $(-p_\mu u^\mu_j)^{-1}$ and $T^0_{ij}$]. Launching isotropic comoving bundles on $(N_\mu,N_\phi)$ hemispherical grids with thermal reprocessing fraction $\alpha_{\mathrm{alb}}\in(0,1]$, we accumulate two Killing-moment matrices $(K^E_{ij}, K^L_{ij})$:
\begin{align}
K^E_{ij} &= \frac{A_j}{A_i}\int_{\Omega_{j\to i}} \frac{-p_t}{-p_\mu u^\mu_j}\,\frac{\cos\vartheta_{\mathrm{em}}\,\dd\Omega_{\mathrm{em}}}{\pi}, \nonumber\\
K^L_{ij} &= \frac{A_j}{A_i}\int_{\Omega_{j\to i}} \frac{p_\phi}{-p_\mu u^\mu_j}\,\frac{\cos\vartheta_{\mathrm{em}}\,\dd\Omega_{\mathrm{em}}}{\pi}, \nonumber\\
T^0_{ij} &\equiv \alpha_{\mathrm{alb}}\max\!\Bigl(0,\, u^t_i\bigl(K^E_{ij} - \Omega_i K^L_{ij}\bigr)\Bigr),
\label{eq:dual_killing_operator}
\end{align}
where $-p_\mu u^\mu_i = u^t_i(E-\Omega_i L_z) > 0$ holds analytically for every future-directed captured photon, so $\max(0,\cdot)$ acts solely as a floating-point guard without altering positivity.

\begin{proposition}[Banach Positivity and Fixed-Background Torque-Work Accounting]
\label{prop:returning_work}
For any thermal reprocessing fraction $\alpha_{\mathrm{alb}}\in(0,1]$ such that either the unweighted surface-flux norm $\|T^0\|_\infty = \max_i\sum_j T^0_{ij} < 1$ or the Perron-weighted ring-power contraction factor $q_w \equiv \max_i (T^0_{\mathrm{pow}}\mathbf{w})_i / w_i < 1$ with $(T^0_{\mathrm{pow}})_{ij} = (A_i/A_j)T^0_{ij}$ and positive vector $\mathbf{w}=(I-T^0_{\mathrm{pow}})^{-1}\mathbf{1} > \mathbf{0}$ (with $F_{\mathrm{tot},i}=F_{\mathrm{PT},i}$ at $\alpha_{\mathrm{alb}}=0$), the multi-bounce Neumann equilibrium $\mathbf{F}_{\mathrm{tot}} = (I - T^0)^{-1}\mathbf{F}_{\mathrm{PT}}$ exists uniquely, satisfies $\mathbf{F}_{\mathrm{tot}}\ge\mathbf{F}_{\mathrm{PT}}$, and obeys the exact fixed-background energy-torque identity
\begin{align}
\sum_i A_i\,\frac{F_{\mathrm{tot},i} - F_{\mathrm{PT},i}}{\alpha_{\mathrm{alb}}\,u^t_i} &= \sum_{i,j} \Bigl(\Delta E_{j\to i} - \Omega_i\,\Delta L_{z,j\to i}\Bigr), \nonumber\\
E_{\mathrm{emit}} - \bigl(E_{\mathrm{esc}} + E_{\mathrm{hor}}\bigr) &= \sum_i A_i\,\frac{F_{\mathrm{tot},i} - F_{\mathrm{PT},i}}{\alpha_{\mathrm{alb}}\,u^t_i} \nonumber\\
&\quad + \sum_{i,j} \Omega_i\,\Delta L_{z,j\to i},
\label{eq:torque_work_balance}
\end{align}
where $(E_{\mathrm{emit}},E_{\mathrm{esc}},E_{\mathrm{hor}},\Delta E_{j\to i})$ and $\Delta L_{z,j\to i}$ denote Killing energy and axial angular-momentum rates per unit coordinate time $\dd t$ ($\dd\tau_i/\dd t = (u^t_i)^{-1}$), and $\Omega_i\,\Delta L_{z,j\to i}$ accounts for the orbital torque-work rate across differentially rotating Keplerian rings.
\end{proposition}

Across $a\in\{0.94,0.99\}M$ at $\alpha_{\mathrm{alb}}=0.5$ [Fig.~\ref{fig:matter_interfaces}(c)], outward-rounded interval verification gives $q_w = 0.05352, 0.05341 < 1$ (unweighted surface-flux norm $\|T^0\|_\infty = 0.21412 < 1$ at $a=0.94M$) and confirms the discrete accounting identity Eq.~\eqref{eq:torque_work_balance} to $1.67\times 10^{-16}$. Differentiating $J(a)=\mathbf{w}^\top(I-T^0(a))^{-1}\mathbf{F}_{\mathrm{PT}}(a)$ further reveals an instructive numerical lesson [Fig.~\ref{fig:matter_interfaces}(d)]: discrete reverse-mode AD matches central finite differences of the fixed-$(N_\mu,N_\phi)$ matrix to $1.71\times 10^{-12}$--$5.10\times 10^{-10}$, yet the continuum derivative $\dd J/\dd a$ receives a Reynolds boundary contribution along the moving shadow/disk-capture caustic $\partial\Omega_{j\to i}(a)$, shifting $\partial J/\partial a$ from $-0.1418$ ($N_\mu=8$) to $-0.0873$ ($N_\mu=128$) at $a=0.99M$. Discrete AD certifies the code derivative, whereas continuum accuracy across caustics requires dense or boundary-sliced angular quadrature \cite{Li2018}.

\section{Covariant spectral radiative transfer, 11-node CIE colorimetry, and Fraunhofer wave optics}
\label{sec:spectra}

Along each null geodesic, Lorentz invariance of photon phase-space density $I_\nu/\nu^3$ governs spectral intensity transport across multi-hit semi-transparent disk crossings, coronal wind envelopes, and Cardelli--Clayton--Mathis (CCM) power-law dust lanes \cite{Cardelli1989}:
\begin{align}
\frac{\dd}{\dd\lambda}\!\left(\frac{I_\nu}{\nu^3}\right) &= \frac{j_{\nu_{\mathrm{em}}}}{\nu_{\mathrm{em}}^2} - \nu_{\mathrm{em}}\,\alpha_{\nu_{\mathrm{em}}}\!\left(\frac{I_\nu}{\nu^3}\right), \nonumber\\
g_{\mathrm{rel}} &\equiv \frac{\nu_{\mathrm{obs}}}{\nu_{\mathrm{em}}} = \frac{(-p_\mu u^\mu)_{\mathrm{obs}}}{(-p_\mu u^\mu)_{\mathrm{em}}}, \nonumber\\
I_\lambda^{\mathrm{obs}}(\lambda) &= f_{\mathrm{col}}^{-4}\,g_{\mathrm{rel}}^{\alpha_{\mathrm{beam}}+\alpha_{\mathrm{shift}}}\,B_\lambda\!\bigl(\lambda\,g_{\mathrm{rel}}^{\alpha_{\mathrm{shift}}},\, T_{\mathrm{col}}(r)\bigr)\,\ee^{-\tau_\lambda} \nonumber\\*
&\equiv f_{\mathrm{col}}^{-4}\,g_{\mathrm{rel}}^{\alpha_{\mathrm{beam}}-4\alpha_{\mathrm{shift}}}\,B_\lambda\!\bigl(\lambda,\, g_{\mathrm{rel}}^{\alpha_{\mathrm{shift}}}T_{\mathrm{col}}(r)\bigr)\,\ee^{-\tau_\lambda},
\label{eq:spectral_transport}
\end{align}
where $T_{\mathrm{eff}}(r) = [\mathcal{F}_{\mathrm{tot}}(r)/\sigma_{\mathrm{SB}}]^{1/4}$ is the Stefan--Boltzmann effective temperature, $T_{\mathrm{col}}(r) = f_{\mathrm{col}}\,T_{\mathrm{eff}}(r)$ is the hardened color temperature ($f_{\mathrm{col}}=1$ across our default presets, normalized against reference Planckian luminance in \texttt{kerr.cu}), and integrating over $\lambda\in(0,\infty)$ yields exact bolometric scaling $\int_0^\infty I_\lambda^{\mathrm{obs}}(\lambda)\,\dd\lambda \propto g_{\mathrm{rel}}^{\alpha_{\mathrm{beam}}}T_{\mathrm{col}}^4$ across all diagnostic pairs: $(0,0)\mapsto g_{\mathrm{rel}}^0$ (intrinsic static), $(0,1)\mapsto g_{\mathrm{rel}}^0$ (pure spectral shift at constant bolometric power), $(4,0)\mapsto g_{\mathrm{rel}}^4$ (pure bolometric beaming), and $(4,1)\mapsto f_{\mathrm{col}}^{-4} B_\lambda(\lambda, g_{\mathrm{rel}} T_{\mathrm{col}})\ee^{-\tau_\lambda}$ (exact general relativity). Separating spectral temperature shift $T_{\mathrm{obs}} = g_{\mathrm{rel}}^{\alpha_{\mathrm{shift}}}T_{\mathrm{eff}}$ in the visible Planck table from bolometric power $P_{\mathrm{th}} = (T_{\mathrm{eff}}/T_{\mathrm{ref}})^{4\alpha_T}g_{\mathrm{rel}}^{\alpha_{\mathrm{beam}}}$ isolates \emph{optical Wien-tail steepening}: for $h_{\mathrm{P}} c/(\lambda k_B T_{\mathrm{eff}})\gg 1$, pure temperature shift ($\alpha_{\mathrm{shift}}=1,\alpha_{\mathrm{beam}}=0$) amplifies blue-wing flux exponentially as $\exp\bigl[\frac{h_{\mathrm{P}} c}{\lambda k_B T_{\mathrm{eff}}}(1 - g_{\mathrm{rel}}^{-1})\bigr]$ independently of $g_{\mathrm{rel}}^4$ bolometric beaming. Rather than approximating blackbody colors via empirical RGB ramps, we integrate Planck's law across $\lambda\in[380,780]\,\mathrm{nm}$ via 11-node symmetric Gauss--Legendre quadrature against Wyman--Sloan--Shirley analytical CIE 1931 color-matching functions $(\bar{x}(\lambda),\bar{y}(\lambda),\bar{z}(\lambda))$ \cite{Wyman2013}, followed by linear CIE-XYZ-to-Rec.709 projection:
\begin{widetext}
\begin{equation}
\begin{pmatrix} X \\ Y \\ Z \end{pmatrix}
= \sum_{q=1}^{11} w_q\,I_\lambda^{\mathrm{obs}}(\lambda_q)
\begin{pmatrix} \bar{x}(\lambda_q) \\ \bar{y}(\lambda_q) \\ \bar{z}(\lambda_q) \end{pmatrix}, \qquad
\begin{pmatrix} R_{\mathrm{lin}} \\ G_{\mathrm{lin}} \\ B_{\mathrm{lin}} \end{pmatrix}
= \begin{pmatrix}
\phantom{-}3.2404542 & -1.5371385 & -0.4985314 \\
-0.9692660 & \phantom{-}1.8760108 & \phantom{-}0.0415560 \\
\phantom{-}0.0556434 & -0.2040259 & \phantom{-}1.0572252
\end{pmatrix}
\begin{pmatrix} X \\ Y \\ Z \end{pmatrix}.
\label{eq:cie_quadrature}
\end{equation}
\end{widetext}

\begin{figure*}[!tbp]
\centering
\includegraphics[width=\textwidth]{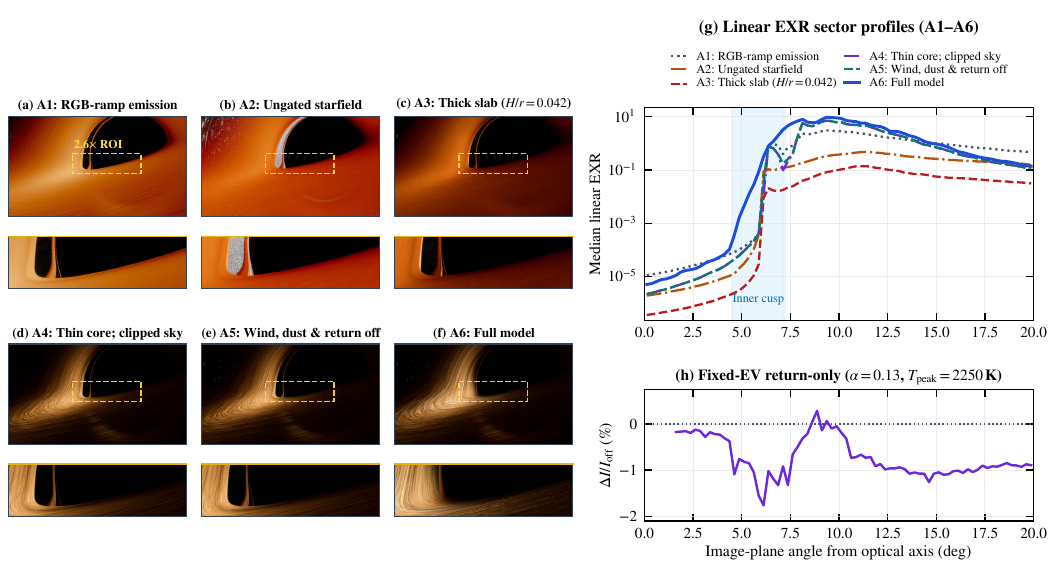}
\caption{Radiative-model configurations and inner-cusp structure (\texttt{A1}--\texttt{A6} at $1920\times 1080$, zero unresolved pixels, $98.6$-percentile display auto-exposure; dashed yellow box marks the common $738\times 216$-pixel ROI $[690\!:\!1428,\,402\!:\!618]$ displayed directly below each frame at $1920/738=2.60\times$ paper magnification with unit strip gain). (a)~\texttt{A1}: RGB-ramp emission saturating the inner cusp. (b)~\texttt{A2}: ungated starfield producing grey veiling glare. (c)~\texttt{A3}: thick slab ($H/r=0.042$) with blurred profile and artificial ISCO cliff. (d)~\texttt{A4}: thin core ($H/r=0.0032$) with clipped sky dynamic range. (e)~\texttt{A5}: bare thin core with coronal wind, dust extinction, plunging-sheet emission, and returning heating simultaneously disabled. (f)~\texttt{A6}: full model enabling 11-node CIE 1931 colorimetry, streamline-advected trans-sonic plunge, coronal wind, CCM dust lanes, returning heating, and hexagonal Fraunhofer PSF (sky purple-pixel fraction $0.0$). (g)~Pre-tonemap median linear EXR Rec.709 luminance profiles across all six configurations \texttt{A1}--\texttt{A6} within common image-plane sector $[-32^\circ,0^\circ]$ ($0.25^\circ$ bins; shaded band marks the $4.5^\circ$--$7.2^\circ$ inner-cusp region). (h)~Fixed-exposure ($\mathrm{EV}=0$) single-factor returning-radiation shift $\Delta I/I_{\mathrm{off}}$ ($\alpha_{\mathrm{ret}}=0.13$ vs.\ $0$) under peak-temperature normalization $T_{\mathrm{peak}}=2250\,\mathrm{K}$.}
\label{fig:ablation}
\end{figure*}

Figure~\ref{fig:ablation} compares six radiative-model configurations (\texttt{A1}--\texttt{A6}) inside the identical solver, illustrating how replacing RGB-ramp emission (\texttt{A1}), ungated starfield glare (\texttt{A2}), and thick Gaussian ISCO cliffs (\texttt{A3}) with razor-thin core geometry (\texttt{A4}--\texttt{A5}) and the combined coronal wind, CCM dust extinction, plunging-sheet emission, and dual-moment returning-heating terms (\texttt{A5}$\to$\texttt{A6}) shapes high-contrast inner-cusp structure while bounding out-of-gamut sky chromaticity leakage (``purple-pixel fraction'') to zero. Because optical visual presets normalize peak disk temperature to $T_{\mathrm{peak}}=2250\,\mathrm{K}$ (\texttt{visual\_kelvin}), a controlled fixed-exposure ($\mathrm{EV}=0$, auto-exposure off, $2.085\times 10^8$ geodesics) single-factor test toggling only returning-radiation heating ($\alpha_{\mathrm{ret}}: 0\to 0.13$) raises the inner normalization peak and redistributes normalized luminance by $-1.76\%$ ($6.1^\circ$) to $+0.29\%$ ($8.9^\circ$) [Fig.~\ref{fig:ablation}(h)], complementing the unrescaled $+4.0\%$--$+5.8\%$ physical power boost at fixed $\dot{M}$ [Fig.~\ref{fig:matter_interfaces}(c)].

\subsection{Coherence-bandwidth counterexample and Fraunhofer telescope diffraction}
\label{sec:fraunhofer}

Can spacetime geometry $(a,\theta_o,\gamma_L)$ alone determine an optical interference fringe envelope between lensed subring paths of geometric lag $\Delta T$? A direct Wiener--Khinchin calculation disproves any source-independent prescription:

\begin{proposition}[Spectral-Bandwidth Non-Universality of Multi-Path Kerr Interference]
\label{prop:coherence}
Let two lensed null paths from a stationary Gaussian-spectrum emitter $S(\omega) = (\sqrt{2\pi}\sigma_\omega)^{-1}\exp[-(\omega-\omega_0)^2/(2\sigma_\omega^2)]$ arrive with Kerr geometric delay $\Delta T > 0$. The complex degree of first-order mutual coherence is
\begin{align}
\gamma^{(1)}(\Delta T) &= \frac{\int_{-\infty}^{\infty} S(\omega)\,\ee^{-\ii\omega\Delta T}\,\dd\omega}{\int_{-\infty}^{\infty} S(\omega)\,\dd\omega} \nonumber\\
&= \ee^{-\ii\omega_0\Delta T}\,\exp\!\left(-\frac{1}{2}\sigma_\omega^2\,\Delta T^2\right).
\label{eq:coherence_counterexample}
\end{align}
In identical Kerr geometry, varying source bandwidth from $\sigma_\omega\Delta T = 10^{-2}$ to $\sigma_\omega\Delta T = 10$ drives $|\gamma^{(1)}|$ from $0.99995$ (full fringes) down to $1.93\times 10^{-22}$ (strictly incoherent intensity addition).
\end{proposition}

\begin{figure*}[!tbp]
\centering
\includegraphics[width=\textwidth]{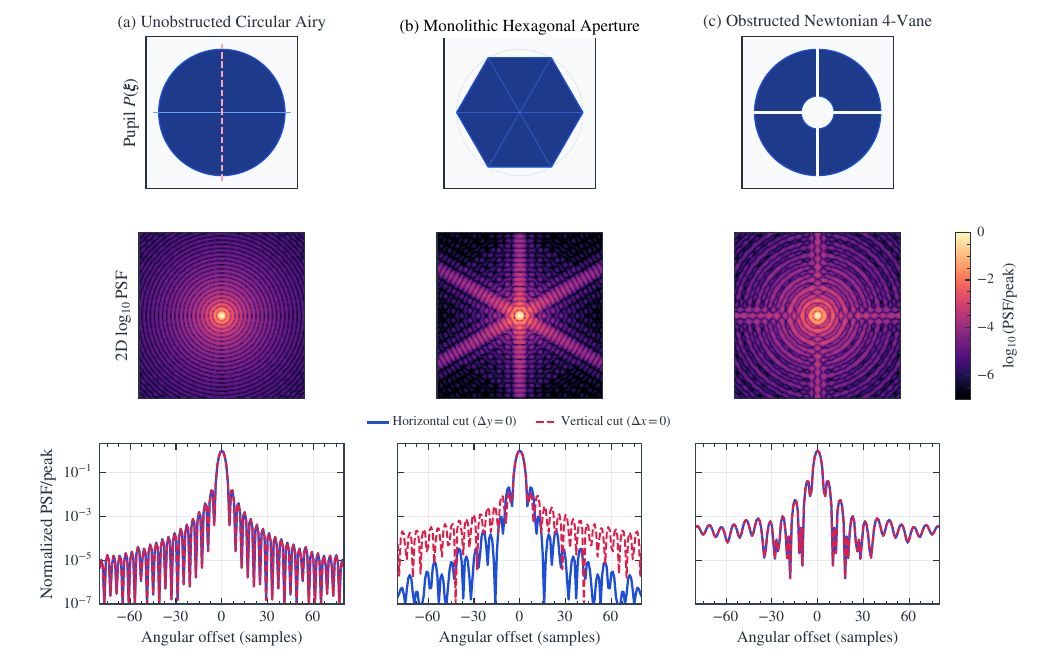}
\caption{Fraunhofer aperture masks and diffraction point-spread functions synthesized on the GPU via \texttt{cuFFT} [Eq.~\eqref{eq:fraunhofer_psf}; geometric bypass \texttt{None} corresponds to $\alpha_{\mathrm{psf}}=0$]. Top row: normalized telescope pupil functions $P(\bm{\xi})$ for (a)~unobstructed \texttt{Circular} Airy aperture (indicating horizontal and vertical 1D slice axes), (b)~monolithic \texttt{Hexagonal} aperture, and (c)~centrally obstructed \texttt{Newtonian} four-vane spider geometry. Middle row: two-dimensional logarithmic diffraction kernels $\log_{10}(\mathrm{PSF}/\mathrm{peak})$ spanning seven decades $[10^{-7},1]$. Bottom row: horizontal ($\Delta y=0$) and vertical ($\Delta x=0$) 1D diffraction profiles demonstrating isotropic Airy rings, six-fold azimuthal symmetry breaking between horizontal and vertical cuts on the hexagonal pupil, and orthogonal $f^{-2}$ spider-vane spikes on the Newtonian reflector.}
\label{fig:psf_matrix}
\end{figure*}

Because continuum thermal accretion emission ($\sigma_\omega/\omega_0\sim O(1)$) satisfies $\sigma_\omega\Delta T \gg 10^{10}$ across horizon-scale delays $\Delta T \sim 15M$, distinct subring orders add incoherently in intensity while wave optics enters through Fraunhofer telescope-pupil diffraction \cite{Goodman2017}. For normalized aperture pupil indicator $P(\bm{\xi})\in\{0,1\}$ on $\|\bm{\xi}\|_2\le 1$---implementing unobstructed circular ($P_{\mathrm{circ}}=\mathbf{1}_{\|\bm{\xi}\|\le 1}$), monolithic hexagonal ($P_{\mathrm{hex}}=\mathbf{1}_{\max_k|\bm{\xi}\cdot\mathbf{e}_k|\le \sqrt{3}/2}$ with $\mathbf{e}_k\in\{(0,1),(\pm\sqrt{3}/2,1/2)\}$), and obstructed Newtonian four-vane spider ($P_{\mathrm{Newt}}=\mathbf{1}_{\epsilon_{\mathrm{sec}}\le\|\bm{\xi}\|\le 1}\,\mathbf{1}_{\min(|\xi_x|,|\xi_y|)>w_v}$) pupils---continuous Fraunhofer diffraction defines $\mathrm{PSF}_\lambda(\bm{\theta}) = |\mathcal{F}\{P\}(D_{\mathrm{ap}}\bm{\theta}/\lambda)|^2 / |\int P(\bm{\xi})\,\dd^2\bm{\xi}|^2$. On the discrete GPU canvas, to capture wide-angle diffraction spikes and Airy wings over a compact $512^2$ pupil transform ($161\times 161$ central support $\|\mathbf{u}\|_\infty\le 80$) without broadening subpixel photon-ring caustics, \texttt{cuFFT} evaluates the unit-normalized Fourier power kernel $\overline{\mathrm{PSF}}$ and forms the controllable wide-angle halo blend ($\alpha_{\mathrm{psf}}\in[0,1]$, preserving an unbroadened geometric core at $\alpha_{\mathrm{psf}}<1$):
\begin{align}
\overline{\mathrm{PSF}}(\mathbf{u}) &= \frac{\bigl|\mathcal{F}\{P(\bm{\xi})\}(\mathbf{u})\bigr|^2}{\sum_{\|\mathbf{v}\|_\infty\le 80}\bigl|\mathcal{F}\{P(\bm{\xi})\}(\mathbf{v})\bigr|^2}, \nonumber\\
I_c^{\mathrm{obs}}(\mathbf{x}_{\mathrm{px}}) &= (1-\alpha_{\mathrm{psf}})\,I_c^{\mathrm{geom}}(\mathbf{x}_{\mathrm{px}}) \nonumber\\
&\quad + \alpha_{\mathrm{psf}}\bigl(I_c^{\mathrm{geom}} * \overline{\mathrm{PSF}}\bigr)(\mathbf{x}_{\mathrm{px}}),
\label{eq:fraunhofer_psf}
\end{align}
for $c\in\{R,G,B\}$. Figure~\ref{fig:psf_matrix} displays the exact aperture masks, two-dimensional logarithmic diffraction patterns $\log_{10}(\mathrm{PSF}/\mathrm{peak})$ down to $10^{-7}$, and horizontal/vertical cross-sections across all four optical modes.

\section{Reversible symplectic \textsc{Adjoint-CKS} and zero-spill GPU architecture}
\label{sec:gpu}

\subsection{Time-symmetric implicit-midpoint \textsc{Adjoint-CKS} with \texorpdfstring{$64\,\mathrm{B/ray}$}{64 B/ray} state memory}
\label{sec:adjoint_cks}

\begin{figure*}[!tbp]
\centering
\includegraphics[width=\textwidth]{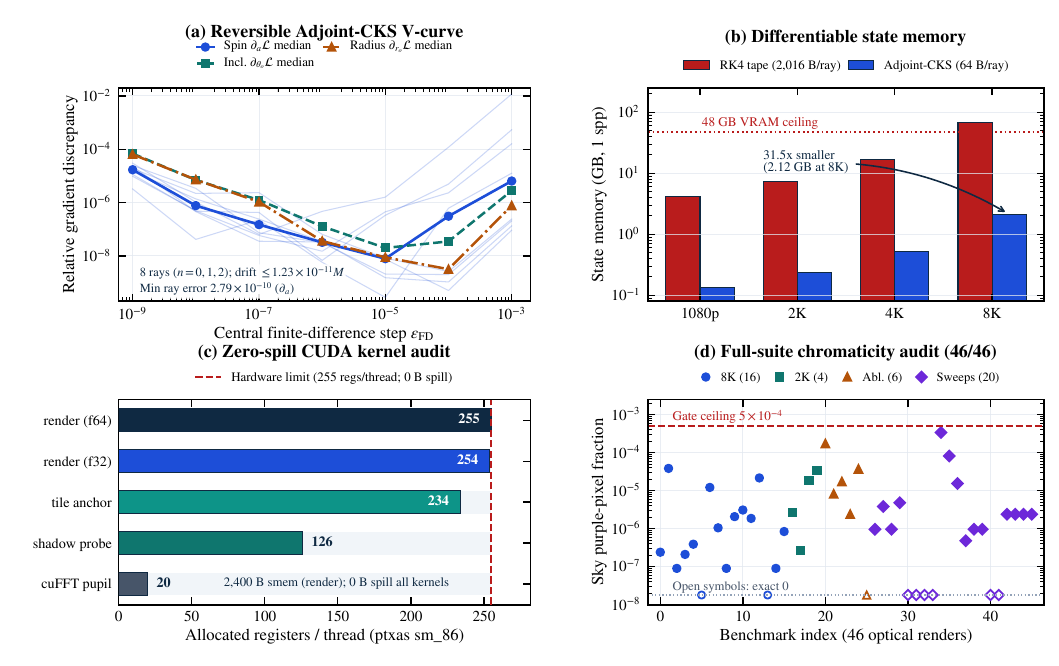}
\caption{Reversible symplectic adjoint verification, state-memory compression, zero-spill CUDA compilation, and full-suite chromaticity audit. (a)~Multi-step central-difference V-curves ($\epsilon_{\mathrm{FD}}\in[10^{-9},10^{-3}]$) across eight strong-field rays ($n=0,1,2$ equatorial crossings; faint curves: individual $\partial_a$ rays, bold curves: parameter medians), reaching $2.79\times 10^{-10}$ minimum relative error at $64\,\mathrm{B/ray}$ endpoint storage (round-trip drift $\le 1.23\times 10^{-11}M$). (b)~State memory scaling ($1\,\mathrm{ray/pixel}$) across 1080p--8K comparing checkpointed RK4 tapes ($2{,}016\,\mathrm{B/ray}$, $66.9\,\mathrm{GB}$ at 8K) against \textsc{Adjoint-CKS} ($64\,\mathrm{B/ray}$, $2.12\,\mathrm{GB}$ at 8K; $31.5\times$ smaller). (c)~Compiled \texttt{ptxas} (\texttt{sm\_86}) register allocation across all device kernels, capped at $254$--$255$ registers with $2{,}400\,\mathrm{B}$ shared memory and \texttt{0\,B} spill stores/loads. (d)~Sky purple-pixel fraction across all $46$ optical renders, all strictly below $5\times 10^{-4}$.}
\label{fig:gpu_audit}
\end{figure*}

Standard reverse-mode AD through an $N_{\mathrm{step}}$-step explicit RK4 geodesic solver stores intermediate stage states, consuming $2{,}016\,\mathrm{B/ray}$ under checkpointed trajectory-tape schedules ($66.9\,\mathrm{GB}$ across a single 8K frame at $1\,\mathrm{spp}$). Exploiting the canonical symplectic structure $\dot{\mathbf{y}} = \mathbf{J}\nabla_{\mathbf{y}}\mathcal{H}(\mathbf{y};\bm{\theta}) \equiv \mathbf{F}(\mathbf{y};\bm{\theta})$ with $\mathbf{J}=\bigl(\begin{smallmatrix} 0 & I_3 \\ -I_3 & 0 \end{smallmatrix}\bigr)$, our companion differentiable verifier implements the second-order implicit-midpoint map $\Phi_h$ \cite{Hairer2006},
\begin{align}
\mathbf{y}_{n+1} &= \mathbf{y}_n + h\,\mathbf{F}\!\left(\bar{\mathbf{y}}_n;\,\bm{\theta}\right), \qquad
\bar{\mathbf{y}}_n \equiv \frac{\mathbf{y}_n + \mathbf{y}_{n+1}}{2}, \nonumber\\
\Phi_{-h}\bigl(\Phi_h(\mathbf{y}_n)\bigr) &\equiv \mathbf{y}_n,
\label{eq:implicit_midpoint}
\end{align}
which is both canonically symplectic ($\mathbf{D}\Phi_h^\top \mathbf{J}\,\mathbf{D}\Phi_h = \mathbf{J}$) and strictly time-reversible: setting $h\mapsto -h$ reconstructs $\mathbf{y}_n$ from $\mathbf{y}_{n+1}$ alone [$64\,\mathrm{B/ray}$ persistent \texttt{Endpoint} payload $(\mathbf{y}_N,E_0,\lambda_*)$ at fixed macro-step $h=-1/128$ vs.\ $2{,}016\,\mathrm{B/ray}$ forward-checkpointed RK4 tape, or $2.12\,\mathrm{GB}$ vs.\ $66.9\,\mathrm{GB}$ at 8K $1\,\mathrm{spp}$, alongside register-local $6\times 6$ linear-solve workspace; Fig.~\ref{fig:gpu_audit}(a)]. When the final step uses a bisected midpoint fraction $\Delta\lambda_{\mathrm{last}} = t h$ ($t\in(0,1)$) so $\mathbf{y}_N = \Phi_{\Delta\lambda_{\mathrm{last}}}(\mathbf{y}_{N-1})$ lands on the equatorial stopping surface $z(\lambda_*)=0$, the discrete variable-step midpoint sensitivity vector $\mathbf{v}_h \equiv \partial_{\Delta\lambda_{\mathrm{last}}}\Phi_{\Delta\lambda_{\mathrm{last}}}(\mathbf{y}_{N-1}) = [I_6 - \frac{1}{2}\Delta\lambda_{\mathrm{last}}\mathbf{D}_{\mathbf{y}}\mathbf{F}(\bar{\mathbf{y}}_{N-1})]^{-1}\mathbf{F}(\bar{\mathbf{y}}_{N-1})$ projects terminal sensitivity via $\lambda_{N,z}\leftarrow \lambda_{N,z} - (\bm{\lambda}_N\cdot\mathbf{v}_h)/v_{h,z}$ (reducing to continuous event correction along $\mathbf{F}(\mathbf{y}_N)$ as $\Delta\lambda_{\mathrm{last}}\to 0$). For a terminal loss $\mathcal{L} = \ell(\mathbf{y}_N,\bm{\theta})$ launched from parameter-dependent camera initial conditions $\mathbf{y}_0(\bm{\theta})$ at unit conserved normalization $p_t=-1$ ($E_0=1$), differentiating Eq.~\eqref{eq:implicit_midpoint} backward across step sizes $\Delta\lambda_n\in\{h,\Delta\lambda_{\mathrm{last}}\}$ yields the complete discrete adjoint recurrence for $\bm{\lambda}_n \equiv (\partial\mathcal{L}/\partial\mathbf{y}_n)^\top$ and $\nabla_{\bm{\theta}}\mathcal{L}$ [$\bm{\theta}=(a,\theta_o,r_o)$]:
\begin{equation}
\begin{aligned}
&\left(I_6 - \frac{\Delta\lambda_n}{2}\mathbf{D}_{\mathbf{y}}\mathbf{F}(\bar{\mathbf{y}}_n;\bm{\theta})^\top\right)\bm{\mu}_n = \bm{\lambda}_{n+1}, \\
&\bm{\lambda}_n = 2\bm{\mu}_n - \bm{\lambda}_{n+1}, \\
&\nabla_{\bm{\theta}}\mathcal{L} = \partial_{\bm{\theta}}\ell(\mathbf{y}_N,\bm{\theta}) + (\partial_{\bm{\theta}}\mathbf{y}_0)^\top\bm{\lambda}_0 \\
&\qquad+ \sum_{n=0}^{N_{\mathrm{step}}-1} \Delta\lambda_n\,\bigl(\partial_{\bm{\theta}}\mathbf{F}(\bar{\mathbf{y}}_n;\bm{\theta})\bigr)^\top\bm{\mu}_n.
\end{aligned}
\label{eq:discrete_adjoint}
\end{equation}
Here $\partial_{\bm{\theta}}\ell(\mathbf{y}_N,\bm{\theta})$ denotes the explicit parameter derivative at fixed terminal state, and $(\partial_{\bm{\theta}}\mathbf{y}_0)^\top\bm{\lambda}_0$ accounts for the parameter dependence of the camera launch. Across an eight-ray strong-field benchmark spanning $n=0,1,2$ equatorial crossings ($r_o=25M$, $\theta_o=80^\circ$, $a=0.94M$, $h=-1/128$, $r_{\min}\ge 2.32M$, $3{,}098$--$5{,}229$ steps) swept across central finite-difference steps $\epsilon_{\mathrm{FD}}\in[10^{-9},10^{-3}]$ [Fig.~\ref{fig:gpu_audit}(a)], backward $64\,\mathrm{B/ray}$ state reconstruction exhibits round-trip position drift $7.39\times 10^{-15}M$--$1.23\times 10^{-11}M$ and V-curve minimum relative gradient discrepancies $2.79\times 10^{-10}$--$6.42\times 10^{-8}$ ($\partial_a$), $1.09\times 10^{-9}$--$3.61\times 10^{-7}$ ($\partial_{\theta_o}$), and $7.72\times 10^{-10}$--$3.25\times 10^{-8}$ ($\partial_{r_o}$) (Table~\ref{tab:certified_gates}).

\begin{figure*}[!tbp]
\centering
\includegraphics[width=\textwidth]{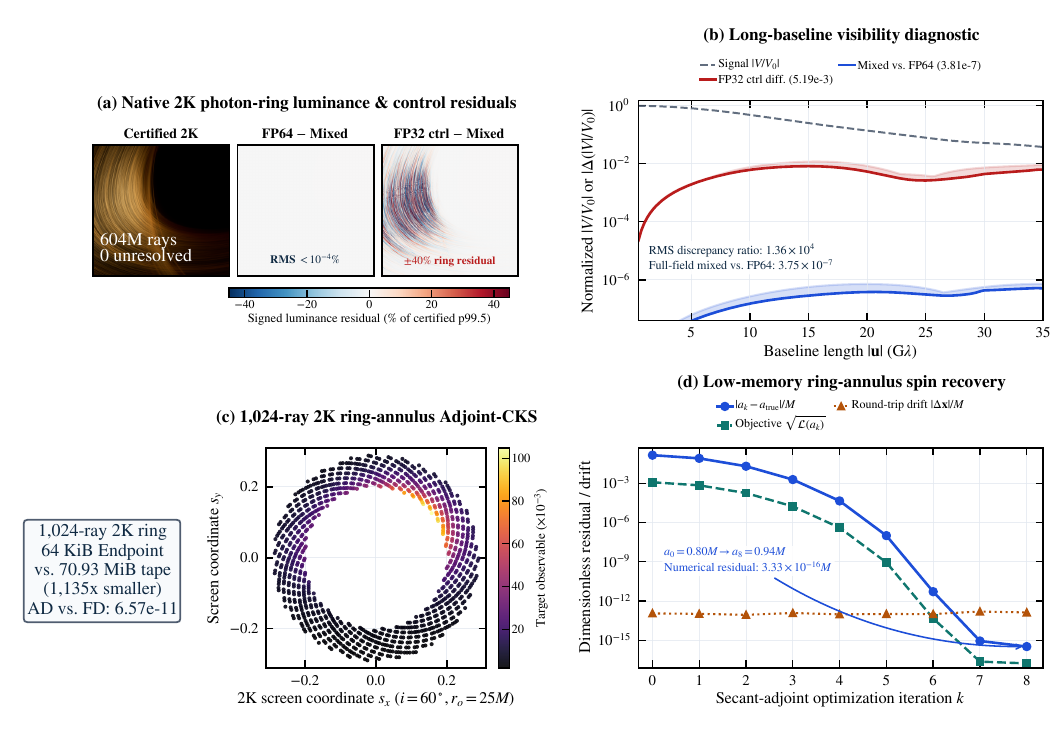}
\caption{Numerical-interface gains in long-baseline visibility and low-memory spin recovery. (a)~Zoomed photon-ring region of three matched native $2048\times 1152$ renders ($a=0.94M$, $i=60^\circ$, $r_o=28M$, $256\,\mathrm{SPP}$, $603.98\times 10^6$ geodesics/render, zero unresolved pixels) and signed linear-luminance residuals relative to the $99.5$th-percentile luminance of the certified frame: full-\texttt{FP64} geodesic trajectories minus certified mixed precision are indistinguishable from zero ($\mathrm{RMS}<10^{-4}\%$), whereas the uncertified \texttt{FP32} cutoff control ($r_+ + 0.03M$ cutoff, unguarded near-horizon contraction) imprints $\pm 40\%$ photon-ring residuals. (b)~Own-$V_0$-normalized visibility amplitude $|V(\mathbf{u})/V_0|$ and orientation-RMS difference $|\Delta(|V|/V_0)|$ relative to certified mixed precision (shaded bands: maxima across $0^\circ,45^\circ,90^\circ,135^\circ$) over $0.5$--$35\,\mathrm{G}\lambda$. Certified mixed precision agrees with the full-\texttt{FP64} reference to $3.81\times 10^{-7}$ RMS in normalized visibility amplitude, whereas the \texttt{FP32} cutoff control yields $5.19\times 10^{-3}$, corresponding to a discrepancy ratio of $1.36\times 10^4$. (c)~$1{,}024$-ray 2K screen ring-annulus setup for \textsc{Adjoint-CKS} ($i=60^\circ$, $r_o=25M$, $h=-1/64$), storing $64.0\,\mathrm{KiB}$ of \texttt{Endpoint} states vs.\ $70.93\,\mathrm{MiB}$ for the same-step six-state midpoint trajectory tape ($1{,}135\times$ reduction) with AD-vs-FD agreement $6.57\times 10^{-11}$. (d)~Low-memory ring-annulus spin recovery from $a_0=0.80M$ to $a_{\mathrm{true}}=0.94M$ in eight secant-adjoint iterations, reaching a numerical recovery residual of $3.33\times 10^{-16}M$.}
\label{fig:2k_payoff}
\end{figure*}

To demonstrate low-memory inverse recovery beyond isolated rays, the $1{,}024$-ray ring-annulus benchmark (\texttt{adjoint\_2k\_ring\_inversion.cpp}; Fig.~\ref{fig:2k_payoff}(c),(d)) performs single-parameter spin recovery on a $2048\times 1152$ camera (pixel pitch $0.72/1152$) at fixed inclination $i=60^\circ$ and observer radius $r_o=25M$. Quasi-random golden-angle sampling over the screen annulus $r_{\mathrm{scr}}\in[0.20,0.29]$ selects the first $N_{\mathrm{ray}}=1{,}024$ distinct pixels whose first equatorial crossing ($|z_N|<10^{-11}$ at $r>r_++0.075M$, located by $44$ midpoint bisections from macro-step $h=-1/64$) is regular across $a/M\in[0.78,0.96]$; these screen coordinates remain fixed throughout optimization. At each ray's terminal state $\mathbf{y}_{N,q}(a)$, the solver evaluates the unnormalized equatorial emissivity proxy $\mathcal{O}(\mathbf{y}_N;a) = r_{\mathrm{eq}}^{-2}\exp(-\sqrt{r_{\mathrm{eq}}^2}/6)$ with $r_{\mathrm{eq}}^2(a)\equiv x_N^2+y_N^2-a^2$ against noiseless synthetic targets $\mathcal{O}_q^{\mathrm{target}} = \mathcal{O}(\mathbf{y}_{N,q}(a_{\mathrm{true}});a_{\mathrm{true}})$ generated by the identical \texttt{double}-precision implicit-midpoint solver at $a_{\mathrm{true}}=0.94M$, minimizing the unweighted mean half-squared objective $\mathcal{L}(a) = (2 N_{\mathrm{ray}})^{-1}\sum_{q=1}^{N_{\mathrm{ray}}}[\mathcal{O}(\mathbf{y}_{N,q}(a);a)-\mathcal{O}_q^{\mathrm{target}}]^2$ via damped secant steps ($|\Delta a|\le 0.06M$ initialized from $a_{-1}=0.78M, a_0=0.80M$). The endpoint representation uses $64.0\,\mathrm{KiB}$, compared with $70.93\,\mathrm{MiB}$ for the same-step six-state midpoint trajectory tape, a factor of $1{,}135$ in persistent-state storage [whereas Fig.~\ref{fig:gpu_audit}(b)'s $31.5\times$ ratio compares against a checkpointed RK4 schedule]. At $a=0.84M$, the discrete adjoint matches central finite differences ($\epsilon=10^{-6}$) to $6.57\times 10^{-11}$ and maintains round-trip position drift below $1.58\times 10^{-13}M$. Starting from $a_0=0.80M$, optimization reaches $a_{\mathrm{true}}=0.94M$ in eight iterations with a same-discretization recovery residual of $3.33\times 10^{-16}M$ ($\mathcal{L}=2.98\times 10^{-34}$, verifying exact discrete-adjoint and time-reversal consistency rather than noisy astrophysical spin uncertainty). This division of labor is deliberate: fixed-step \textsc{Adjoint-CKS} serves targeted caustic-annulus differentiation and parameter recovery, whereas forward multi-megapixel rendering in Sec.~\ref{sec:cuda_arch} uses the adaptive Kahan-compensated RK4 CUDA pipeline without trajectory-tape allocation.

\subsection{\texorpdfstring{$1{,}649$}{1,649}-Line production CUDA engine, Kahan bridge, and tile-anchor gating}
\label{sec:cuda_arch}

\begin{table*}[!tbp]
\caption{Source-line breakdown and \texttt{nvcc -O3 --use\_fast\_math -Xptxas=-v} (\texttt{sm\_86}, NVIDIA RTX A6000) hardware compilation audit.}
\label{tab:code_gpu}
\begin{ruledtabular}
\scriptsize
\setlength{\tabcolsep}{3pt}
\begin{tabular}{@{}p{0.28\textwidth}p{\dimexpr0.335\textwidth-2\tabcolsep\relax}p{\dimexpr0.14\textwidth-2\tabcolsep\relax}p{\dimexpr0.10\textwidth-2\tabcolsep\relax}p{\dimexpr0.085\textwidth-2\tabcolsep\relax}p{\dimexpr0.06\textwidth-2\tabcolsep\relax}@{}}
\tblleft Module / CUDA Kernel & \tblleft Role / Precision Variant & \tblright LOC / Regs & \tblright Stack (B) & \tblright Shared (B) & \tblright Spill \\
\hline
\tblleft Core CUDA ray \& PSF unit (\texttt{kerr.cu}) & \tblleft Outgoing-CKS RK4, radiative transfer, cuFFT & \tblright $918$ LOC & \tblright --- & \tblright --- & \tblright --- \\
\tblleft Certified math header (\texttt{kerrlux\_certified.hpp}) & \tblleft CKY, Bernstein, Carlson-RF20, sonic \& returning & \tblright $300$ LOC & \tblright --- & \tblright --- & \tblright --- \\
\tblleft Scene \& multi-GPU driver (\texttt{render.py}) & \tblleft Declarative presets, atomic tile stealing, CLI & \tblright $241$ LOC & \tblright --- & \tblright --- & \tblright --- \\
\tblleft HDR I/O, audit \& build (\texttt{image\_io.cpp} + tools) & \tblleft 32-bit EXR, 16-bit PNG, chromaticity gate & \tblright $190$ LOC & \tblright --- & \tblright --- & \tblright --- \\
\tblleft Complete Production Codebase & \tblleft Dependency-free C++17 / CUDA / Python & \tblright $1{,}649$ LOC & \tblright --- & \tblright ABI $560\,\mathrm{B}$ & \tblright $0$ warn \\
\hline
\tblleft \texttt{render\_tiles<float>} & \tblleft Primary adaptive Kahan-bridge tile kernel & \tblright $254$ regs & \tblright $1{,}840$ & \tblright $2{,}400$ & \tblright $0\,\mathrm{B}$ \\
\tblleft \texttt{render\_tiles<double>} & \tblleft Exact FP64 reference \& retry tile kernel & \tblright $255$ regs & \tblright $1{,}824$ & \tblright $2{,}400$ & \tblright $0\,\mathrm{B}$ \\
\tblleft \texttt{sample\_anchors<f32/f64>} & \tblleft 145-probe tile-anchor smoothness kernel & \tblright $234$ regs & \tblright $1{,}440/1{,}432$ & \tblright $0$ & \tblright $0\,\mathrm{B}$ \\
\tblleft \texttt{probe\_rays<f32/f64>} & \tblleft Critical-curve bisection \& shadow probe & \tblright $126$ regs & \tblright $8/0$ & \tblright $0$ & \tblright $0\,\mathrm{B}$ \\
\tblleft \texttt{pupil/spectrum/pad/mix} & \tblleft Four cuFFT aperture-diffraction kernels & \tblright $12$--$20$ regs & \tblright $0$--$16$ & \tblright $0$ & \tblright $0\,\mathrm{B}$ \\
\end{tabular}
\end{ruledtabular}
\end{table*}

The complete forward CUDA ray tracer (\texttt{kerr.cu}), certified C++17 math header (\texttt{kerrlux\_certified.hpp}, housing CKY/Bernstein, \textsc{Carlson-RF20}, Mino exterior jumps, trans-sonic blow-up, dual-moment returning radiation, and zero-ODE EVPA), multi-GPU tile scheduler (\texttt{render.py}), HDR exporter (\texttt{image\_io.cpp}), chromaticity auditor, and build script occupy $1{,}649$ lines of dependency-free source code (Table~\ref{tab:code_gpu}), verified by a $560$-byte C++/Python ABI layout assertion. Five hardware-level mechanisms govern execution on NVIDIA Ampere (\texttt{sm\_86}):
\begin{enumerate}
\item \emph{Dual-precision Kahan--Babu\v{s}ka bridge and SFU-FMA reciprocals:} Hardware special-function seeds (\texttt{\_\_frcp\_rn}, \texttt{rsqrtf}) refined by two fused multiply-add Newton iterations achieve $\le 1\,\mathrm{ulp}$ \texttt{double} accuracy without IEEE division pipelines. In mixed mode, trajectories maintain Kahan--Babu\v{s}ka compensated \texttt{float} states \cite{Kahan1965,Higham2002}, promote all RK4 stages to \texttt{double} inside $r<5.2M$ ($94.43\,\mathrm{dB}$ linear HDR PSNR vs.\ full \texttt{fp64} at $2.17\times$ speedup), and escalate step-limited rays to a $262{,}144$-step \texttt{double} retry, yielding zero unresolved pixels across all $46$ renders. To connect numerical-interface precision directly to long-baseline interferometric observables, we rendered three matched $2048\times 1152$ ($256\,\mathrm{SPP}$, $603{,}979{,}776$ geodesics/frame, zero unresolved pixels; $58$ compiled \texttt{ptxas} device functions with \texttt{0\,B} register spill) optical benchmarks at the M87* angular scale ($\theta_g=3.825\,\mu\mathrm{as}$, $a=0.94M$, $i=60^\circ$, $r_o=28M$; Fig.~\ref{fig:2k_payoff}(a),(b)): our certified mixed-precision path, a full-\texttt{FP64} geodesic reference, and an uncertified \texttt{FP32} cutoff control using an artificial horizon offset $r_+ + 0.03M$ without Bernstein early capture or $\Delta$-rationalized near-horizon contraction. Evaluating complex visibilities via \texttt{FINUFFT} (verified against an explicit box DFT to $1.74\times 10^{-12}$), normalizing each render's visibility amplitude $|V(\mathbf{u})/V_0|$ by its own zero-baseline flux $V_0$, and averaging squared differences relative to the certified mixed-precision profile across four sky orientations ($0^\circ,45^\circ,90^\circ,135^\circ$) under a $10\%$ Tukey window, the certified mixed-precision path agrees with full-\texttt{FP64} trajectories to an RMS normalized visibility-amplitude difference of $3.81\times 10^{-7}$ over $0.5$--$35\,\mathrm{G}\lambda$ ($3.75\times 10^{-7}$ over the full field). The composite uncertified \texttt{FP32} cutoff control (combining single precision, the $r_+ + 0.03M$ cutoff, and unguarded near-horizon contraction) yields an RMS difference of $5.19\times 10^{-3}$ ($5.23\times 10^{-3}$ full-field, signed range $[-1.20\%,+0.91\%]$), giving a combined discrepancy ratio of $1.36\times 10^4$.

\item \emph{Zero register spills at $254/255$ registers:} Caching stage-0 metric scalars across adaptive step-size gating and RK4 stage~1 holds the primary adaptive tile kernels at $254$ (\texttt{float}) and $255$ (\texttt{double}) registers per thread with \texttt{0\,bytes} register spill stores or loads across every compiled device kernel [Fig.~\ref{fig:gpu_audit}(c); local stack frames in Table~\ref{tab:code_gpu} reside in per-thread local memory only for array-indexed temporaries].

\item \emph{Two-tier $4\times 4$ Laplacian-gated tile anchors and $R_2$ subpixel sky shading:} On each $32\times 32$ pixel tile, $145 = 9^2 + 8^2$ corner and midpoint probes test local smoothness. For any smooth scalar transport field $u(\xi,\eta)$ on a patch of width $h_p = 4\,\mathrm{px}$, the bilinear interpolant $\mathcal{I}_{4\times 4}[u]$ satisfies the midpoint Laplacian-trace identity alongside the Peano supremum bound:
\begin{align}
(\mathcal{I}_{4\times 4}[u]-u)(\tfrac{1}{2},\tfrac{1}{2}) &= \tfrac{1}{8}h_p^2(\partial_{\xi\xi}u + \partial_{\eta\eta}u) + O(h_p^4), \nonumber\\
\|\mathcal{I}_{4\times 4}[u] - u\|_{L^\infty} &\le \tfrac{1}{8}h_p^2\bigl(\|\partial_{\xi\xi}u\|_\infty + \|\partial_{\eta\eta}u\|_\infty\bigr).
\label{eq:hessian_bound}
\end{align}
Because the Laplacian trace vanishes on harmonic saddles such as $\xi^2-\eta^2$, the midpoint discrepancy serves as a heuristic smoothness indicator rather than an unconditional $L^\infty$ bound---interpolating transport only when all four corners share identical termination fate, none enters the critical zone ($r_{\min}<6.2M$ or winding $>1.6\,\mathrm{rad}$), and midpoint residuals stay below $2.5\times 10^{-3}$ (transmission), $3.5\times 10^{-3}$ (radiance), and $6\,\mu\mathrm{rad}$ (asymptotic sky angle)---prunes $25.0\%$--$28.4\%$ of full RK4 geodesics at $85.1$--$89.1\,\mathrm{dB}$ HDR PSNR while shading starfields and lensed background sources independently per subpixel on the 2D plastic-constant low-discrepancy $R_2$ sequence $(\phi_2^{-1},\phi_2^{-2})=(0.7548777,0.5698403)$ \cite{Roberts2018}.

\item \emph{Odd-strided SoA shared anchors and butterfly warp reductions:} Staging two half-block $5\times 5$ patch caches in \texttt{\_\_shared\_\_ SharedTransport grids[2]} with odd-strided structure-of-arrays layout \texttt{float fields[12][25]} ($2\times 12\times 25\times 4 = 2{,}400\,\mathrm{B}$ static shared memory per block in \texttt{render\_tiles<float/double>}) eliminates shared-memory bank conflicts across warp reads, while two-step \texttt{\_\_shfl\_xor\_sync} butterfly sums drive adaptive $[16,256]\,\mathrm{SPP}$ variance refinement so $94.45\%$ of ray budget concentrates onto critical pixels [Fig.~\ref{fig:overview}(b)].

\item \emph{$\Theta(1)$ streaming geodesic memory and bitwise-deterministic multi-GPU stealing:} Knuth-hashed $32\times 32$ tiles (\allowbreak\texttt{0x9e3779b9u}) are dynamically claimed in $64$-tile atomic batches across dual NVIDIA RTX A6000 GPUs ($2\times 49{,}140\,\mathrm{MiB}$), producing bitwise-identical 4K linear output ($\mathrm{RMSE}=0.0$, $22.25\,\mathrm{s}\to 8.62\,\mathrm{s}$ on isolated validation) while keeping streaming ray-buffer allocations at $1.28$--$2.0\,\mathrm{MiB}$ ($\sim 1.08\,\mathrm{GiB}$ during full-frame 8K \texttt{cuFFT}).
\end{enumerate}

\section{Orthogonal parameter sweeps and the 16-scene native 8K benchmark atlas}
\label{sec:atlas}

\begin{figure*}[!tbp]
\centering
\includegraphics[width=\textwidth]{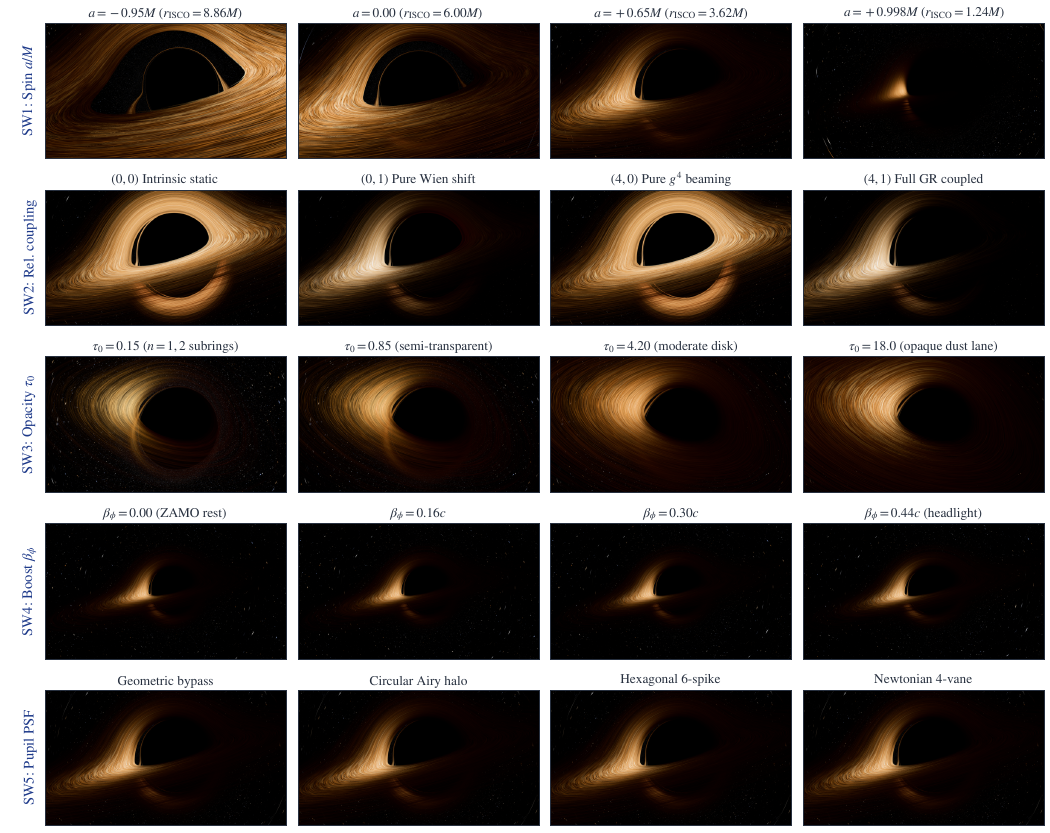}
\caption{Orthogonal physical parameter sweeps ($20$ renders at $1920\times 1080$, zero unresolved pixels). Row~1 (\texttt{SW1}, Spin $a/M$): $a=-0.95M$ ($r_{\ISCO}=8.86M$ evacuated retrograde cavity), $0.00$, $+0.65M$, and $+0.998M$ ($1.24M$ prograde cusp pressed against the vertical D-shadow wall). Row~2 (\texttt{SW2}, Relativistic Decomposition): static intrinsic emission $(\alpha_{\mathrm{beam}},\alpha_{\mathrm{shift}})=(0,0)$, pure Wien spectral shift $(0,1)$, pure $g^4$ bolometric beaming $(4,0)$, and full general-relativistic coupling $(4,1)$. Row~3 (\texttt{SW3}, Optical Depth $\tau_0$): $\tau_0=0.15$ (optically thin $n=0,1,2$ subrings dominant), $0.85$, $4.20$, and $18.0$ (opaque dust-lane self-occultation). Row~4 (\texttt{SW4}, Relativistic Flyby $\beta_\phi$): $\beta_\phi=0.00$, $0.16c$, $0.30c$, and $0.44c$ with exact conformal aberration centering. Row~5 (\texttt{SW5}, Fraunhofer Pupil): geometric impulse, circular Airy halo, hexagonal six-spike pupil, and Newtonian four-vane spider cross.}
\label{fig:sweeps}
\end{figure*}

\begin{figure*}[!tbp]
\centering
\includegraphics[width=\textwidth]{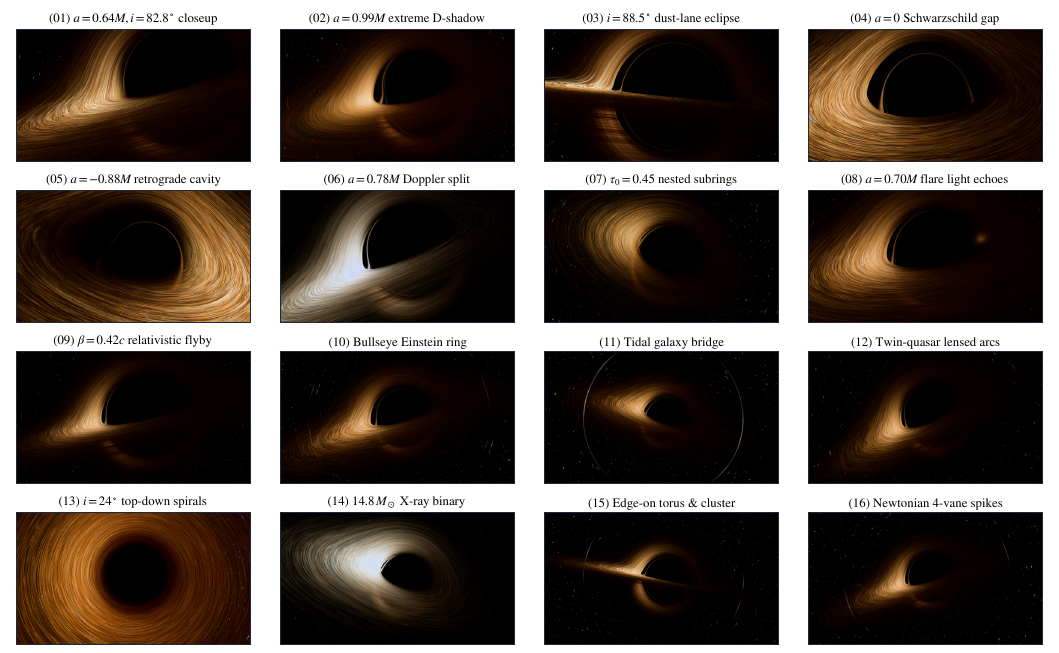}
\caption{Complete $4\times 4$ atlas of the $16$ native 8K master renders (\texttt{Shots\,01}--\texttt{16}; physical parameters and hardware telemetry in Table~\ref{tab:8k_telemetry}). Driven by declarative scene configurations through the identical $1{,}649$-line solver, the suite spans close-up trans-ISCO shear maelstroms (\texttt{01}), $a=0.99M$ D-shaped shadows (\texttt{02}), $88.5^\circ$ equatorial dust eclipses (\texttt{03}), Schwarzschild photon gaps (\texttt{04}), retrograde ISCO cavities (\texttt{05}), sapphire-to-crimson Doppler splits (\texttt{06}), nested $n=0,1,2$ photon subrings (\texttt{07}), retarded-time magnetic flare echoes (\texttt{08}), $\beta=0.42c$ observer flybys (\texttt{09}), bullseye Einstein rings, tidal galaxy bridges, and twin quasars (\texttt{10}--\texttt{12}), pole-on trans-sonic spirals (\texttt{13}), $14.8\,M_\odot$ stellar-mass X-ray binary lensing (\texttt{14}), edge-on dusty tori (\texttt{15}), and Newtonian diffraction spikes (\texttt{16}).}
\label{fig:gallery_8k}
\end{figure*}

Figure~\ref{fig:sweeps} presents five four-point orthogonal parameter sweeps (\texttt{SW1}--\texttt{SW5}, $20$ renders at $1920\times 1080$), while Table~\ref{tab:8k_telemetry} and Fig.~\ref{fig:gallery_8k} document the complete $16$-scene native 8K benchmark atlas ($7680\times 4320$, $4.945\times 10^{10}$ adaptive samples, $3.903\times 10^{10}$ traced geodesics; complemented by decoupled 2K pure-lensing vs.\ coupled disk comparisons \texttt{S2K\_02}/\texttt{S2K\_01} at $r_o=116M$ and retrograde cavity transparency \texttt{S2K\_03} at $r_o=98M$).

\begin{table*}[!tbp]
\caption{Production telemetry across all $16$ native 8K benchmarks ($7680\times 4320 = 33{,}177{,}600$ pixels/frame; dual NVIDIA RTX A6000 GPUs; 32-bit EXR + 16-bit PNG). Every render completed with zero unresolved pixels and zero clipped-white haze.}
\label{tab:8k_telemetry}
\begin{ruledtabular}
\scriptsize
\setlength{\tabcolsep}{2.4pt}
\begin{tabular}{@{}llrrrrrrrrr@{}}
ID & Scene \& Physical Regime & $r_+/M$ & $r_{\ISCO}/M$ & Samp.\ ($10^9$) & SPP & Rays ($10^9$) & Crit.\ ($10^6$) & Retries & Wall (s) & Purple \\
\hline
\texttt{01} & Closeup maelstrom ($a=0.64M, i=82.8^\circ$) & $1.768$ & $3.659$ & $5.054$ & $152.33$ & $3.995$ & $18.80$ & $0$ & $2566.5$ & $2.41\times 10^{-7}$ \\
\texttt{02} & Extreme D-shadow ($a=0.99M, i=75.5^\circ$) & $1.141$ & $1.454$ & $3.981$ & $119.99$ & $3.365$ & $14.24$ & $50$ & $2355.9$ & $3.87\times 10^{-5}$ \\
\texttt{03} & Equatorial dust eclipse ($i=88.5^\circ$) & $1.828$ & $3.994$ & $4.851$ & $146.20$ & $3.670$ & $17.93$ & $0$ & $1734.2$ & $9.04\times 10^{-8}$ \\
\texttt{04} & Schwarzschild photon gap ($a=0.00$) & $2.000$ & $6.000$ & $3.150$ & $94.95$ & $1.651$ & $10.86$ & $0$ & $786.7$ & $2.11\times 10^{-7}$ \\
\texttt{05} & Retrograde giant cavity ($a=-0.88M$) & $1.475$ & $8.660$ & $2.808$ & $84.64$ & $2.267$ & $9.43$ & $0$ & $1253.4$ & $3.92\times 10^{-7}$ \\
\texttt{06} & Doppler sapphire-crimson ($a=0.78M$) & $1.626$ & $3.010$ & $3.866$ & $116.53$ & $3.179$ & $13.65$ & $0$ & $1041.5$ & $0.0$ \\
\texttt{07} & Thin subrings ($a=0.82M, \tau_0=0.45$) & $1.572$ & $2.800$ & $4.316$ & $130.10$ & $3.555$ & $9.15$ & $0$ & $1353.2$ & $1.22\times 10^{-5}$ \\
\texttt{08} & Magnetic flare echoes ($a=0.70M$) & $1.714$ & $3.393$ & $3.830$ & $115.43$ & $3.005$ & $13.71$ & $0$ & $1012.8$ & $1.05\times 10^{-6}$ \\
\texttt{09} & Relativistic flyby $\beta=0.42c$ ($a=0.84M$) & $1.543$ & $2.689$ & $3.678$ & $110.85$ & $3.062$ & $13.01$ & $0$ & $1124.2$ & $9.04\times 10^{-8}$ \\
\texttt{10} & Bullseye cluster Einstein ring & $1.854$ & $4.154$ & $1.694$ & $51.07$ & $1.349$ & $4.71$ & $0$ & $587.2$ & $2.08\times 10^{-6}$ \\
\texttt{11} & Warped galaxy tidal bridge & $1.733$ & $3.484$ & $1.316$ & $39.66$ & $1.068$ & $3.16$ & $0$ & $498.2$ & $3.10\times 10^{-6}$ \\
\texttt{12} & Offset twin-quasar lensed arcs & $1.650$ & $3.109$ & $2.019$ & $60.86$ & $1.656$ & $6.08$ & $0$ & $646.6$ & $1.87\times 10^{-6}$ \\
\texttt{13} & Top-down spiral waves ($i=24^\circ$) & $1.714$ & $3.393$ & $3.256$ & $98.14$ & $2.776$ & $11.33$ & $0$ & $1073.2$ & $2.17\times 10^{-5}$ \\
\texttt{14} & Stellar X-ray binary ($14.8\,M_\odot$) & $1.510$ & $2.573$ & $1.941$ & $58.50$ & $1.723$ & $5.59$ & $0$ & $610.6$ & $0.0$ \\
\texttt{15} & Amber torus \& cluster lens & $1.815$ & $3.912$ & $1.373$ & $41.38$ & $0.932$ & $3.28$ & $0$ & $408.7$ & $9.04\times 10^{-8}$ \\
\texttt{16} & Newtonian diffraction vista & $1.751$ & $3.572$ & $2.320$ & $69.93$ & $1.781$ & $3.49$ & $0$ & $617.7$ & $8.44\times 10^{-7}$ \\
\hline
Total & 16 Native 8K Frames ($5.31\times 10^8$ px) & --- & --- & $49.453$ & $93.16$ & $39.034$ & $158.42$ & $50$ & $17{,}670.6$ & $\le 3.87\times 10^{-5}$ \\
\end{tabular}
\end{ruledtabular}
\end{table*}

Each sweep in Fig.~\ref{fig:sweeps} isolates an independent relativistic mechanism without cross-talk. Across \texttt{SW1}, varying spin from $a=-0.95M$ to $+0.998M$ contracts $r_{\ISCO}$ by $7.1\times$ ($8.86M\to 1.24M$), reversing right-wing Doppler brightening on the retrograde disk (\texttt{Shot\,05}) into a compact prograde cusp pressed against the Bardeen D-wall (\texttt{Shot\,02}); across all $5.31\times 10^8$ 8K pixels and $20$ sweep frames, only $50$ pixels on \texttt{Shot\,02} and $651$ pixels on $a=0.998M$ \texttt{SW1} required the $262{,}144$-step FP64 retry path, leaving zero unresolved rays. In \texttt{SW2}, enabling pure spectral shift ($\alpha_{\mathrm{shift}}=1,\alpha_{\mathrm{beam}}=0$) directly demonstrates optical Wien-tail color asymmetry independent of $g^4$ beaming. Reducing $\tau_0$ in \texttt{SW3} from $18.0$ to $0.15$ unveils nested $n=1,2$ photon subrings (\texttt{Shot\,07}), while boosting the observer to $\beta_\phi=0.44c$ in \texttt{SW4} (\texttt{Shot\,09} at $0.42c$) exhibits conformal $\mathrm{PSL}(2,\mathbb{C})$ headlight compression---the exact symmetry factored out by Theorems~\ref{thm:schwarzian} and \ref{thm:poleon}. Finally, \texttt{SW5} confirms that circular, hexagonal, and Newtonian pupils imprint calibrated Airy halos and diffraction spikes (\texttt{Shot\,16}) in $0.17$--$0.34\,\mathrm{s}$ at 8K with identical geodesic counts ($1.180\times 10^8$ rays).

\section{Empirical horizon-scale millimeter-VLBI benchmarking}
\label{sec:vlbi}

\begin{figure*}[!tbp]
\centering
\includegraphics[width=\textwidth]{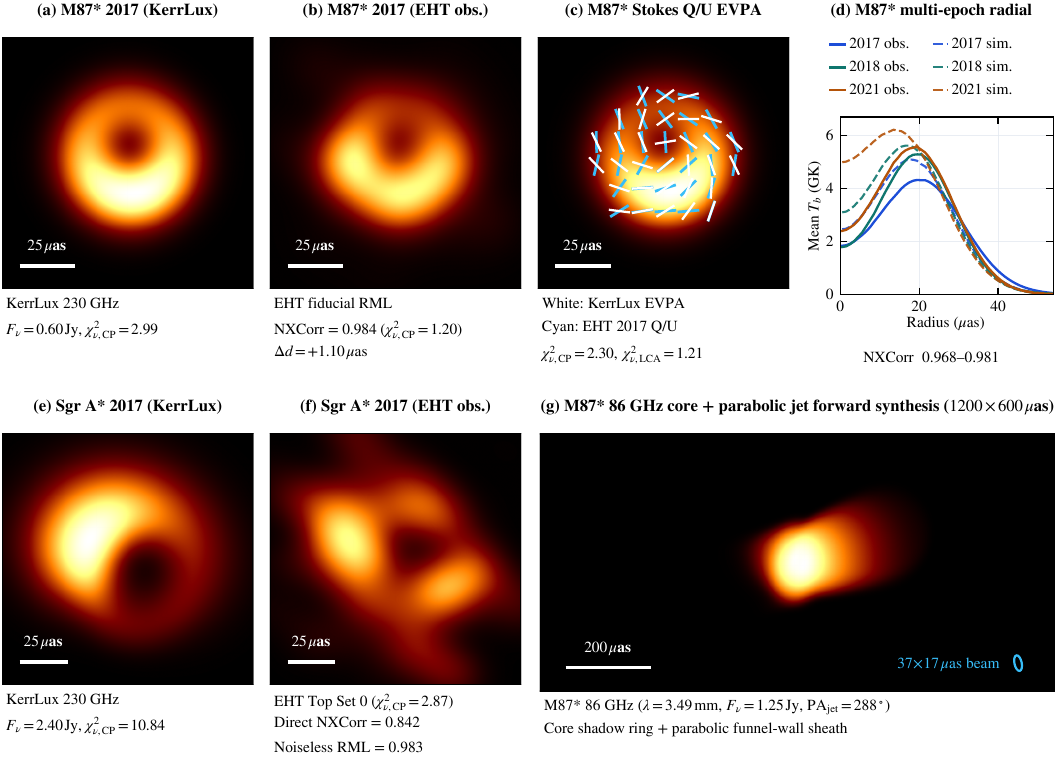}
\caption{Empirical horizon-scale millimeter-VLBI benchmarking of the modular \textsc{KerrLux} synchrotron/polarimetric pipeline against public Event Horizon Telescope observations (North up, East left; quantitative metrics in Tables~\ref{tab:openbh_vlbi}--\ref{tab:eht_protocol}). (a),(b)~M87* $230\,\mathrm{GHz}$ 2017 April~11 Stokes~$I$ synthesis (\texttt{OBS\_01}, $F_\nu=0.60\,\mathrm{Jy}$, pure thermal $\chi^2_{\nu,\mathrm{CP}}=2.99$) vs.\ fiducial \texttt{eht-imaging} reconstruction \cite{EHTM87IV} ($\chi^2_{\nu,\mathrm{CP}}=1.20$ under the identical closure protocol), achieving native $\mathrm{NXCorr}=0.9836$, $\mathrm{PSNR}=23.05\,\mathrm{dB}$, and ring-diameter offset $\Delta d = +1.10\,\mu\mathrm{as}$. (c)~M87* $230\,\mathrm{GHz}$ linear polarization ticks (\texttt{OBS\_02}; white: zero-ODE Walker--Penrose \textsc{KerrLux} EVPA, cyan: EHT 2017 Stokes $Q,U$ \cite{EHTM87VII}; $\chi^2_{\nu,\mathrm{CP}}=2.30$, $\chi^2_{\nu,\mathrm{LCA}}=1.21$). (d)~Azimuthally averaged brightness-temperature profiles $T_b(r)$ across the 2017, 2018 (+GLT), and 2021 (+KP/+NOEMA) M87* epochs (\texttt{OBS\_06}, $\mathrm{NXCorr}=0.9679$--$0.9810$). (e),(f)~Sagittarius~A* $230\,\mathrm{GHz}$ 2017 April~6 synthesis (\texttt{OBS\_08}, $F_\nu=2.40\,\mathrm{Jy}$, $\chi^2_{\nu,\mathrm{CP}}=10.84$) vs.\ EHT Top Set~0 reconstruction \cite{EHTSgrAI} ($\chi^2_{\nu,\mathrm{CP}}=2.87$), achieving paired noiseless RML $\mathrm{NXCorr}=0.9829$ ($\mathrm{PSNR}=28.88\,\mathrm{dB}$). (g)~Wide-field $86\,\mathrm{GHz}$ ($\lambda=3.49\,\mathrm{mm}$, $1200\times 600\,\mu\mathrm{as}$, \texttt{asinh} display) forward synthesis of the M87* core shadow ring and parabolic funnel-wall jet sheath (\texttt{OBS\_07\_jet}) \cite{GMVA86GHz}.}
\label{fig:openbh_vlbi}
\end{figure*}

To test whether the certified outgoing-CKS geodesic, near-horizon $\Delta$-rationalized redshift, and zero-ODE Walker--Penrose polarization interfaces reproduce real horizon-scale astronomical measurements without modifying the $1{,}649$-line optical core, we pair \textsc{KerrLux} with an isolated $649$-line millimeter-VLBI synchrotron module (\texttt{kerr\_vlbi.cu}, \texttt{kerrlux\_mm\_vlbi.hpp}, and \texttt{generated\_cks.hpp}, compiled as an independent shared library leaving the optical release binary untouched). Prior to astronomical evaluation, hardware forward gates verify bitwise-identical single- versus dual-GPU row-striped output across non-tile-aligned grids ($\mathrm{RMSE}=0.0$) and confirm traced Schwarzschild shadow diameters to $1.35\times 10^{-5}$ relative accuracy ($39.7511\,\mu\mathrm{as}$ vs.\ analytic $39.7506\,\mu\mathrm{as}$ on M87* priors; $52.2740\,\mu\mathrm{as}$ vs.\ $52.2733\,\mu\mathrm{as}$ on Sagittarius~A* priors, with launch $|\mathcal{H}|\le 5.05\times 10^{-16}$).

Along each backward CKS ray at $\nu_{\mathrm{obs}}\in\{86,230\}\,\mathrm{GHz}$, \texttt{kerr\_vlbi.cu} couples a $1{,}024$-node certified trans-sonic inner inflow table [Sec.~\ref{sec:sonic_blowup}, blended across $r<r_{\ISCO}+0.35(r_{\ISCO}-r_+)$] to a stationary sub-Keplerian relativistic electron torus ($n_e\propto r^{-p_n}$, $\Theta_e\equiv k_B T_e/(m_e c^2)\propto r^{-p_T}$ with cold cutoff $\Theta_e\ge 1/12$, calibrated to compact flux $F_\nu$ within $\le 5.4\times 10^{-4}$) and an optional $86\,\mathrm{GHz}$ parabolic funnel-wall sheath $\psi=r(1-|z|/r)$ \cite{GMVA86GHz}. 

Setting the virial-scaled comoving magnetic field $B = \sqrt{8\pi\sigma_{\mathrm{mag}} n_e m_p c^2 (M/r)}$ from magnetization $\sigma_{\mathrm{mag}}$ (fluid-frame pitch angle $\theta_B$) and critical synchrotron frequency $\nu_c = \frac{3 e B\sin\theta_B}{4\pi m_e c}\Theta_e^2$, along each step $\Delta s_{\mathrm{em}}$ ($X\equiv\nu_{\mathrm{em}}/\nu_c$) \texttt{kerr\_vlbi.cu} evaluates parametric relativistic thermal synchrotron emissivity using the Mahadevan--Narayan--Yi spectral kernel $I_{\mathrm{syn}}(X)$~\cite{Mahadevan1996}, sets scalar absorption via Kirchhoff's relation, and assigns linear polarization via $\Pi(X)$:
\begin{align}
j_{\nu,I} &= \frac{n_e e^2\,\nu_{\mathrm{em}}}{2\sqrt{3}\,c\,\Theta_e^2 K_2(1/\Theta_e)}\,I_{\mathrm{syn}}(X), \nonumber\\
I_{\mathrm{syn}}(X) &= 4.0505\,X^{-1/6}\bigl(1 + 0.40 X^{-1/4} + 0.5316 X^{-1/2}\bigr)\nonumber\\
&\quad\times \exp\!\bigl(-1.8899\,X^{1/3}\bigr), \nonumber\\
\Delta\tau_\nu &= \frac{j_{\nu,I}\,\Delta s_{\mathrm{em}}}{B_\nu(T_e)}, \qquad
\Pi(X) = \frac{0.72\,(X + 1)}{X + 2.2},
\label{eq:vlbi_synchrotron}
\end{align}
where the explicit $\nu_{\mathrm{em}}$ factor yields the low-$X$ synchrotron slope $j_{\nu,I}\propto \nu_{\mathrm{em}}X^{-2/3}\propto\nu_{\mathrm{em}}^{1/3}$ [pairing directional $\nu_c(\theta_B)$ with an empirical $\Theta_e^{-2}$ radial weight relative to angle averaging~\cite{Mahadevan1996}, anchored via $n_{e,0}$], propagating polarization perpendicular to comoving $\mathbf{B}_{\mathrm{em}}$ into signed IAU $(Q,U)$ via zero-ODE Walker--Penrose CKY projection [Eqs.~\eqref{eq:wp_cky_projections}--\eqref{eq:evpa_stokes}] and an external Faraday screen $\Delta\psi_{\mathrm{Far}}=\mathrm{RM}\,\lambda_{\mathrm{obs}}^2$ (omitting internal Faraday conversion and polarized absorption) to form 2K $T_b = c^2 I_\nu/(2k_B\nu_{\mathrm{obs}}^2)$ maps ($\simeq 3.69\times 10^6$ pixels/frame). For Sagittarius~A*, ensemble-average diffractive angular broadening is modeled via the $\lambda^2$ Gaussian scattering kernel of Ref.~\cite{PsaltisScattering2018} ($24.05\times 12.25\,\mu\mathrm{as}$ at $\mathrm{PA}=81.9^\circ$, omitting stochastic non-Gaussian refractive substructure). To separate intrinsic forward-model structure from sparse $(u,v)$ baseline filtering without fitted sky rotation, scale, mirror, or gain adjustments (registering image-space phase centers solely via $0.01$-pixel DFT translation), every 2K map is evaluated both in the image domain (against public EHT/GenDIReCT reconstructions \cite{EHTM87I,EHTM87IV,EHTM87VII,EHTM87_2018,EHTM87_2021,EHTSgrAI,EHTSgrAIII,EHTSgrAPol2024,EHTCenA2021} on native FITS WCS grids and $20\,\mu\mathrm{as}$-matched 2K grids) and directly in the visibility domain via \texttt{FINUFFT} ($\epsilon_{\mathrm{NUFFT}}=2\times 10^{-11}$, exact half-pixel centering, separable $\operatorname{sinc}$ box-pixel response, and \texttt{isign}$=-1$ on North-up/East-left sky grids, verified directly against \texttt{eht-imaging}'s exact DFT matrix to $9.11\times 10^{-12}\,\mathrm{Jy}$ and preserving exact closure-phase invariance to $3.33\times 10^{-16}\,\mathrm{rad}$ under real positive analytic Fourier scattering). Over minimal non-redundant closure sets retaining tuples with $\mathrm{SNR}\ge 3$, we evaluate wrapped closure-phase and debiased log-closure-amplitude diagonal-thermal residual diagnostics under $(\sigma_{\mathrm{th},\mathrm{CP}}, \sigma_{\mathrm{th},\mathrm{LCA}})$ [noting that minimal closure tuples share baselines and thus possess off-diagonal thermal covariance not whitened in Eq.~\eqref{eq:closure_chi2}~\cite{Blackburn2020}]:
\begin{align}
\Delta\psi_{abc} &= \arg\!\Bigl[\exp\bigl(\ii(\psi_{abc}^{\mathrm{model}} - \psi_{abc}^{\mathrm{obs}})\bigr)\Bigr], \nonumber\\
\chi^2_{\nu,\mathrm{CP}} &= \frac{1}{N_{\mathrm{CP}}}\sum_{(a,b,c)} \frac{(\Delta\psi_{abc})^2}{\sigma_{\mathrm{th},abc}^2},
\label{eq:closure_chi2}
\end{align}
with analogous mean squared normalized residuals for $\chi^2_{\nu,\mathrm{LCA}}$, complemented by paired noiseless RML reconstructions in \texttt{eht-imaging} (v1.3.2) \cite{ChaelEhtim} on a $64\times 64$ grid ($70$ iterations) evaluated on noiseless synthetic visibilities across the identical $\mathrm{SNR}\ge 3$ $(u,v)$ baselines, circular $55\,\mu\mathrm{as}$ Gaussian prior, data weights, and regularizers. Table~\ref{tab:eht_protocol} records the complete fixed physical priors, single-scalar flux calibration ($n_{e,0}$), public \texttt{uvfits}/FITS archives, and paired noiseless RML hyperparameters for M87* (\texttt{OBS\_01}) and Sagittarius~A* (\texttt{OBS\_08}).

\begin{figure*}[!tbp]
\centering
\includegraphics[width=\textwidth]{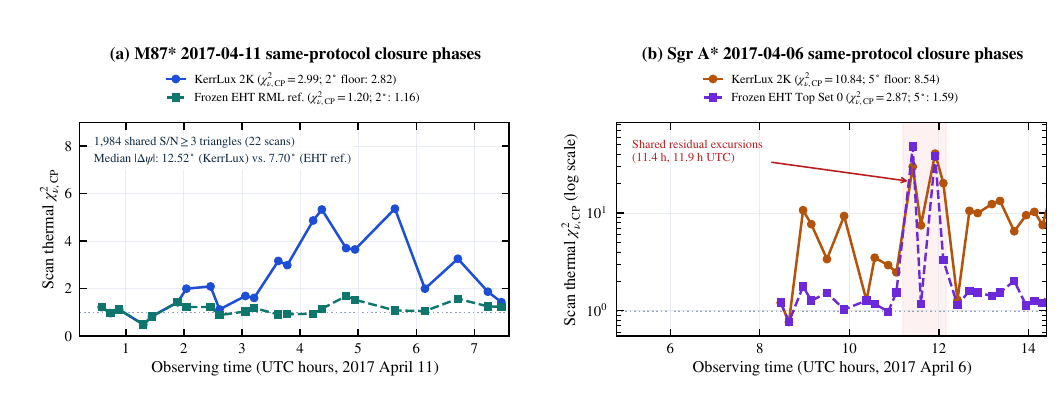}
\caption{Same-protocol scan-resolved closure-phase benchmark comparing static 2K \textsc{KerrLux} forward syntheses directly against frozen public EHT pipeline reconstructions on identical directed minimal $\mathrm{SNR}\ge 3$ triangle sets (\texttt{FINUFFT} \texttt{isign}$=-1$ verified against explicit \texttt{eht-imaging} DFT to $9.11\times 10^{-12}\,\mathrm{Jy}$). (a)~M87* 2017 April~11 (\texttt{OBS\_01}, $1{,}984$ shared closures across $22$ scans): stationary \textsc{KerrLux} 2K achieves overall pure thermal $\chi^2_{\nu,\mathrm{CP}}=2.99$ ($2.82$ with an illustrative $2^\circ$ phase floor) vs.\ $1.20$ ($1.16$) for the frozen EHT fiducial RML image. (b)~Sagittarius~A* 2017 April~6 (\texttt{OBS\_08}, $2{,}590$ shared closures across $24$ scans): \textsc{KerrLux} 2K achieves $\chi^2_{\nu,\mathrm{CP}}=10.84$ ($8.54$ with a $5^\circ$ floor) vs.\ $2.87$ ($1.59$) for the frozen EHT Top Set~0 image, with both static models exhibiting shared residual excursions near $11.4\,\mathrm{h}$ and $11.9\,\mathrm{h}$ UTC.}
\label{fig:exp3_cphase}
\end{figure*}

\begin{table*}[!tbp]
\caption{Quantitative image-domain and visibility-domain benchmark of the modular \textsc{KerrLux} millimeter-VLBI extension across public $230\,\mathrm{GHz}$ EHT and $86\,\mathrm{GHz}$ GMVA targets (native FITS and 2K $1920\times 1920$ / $2712\times 1360$ grids; DFT-verified EHT East-left/North-up \texttt{isign}$=-1$ phase convention on minimal $\mathrm{SNR}\ge 3$ closure sets).}
\label{tab:openbh_vlbi}
\begin{ruledtabular}
\scriptsize
\setlength{\tabcolsep}{2.7pt}
\begin{tabular}{@{}p{0.10\textwidth}p{\dimexpr0.40\textwidth-2\tabcolsep\relax}p{\dimexpr0.12\textwidth-2\tabcolsep\relax}p{\dimexpr0.12\textwidth-2\tabcolsep\relax}p{\dimexpr0.12\textwidth-2\tabcolsep\relax}p{\dimexpr0.14\textwidth-2\tabcolsep\relax}@{}}
\tblleft ID & \tblleft Target, epoch \& band & \tblright $F_\nu$ (Jy) & \tblright NXCorr & \tblright PSNR (dB) & \tblright $\Delta d$ ($\mu$as) \\
\hline
\tblleft \texttt{OBS\_01} & \tblleft M87* 2017-04-11 230 GHz $I$ \cite{EHTM87IV} & \tblright $0.60$ & \tblright $0.9836$ & \tblright $23.05$ & \tblright $+1.10$ \\
\tblleft \texttt{OBS\_02} & \tblleft M87* 2017-04-11 230 GHz $I,Q,U$ \cite{EHTM87VII} & \tblright $0.60$ & \tblright $0.9752$ & \tblright $21.38$ & \tblright $-0.45$ \\
\tblleft \texttt{OBS\_04} & \tblleft M87* 2018-04-21 230 GHz (+GLT) \cite{EHTM87_2018} & \tblright $0.62$ & \tblright $0.9816$ & \tblright $22.46$ & \tblright --- \\
\tblleft \texttt{OBS\_05} & \tblleft M87* 2021-04-18 230 GHz (+KP/NOEMA) \cite{EHTM87_2021} & \tblright $0.65$ & \tblright $0.9625$ & \tblright $22.07$ & \tblright --- \\
\tblleft \texttt{OBS\_06} & \tblleft M87* 2017--2021 GenDIReCT (3 ep.) \cite{EHTM87_2021} & \tblright $0.60$--$0.65$ & \tblright $0.968$--$0.981$ & \tblright $27.2$--$31.2$ & \tblright --- \\
\tblleft \texttt{OBS\_07} & \tblleft M87* 2018 86 GHz core \& jet \cite{GMVA86GHz} & \tblright $0.95/1.25$ & \tblright (forward) & \tblright --- & \tblright --- \\
\tblleft \texttt{OBS\_08} & \tblleft Sgr A* 2017-04-06 230 GHz $I$ \cite{EHTSgrAI} & \tblright $2.40$ & \tblright $0.8419$ & \tblright $16.16$ & \tblright $+3.80$ \\
\tblleft \texttt{OBS\_08G} & \tblleft Sgr A* 2017-04-06 (GRAVITY prior) \cite{EHTSgrAI} & \tblright $2.40$ & \tblright $0.6811$ & \tblright $14.15$ & \tblright $+7.27$ \\
\tblleft \texttt{OBS\_09P} & \tblleft Sgr A* 2017-04-06 cross-hand $Q,U$ \cite{EHTSgrAPol2024} & \tblright $2.40$ & \tblright $0.6259$ & \tblright $12.21$ & \tblright --- \\
\tblleft \texttt{OBS\_10} & \tblleft Centaurus A 2017-04-10 jet control \cite{EHTCenA2021} & \tblright $2.00$ & \tblright $0.5903$ & \tblright $27.16$ & \tblright (jet) \\
\end{tabular}
\par\medskip
\begin{tabular}{@{}p{0.10\textwidth}p{\dimexpr0.30\textwidth-2\tabcolsep\relax}p{\dimexpr0.17\textwidth-2\tabcolsep\relax}p{\dimexpr0.17\textwidth-2\tabcolsep\relax}p{\dimexpr0.26\textwidth-2\tabcolsep\relax}@{}}
\tblleft ID & \tblright $N_{\mathrm{vis}}$ ($N_{\mathrm{CP}}/N_{\mathrm{LCA}}$) & \tblright $\chi^2_{\nu,\mathrm{CP}}$ & \tblright $\chi^2_{\nu,\mathrm{LCA}}$ & \tblright Noiseless RML \\
\hline
\tblleft \texttt{OBS\_01} & \tblright $8{,}058$ ($1{,}984/110$) & \tblright $2.99$ & \tblright $4.88$ & \tblright $0.8977$ \\
\tblleft \texttt{OBS\_02} & \tblright $6{,}352$ ($2{,}106/496$) & \tblright $2.30$ & \tblright $1.21$ & \tblright $0.8023$ \\
\tblleft \texttt{OBS\_04} & \tblright $8{,}004$ ($1{,}180/237$) & \tblright $15.32$ & \tblright $27.76$ & \tblright $0.7951$ \\
\tblleft \texttt{OBS\_05} & \tblright $1{,}659$ ($1{,}083/969$) & \tblright $63.30$ & \tblright $227.00$ & \tblright $0.8275$ \\
\tblleft \texttt{OBS\_06} & \tblright $408$--$1{,}659$ & \tblright $24.8$--$139.0$ & \tblright $37.8$--$227.8$ & \tblright $0.824$--$0.903$ \\
\tblleft \texttt{OBS\_07} & \tblright (no public \texttt{uvfits}) & \tblright --- & \tblright --- & \tblright --- \\
\tblleft \texttt{OBS\_08} & \tblright $13{,}790$ ($2{,}590/614$) & \tblright $10.84$ & \tblright $8.63$ & \tblright $0.9829$ \\
\tblleft \texttt{OBS\_08G} & \tblright $13{,}790$ ($2{,}590/614$) & \tblright $23.34$ & \tblright $21.14$ & \tblright $0.9739$ \\
\tblleft \texttt{OBS\_09P} & \tblright $9{,}304$ ($1{,}985/879$) & \tblright $22.46$ & \tblright $7.83$ & \tblright $0.9800$ \\
\tblleft \texttt{OBS\_10} & \tblright $9{,}744$ ($2{,}876/1{,}299$) & \tblright $44.79$ & \tblright $114.23$ & \tblright $0.6509$ \\
\end{tabular}
\end{ruledtabular}
\end{table*}

\begin{table*}[!tbp]
\caption{Fixed physical inputs, flux-anchor calibration, public \texttt{uvfits}/FITS provenance, and same-protocol frozen-reference closure-phase benchmark for M87* (\texttt{OBS\_01}) and Sagittarius~A* (\texttt{OBS\_08}) (zero fitted sky rotation, scale, or visibility gains).}
\label{tab:eht_protocol}
\begin{ruledtabular}
\scriptsize
\setlength{\tabcolsep}{3.5pt}
\begin{tabular}{@{}p{0.22\textwidth}p{\dimexpr0.39\textwidth-2\tabcolsep\relax}p{\dimexpr0.39\textwidth-2\tabcolsep\relax}@{}}
\tblleft Protocol Element & \tblleft \texttt{OBS\_01}: M87* (2017 Apr 11, $230\,\mathrm{GHz}$ $I$) & \tblleft \texttt{OBS\_08}: Sgr A* (2017 Apr 6, $230\,\mathrm{GHz}$ $I$) \\
\hline
\tblleft Fixed priors $(M, D, \theta_g)$ & \tblleft $6.5\times 10^9 M_\odot$, $16.8\,\mathrm{Mpc}$, $3.825\,\mu\mathrm{as}$ \cite{EHTM87I} & \tblleft $4.14\times 10^6 M_\odot$, $8.127\,\mathrm{kpc}$, $5.03\,\mu\mathrm{as}$ ($5.12$ GRAVITY) \cite{EHTSgrAI} \\
\tblleft Fixed geometry $(a_*, i, \mathrm{PA}_{\mathrm{spin}})$ & \tblleft $+0.90$, $163^\circ$, $108^\circ$ ($\mathrm{PA}_{\mathrm{jet}}=288^\circ$; FOV $128^2\,\mu\mathrm{as}^2$) & \tblleft $+0.85$, $30^\circ$, $125^\circ$ ($r_o=1000M$; FOV $150^2\,\mu\mathrm{as}^2$) \\
\tblleft Fixed plasma profile & \tblleft $\Theta_{e,0}=12$, $p_n=1.15$, $p_T=0.85$, $H/r=0.22$, $\sigma_{\mathrm{mag}}=0.08$ & \tblleft $\Theta_{e,0}=15$, $p_n=1.10$, $p_T=0.82$, $H/r=0.25$, $\sigma_{\mathrm{mag}}=0.10$ \\
\tblleft Pitch $(\zeta_B,\psi_B)$ \& scattering & \tblleft $(62^\circ, -38^\circ)$, $\ell/\ell_{\mathrm{K}}=0.85$, $\mathrm{RM}=0$ (intrinsic) & \tblleft $(48^\circ, -28^\circ)$, $\ell/\ell_{\mathrm{K}}=0.85$; Fourier kernel $24.05\times 12.25\,\mu\mathrm{as}$ ($81.9^\circ$) \\
\tblleft Flux-calibrated scalar $n_{e,0}$ & \tblleft $5.539\times 10^6\,\mathrm{cm}^{-3}\to F_\nu=0.60005\,\mathrm{Jy}$ ($3$ probes) & \tblleft $2.394\times 10^8\,\mathrm{cm}^{-3}\to F_\nu=2.40009\,\mathrm{Jy}$ ($4$ probes) \\
\tblleft Public \texttt{uvfits} archive & \tblleft \texttt{SR1\_M87\_2017\_101\_hi\_hops\_netcal} (\texttt{D01-01/02}) & \tblleft \texttt{ER6\_SGRA\_2017\_096\_hi\_netcal-LMTcal} (\texttt{D02-01/02}) \\
\tblleft Closure \& noiseless RML ($64^2$) & \tblleft Shared min-set $\mathrm{SNR}\ge 3$ ($1{,}984$ CPs, $22$ scans) & \tblleft Shared min-set $\mathrm{SNR}\ge 3$ ($2{,}590$ CPs, $24$ scans); data weights $(\mathrm{CP},\mathrm{LCA},|V|)=(0.25,1,1)$ \\
\hline
\tblleft \textsc{KerrLux} 2K $\chi^2_{\nu,\mathrm{CP}}$ & \tblleft $\mathbf{2.99}$ pure thermal ($2.82$ w/ $2^\circ$ floor; med.\ $|\Delta\psi|=12.52^\circ$, p90 $31.35^\circ$) & \tblleft $\mathbf{10.84}$ pure thermal ($8.54$ w/ $5^\circ$ floor; med.\ $|\Delta\psi|=12.48^\circ$, p90 $80.47^\circ$) \\
\tblleft Frozen EHT ref.\ $\chi^2_{\nu,\mathrm{CP}}$ & \tblleft $\mathbf{1.20}$ pure thermal ($1.16$ w/ $2^\circ$ floor; med.\ $|\Delta\psi|=7.70^\circ$, p90 $23.39^\circ$) & \tblleft $\mathbf{2.87}$ pure thermal ($1.59$ w/ $5^\circ$ floor; med.\ $|\Delta\psi|=7.98^\circ$, p90 $26.15^\circ$) \\
\end{tabular}
\end{ruledtabular}
\end{table*}

Empirical benchmarking connects \textsc{KerrLux}'s numerical interfaces to public EHT measurements through image morphology, closure quantities, and reconstruction diagnostics (Figs.~\ref{fig:openbh_vlbi}--\ref{fig:exp3_cphase} and Tables~\ref{tab:openbh_vlbi}--\ref{tab:eht_protocol}):
\begin{enumerate}
\item \emph{Horizon-ring morphology, same-protocol closure comparisons, and paired noiseless RML diagnostics:} For M87* 2017 Stokes~$I$ (\texttt{OBS\_01}), the synthesis reaches $\mathrm{NXCorr}=0.9836$ (ring-annulus $\mathrm{NXCorr}=0.9755$) with REx ring diameter $37.98\,\mu\mathrm{as}$ versus $36.88\,\mu\mathrm{as}$ on the matched $20\,\mu\mathrm{as}$ reference reconstruction ($\Delta d = +1.10\,\mu\mathrm{as}$). Under the DFT-verified, same-protocol closure comparison (\texttt{isign}$=-1$) across all $1{,}984$ shared $\mathrm{SNR}\ge 3$ triangles, the pure-thermal $\chi^2_{\nu,\mathrm{CP}}$ values are $2.99$ ($2.82$ with an illustrative $2^\circ$ floor; median $|\Delta\psi|=12.52^\circ$) for \textsc{KerrLux} and $1.20$ ($1.16$; median $7.70^\circ$) for the frozen EHT fiducial RML reference [Fig.~\ref{fig:exp3_cphase}(a); across the polarized SANE-like \texttt{OBS\_02} and exploratory MAD-like \texttt{OBS\_03} static torus presets, Stokes-$I$ diagonal-thermal $\chi^2_{\nu,\mathrm{CP}}$ values are $2.30$ and $1.64$]. For Sagittarius~A* (\texttt{OBS\_08}, $2{,}590$ shared triangles), the corresponding pure-thermal $\chi^2_{\nu,\mathrm{CP}}$ values are $10.84$ ($8.54$ with a $5^\circ$ floor) for \textsc{KerrLux} and $2.87$ ($1.59$) for the frozen EHT Top Set~0 reference [Fig.~\ref{fig:exp3_cphase}(b)], while paired noiseless RML reconstructions yield $\mathrm{NXCorr}=0.9829$ ($\mathrm{PSNR}=28.88\,\mathrm{dB}$, $\mathrm{SSIM}=0.9704$; $0.9703$--$0.9800$ on \texttt{OBS\_09}).

\item \emph{Time-resolved residual structure and stationary-model scope:} Scan-resolved comparisons on Sagittarius~A* [Fig.~\ref{fig:exp3_cphase}(b)] identify shared residual excursions near $11.4\,\mathrm{h}$ and $11.9\,\mathrm{h}$ UTC in \textsc{KerrLux} and the frozen EHT reference, revealing the observing intervals with the strongest common mismatch; in official EHT static imaging analyses, intraday structural variability is accommodated through visibility-domain noise budgets \cite{EHTSgrAIII}. On higher-resolution 2018 (+GLT, \texttt{OBS\_04}, $\chi^2_{\nu,\mathrm{CP}}=15.32$) and 2021 (+KP/+NOEMA, \texttt{OBS\_05}, $\chi^2_{\nu,\mathrm{CP}}=63.30$) M87* baselines, azimuthal knot offsets and the central brightness profile of stationary axisymmetric inflows increase pure-thermal closure residuals while maintaining $0.9625$--$0.9816$ image correlation and $0.795$--$0.903$ paired noiseless RML correlation. In linear polarimetry, zero-ODE Walker--Penrose transport propagates the vacuum EVPA spiral (\texttt{OBS\_02}, Stokes-$I$ $\chi^2_{\nu,\mathrm{CP}}=2.30$, $\chi^2_{\nu,\mathrm{LCA}}=1.21$; omitting internal Faraday conversion and turbulent depolarization leaves $|\beta_2|_{\mathrm{sim}}=0.425$ above the observed $|\beta_2|_{\mathrm{obs}}=0.037$), while Centaurus~A (\texttt{OBS\_10}) and $86\,\mathrm{GHz}$ M87* (\texttt{OBS\_07}) benchmark forward core-plus-sheath synthesis.
\end{enumerate}

\section{Conclusions and outlook}
\label{sec:discussion}

\textsc{KerrLux} links Kerr subring asymptotics, singular-interface stability, and horizon-scale observables across three levels.

First, on the analytical side, Propositions~\ref{prop:collinear}--\ref{prop:poleon_shift} and Theorems~\ref{thm:schwarzian}--\ref{thm:poleon} characterize four-image cross-ratio degeneracies on spinning shadows and establish two observer-boost-invariant finite-order estimators: a fixed-orbit-label five-image combination cancelling leading $O(\exp(-m\gamma_{\mathrm{eff}}))$ strong-deflection bias to $O(m^2\exp(-2m\gamma_{\mathrm{eff}}))$ ($3.44\times 10^4\times$--$8.38\times 10^5\times$ error reduction on $n=1,2$ windows below the $\sigma_z\approx 2.01\times 10^{-13}\,\mathrm{rad}$ centroid-jitter crossover), and an equatorial pole-on six- and eight-echo eliminator ($\theta_{\mathrm{em}}=\pi/2$) removing repeated-root $(A_\chi+B_\chi m)q^m$ drift to restore exponential $O(m^3\exp(-m\gamma_0))$ convergence in $\gamma_0(a)$.

Second, at singular numerical interfaces, algebraic reformulation resolves catastrophic cancellation without software multi-precision in the runtime loop. Positive-argument \textsc{Carlson-RF20} critical offsets reach $|\delta z_{20}|=1.28\times 10^{-44}$ in standard \texttt{binary64}; 19-crossing Teo-locked 3D \textsc{Encke-CKS} reaches $6.87\times 10^{-12}$ minimum ($9.68\times 10^{-11}$ terminal) relative $\gamma_L$ error; outward-rounded double-zero blow-up $P(r_s+d,1+dz)\equiv d^2 G(d,z)$ certifies $11{,}286$ trans-sonic states; mass-shell $\Delta$-rationalization stabilizes near-horizon Doppler contraction to $8.33\times 10^{-14}$; fixed-background dual Killing-moment returning radiation satisfies orbital torque-work accounting to $1.67\times 10^{-16}$; and $96$-ray ($241$-crossing) polarized transfer comparisons against an independent $60$-digit Boyer--Lindquist/Carter and Penrose--Walker reference confirm $6.21\times 10^{-13}\,\mathrm{rad}$ median first-crossing EVPA accuracy with $16.03\times$ half-step fourth-order convergence.

Third, independent transfer benchmarks, 2K visibility controls, and endpoint adjoints connect these interfaces to horizon-scale observables. Across $0.5$--$35\,\mathrm{G}\lambda$, certified mixed precision matches full-\texttt{FP64} trajectories on native $2048\times 1152$ renders to $3.81\times 10^{-7}$ RMS in normalized visibility amplitude versus $5.19\times 10^{-3}$ for the uncertified \texttt{FP32} cutoff control ($1.36\times 10^4\times$ discrepancy ratio). On a $1{,}024$-ray 2K ring annulus, $64\,\mathrm{KiB}$ endpoint-state \textsc{Adjoint-CKS} ($1{,}135\times$ smaller than the same-step midpoint trajectory tape) recovers $a_{\mathrm{true}}=0.94M$ to a same-solver residual of $3.33\times 10^{-16}M$ in eight iterations. Coupled with DFT-verified same-protocol EHT closure diagnostics ($\chi^2_{\nu,\mathrm{CP}}=2.99$ vs.\ $1.20$ frozen reference on M87*; $10.84$ vs.\ $2.87$, direct $\mathrm{NXCorr}=0.8419$, and paired noiseless RML $\mathrm{NXCorr}=0.9829$ on Sagittarius~A*), these interfaces provide a computational foundation for coupling 3D GRMHD emissivities, internal Faraday transport, and caustic quadrature \cite{Li2018} in space-VLBI inference \cite{BHEX2024}.

\section*{Data availability}

{\widowpenalty=10000
The \textsc{KerrLux} optical core, certified header, and scene presets (\texttt{kerr.cu}, \texttt{kerrlux\_\allowbreak certified.hpp}, \texttt{render.py}, \texttt{image\_io.cpp}) are hosted at \href{https://github.com/chutongfei/KerrLux_BlackHole}{\texttt{github.com/\allowbreak chutongfei/\allowbreak KerrLux\_\allowbreak BlackHole}}~\cite{KerrLuxSoftware}. The standalone external-oracle, 3D \textsc{Encke-CKS}, adjoint, interval-proof, and millimeter-VLBI (\texttt{kerr\_\allowbreak vlbi.cu}, \texttt{kerrlux\_\allowbreak mm\_\allowbreak vlbi.hpp}) modules and numerical tables are available from the authors upon reasonable request; public EHT archives are cited in Refs.~\cite{EHTM87IV,EHTM87_2018,EHTM87_2021,EHTSgrAI,EHTSgrAPol2024,EHTCenA2021}.\par
}

\section*{Conflicts of interest}
The authors declare no conflicts of interest.

\appendix*
\section{Explicit Schwarzian, Aitken, and mass-shell proofs}
\setcounter{equation}{0}\renewcommand{\theequation}{A\arabic{equation}}
\label{app:identities}

\subsection{Proof of theorems~\ref{thm:schwarzian} and \ref{thm:poleon}}
By $\mathrm{PSL}(2,\mathbb{C})$ invariance of Eq.~\eqref{eq:cross_ratio}, apply $T_{\bm{\beta}}^{-1}$ and translate $z_*\mapsto 0$. Because $M(\zeta)=\zeta/(1-c_2\zeta)=\zeta+c_2\zeta^2+c_2^2\zeta^3+O(\zeta^4)$ itself lies in $\mathrm{PSL}(2,\mathbb{C})$, composing $M^{-1}$ with $w(\zeta) = \zeta + c_2\zeta^2 + c_3\zeta^3 + O(\zeta^4)$ yields $(M^{-1}\circ w)(\zeta) = \zeta + (c_3-c_2^2)\zeta^3 + O(\zeta^4)$, eliminating $c_2$ identically at $O(\epsilon_m)$ and leaving only the Schwarzian derivative $\frac{1}{6}\{w,\zeta\}(0) = c_3 - c_2^2$ at $O(\epsilon_m^2)$. Substituting $\zeta_{m+j} = \sigma^{m+j}\epsilon_m q^j[1 + (b_1(m+j)+b_2)\epsilon_m q^j + O(m^2\epsilon_m^2)]$ ($q\equiv\exp(-\gamma_{\mathrm{eff}})$) into $\Lambda(\chi_0)=\sigma(\chi_0^{-1}-2)$ and $\Lambda(\chi_1)=\sigma(\chi_1^{-1}-2)$ yields the exact expansions
\begin{widetext}
\begin{align}
\Lambda(\chi_0)\big|_{\sigma=+1} &= 2\cosh\gamma_{\mathrm{eff}} + b_1(1-q)(1+q)^2\epsilon_m + (c_2^2-c_3)(1-q)^2(1+q)^2(1+q+q^2)\epsilon_m^2 + O\bigl((b_1,b_2)m^2\epsilon_m^2\bigr), \nonumber\\
\Lambda(\chi_0)\big|_{\sigma=-1} &= 2\cosh\gamma_{\mathrm{eff}} + \frac{1-q}{1+q}\Bigl[2(b_2+b_1 m)(1-q)(1+q^2) + b_1(1-3q+3q^2-5q^3)\Bigr]\epsilon_m + O(m^2\epsilon_m^2), \nonumber\\
\Lambda(\chi_1) - 2\cosh\gamma_{\mathrm{eff}} &= q\,\bigl[\Lambda(\chi_0) - 2\cosh\gamma_{\mathrm{eff}}\bigr] + \delta_{\sigma,-1}\,b_1\,\frac{2q(1-q)^2(1+q^2)}{1+q}\epsilon_m + O(m^2\epsilon_m^2),
\label{eq:app_schwarzian_pair}
\end{align}
\end{widetext}
with $+q = +\exp(-\gamma_{\mathrm{eff}})$ for both $\sigma=\pm 1$. Forming Eq.~\eqref{eq:thm1_estimator} therefore cancels the entire $O(\epsilon_m)$ bias for all $(b_1,b_2)$ when $\sigma=+1$ ($\gamma_{\mathrm{eff}}=\Gamma=2\gamma_L$), and whenever $b_1=0$ when $\sigma=-1$ ($\gamma_{\mathrm{eff}}=\gamma_L$), leaving $|\tilde{\gamma}_{\mathrm{eff}} - \gamma_{\mathrm{eff}}| = O(m^2\exp(-2m\gamma_{\mathrm{eff}}))$. For boosted pole-on hotspot echoes [Eq.~\eqref{eq:poleon_spiral}], expanding $\chi_{m+s}$ around $\rho_*\exp[\ii(\varphi_0-(m+s)\delta_0)]$ gives
\begin{align}
\chi_{m+s} &= \chi_\infty(a) + \bigl[A_\chi + B_\chi(m+s)\bigr]q^{m+s} + O(m^2 q^{2m}), \nonumber\\
d_s &\equiv \chi_{m+s+1}-\chi_{m+s} \nonumber\\
&= \bigl[\tilde{A}_\chi + \tilde{B}_\chi s\bigr]q^{m+s} + O(m^2 q^{2m}),
\label{eq:app_poleon_series}
\end{align}
where $q\equiv\ee^{-\gamma_0}$ and $\tilde{B}_\chi = B_\chi(q-1)$. For $B_\chi=0$ and $A_\chi\ne 0$, write $\chi_{m+s}=\chi_\infty + A_\chi q^{m+s} + r_{m+s}$ with $r_{m+s}=O(m^2 q^{2m})$ at fixed $s$. Then $d_s = A_\chi(q-1)q^{m+s} + O(m^2 q^{2m})$ and $\chi_{m+2}-2\chi_{m+1}+\chi_m = A_\chi(q-1)^2 q^m + O(m^2 q^{2m})$, whose denominator is nonzero for sufficiently large $m$. Substitution into Eq.~\eqref{eq:thm2_estimator} gives $\hat{\chi}_\infty - \chi_\infty = O(m^2 q^{2m})$. Moreover, $|\chi_{m+2}-\hat{\chi}_\infty|/|\chi_{m+1}-\hat{\chi}_\infty| = |d_1/d_0| = q + O(m^2 q^m)$, so taking the logarithm yields $\hat{\gamma}_0 - \gamma_0 = O(m^2 q^m)$, and smoothness of the spin-holonomy branch at fixed parameters yields $\hat{\delta}_0 - \delta_0 = O(m^2 q^{2m})$. On fixed-$r_{\mathrm{em}}$ spinning Kerr echoes ($B_\chi\ne 0$), write $d_s = d_s^{(1)} + \Delta r_{m+s}$ with primary secular mode $d_s^{(1)} = [(q-1)(A_\chi+B_\chi m) + ((q-1)s+q)B_\chi]q^{m+s} = O(m q^m)$ and remainder $\Delta r_{m+s} = O(m^2 q^{2m})$. Because $d_s^{(1)}$ satisfies $(d_{s+2}^{(1)}-2q d_{s+1}^{(1)}+q^2 d_s^{(1)})\equiv 0$ for $s=0,1$, eliminating $q^2$ yields $\hat{q}^{(8)}=(d_0 d_3 - d_1 d_2)/[2(d_0 d_2 - d_1^2)]$ and $\hat{\chi}_\infty^{(8)}$ in Eq.~\eqref{eq:thm2_8echo}. Crucially, the repeated-root Casoratian denominator cancels both $m^2$ and $m^1$ identically, $2[d_0^{(1)} d_2^{(1)} - (d_1^{(1)})^2] = -2 B_\chi^2 q^2 (1-q)^2 q^{2m} = \Theta(q^{2m})$, whereas cross-terms between $d_s^{(1)}=O(m q^m)$ and $\Delta r_{m+s}=O(m^2 q^{2m})$ in $(d_0 d_3 - d_1 d_2) - 2q(d_0 d_2 - d_1^2)$ scale as $O(m^3 q^{3m})$ [for example, $\chi_k = \chi_\infty + (1+k)2^{-k} + k^2 4^{-k}$ expands to $\hat{q}^{(8)} - \frac{1}{2} = \frac{3}{64} m^3 2^{-m} + O(m^2 2^{-m})$]. Dividing $O(m^3 q^{3m})$ by $\Theta(q^{2m})$ establishes $\hat{q}^{(8)} - q = O(m^3 q^m)$ and $|\hat{\gamma}_0^{(8)}-\gamma_0| = O(m^3\exp(-m\gamma_0))$, reducing $|\hat{\gamma}_0^{(8)}-\gamma_0|/\gamma_0$ across $a/M\in\{0.5,0.8,0.94,0.99\}$ ($r_o=50M, r_{\mathrm{em}}=10M, \bm{\beta}=(0.36,-0.42,0.24)$, exact finite-$r_o$ polar ZAMO projection $\propto\sqrt{\eta+a^2}$ at 70 digits) from $(8.07\times 10^{-3}, 3.99\times 10^{-2}, 5.46\times 10^{-2}, 6.08\times 10^{-2})$ under six-echo Aitken ($m=6\dots 11$) to $(1.65\times 10^{-3}, 2.23\times 10^{-4}, 6.34\times 10^{-4}, 1.01\times 10^{-3})$ on $m=4\dots 11$ ($4.88\times$--$179.0\times$ reduction) and $(9.19\times 10^{-5}, 2.84\times 10^{-5}, 9.08\times 10^{-5}, 1.62\times 10^{-4})$ on $m=5\dots 12$ ($90.1\times$--$1{,}277.7\times$ reduction).

\subsection{Conjugate polynomial division for near-horizon \texorpdfstring{$-p_\mu u^\mu$}{-p\_mu u\^mu}}
With $S_g^2 = P_g^2 - \Delta\mathcal{K}_0$ and $S_m^2 = P_m^2 - \Delta D_m$, the identity
\begin{align}
P_g P_m - S_g S_m &= \frac{P_m(P_g^2 - S_g^2)}{P_g + S_g} + \frac{S_g(P_m^2 - S_m^2)}{P_m + S_m} \nonumber\\
&= \Delta\!\left(\frac{P_m\mathcal{K}_0}{P_g + S_g} + \frac{S_g D_m}{P_m + S_m}\right)
\label{eq:app_horizon_exact}
\end{align}
holds identically for all $(P_g,S_g,P_m,S_m)$ with $P_g+S_g>0$ and $P_m+S_m>0$. Dividing by $\Delta$ analytically before floating-point evaluation yields Eq.~\eqref{eq:mass_shell_rationalized} directly without ever forming $P_g P_m - S_g S_m$ or dividing by $r - r_+$.


\end{document}